\documentclass[10pt]{article}

\usepackage[margin=0.75in]{geometry}

\usepackage{graphicx,bbm,psfrag}
\usepackage{dsfont}

\usepackage{tikz}
\usepackage{tikz-cd}
\usetikzlibrary{shapes.geometric, fit, backgrounds, positioning, calc, arrows.meta}

\usepackage{amssymb,amsmath,amsthm,booktabs,mathtools}

\usepackage{bm}
\usepackage{color}
\usepackage{dutchcal}
\usepackage{hyperref}
\hypersetup{
    colorlinks,
    citecolor=red,
    linkcolor=blue,
}
\usepackage{xcolor}
\usepackage{alphabeta}
\usepackage[utf8]{inputenc}
\usepackage{amsfonts}
\usepackage{nameref}
\usepackage{cleveref}
\usepackage[title]{appendix}
\usepackage{array}
\usepackage{setspace}
\RequirePackage{fix-cm}

\theoremstyle{plain}
\newtheorem{theorem}{Theorem}[section]
\newtheorem{prop}[theorem]{Proposition}
\newtheorem{lemma}[theorem]{Lemma}
\newtheorem{corollary}[theorem]{Corollary}
\theoremstyle{definition}
\newtheorem{defn}[theorem]{Definition}

\theoremstyle{remark}
\newtheorem{rema}[theorem]{Remark}
\newtheorem*{remark*}{Remark}

\newcommand{\bc}{\begin{center}}
\newcommand{\ec}{\end{center}}
\def\ba#1{\begin{array}{#1}\displaystyle}
\newcommand{\ea}{\end{array}}

\newcommand{\beq}{\begin{equation}}
\newcommand{\eeq}{\end{equation}}
\newcommand{\beqa}{\begin{eqnarray}}
\newcommand{\eeqa}{\end{eqnarray}}

\newcommand{\bi}{\begin{itemize}}
\newcommand{\ei}{\end{itemize}}

\newcommand{\Z}{{\mathbb{Z}}}
\newcommand{\N}{{\mathbb{N}}}
\newcommand{\R}{{\mathbb{R}}}
\newcommand{\C}{{\mathbb{C}}}

\newcommand{\wick}[1]{\mathopen{:}#1\mathclose{:}_\omega}

\begin{document}

\begin{center}

{\Large {\sc The Hilbert space of extensive  charges in a tight-binding fermion chain}}

\vspace{1cm}

{\large Dimitrios Ampelogiannis and Benjamin Doyon}

\vspace{0.2cm}
Department of Mathematics, King's College London, Strand WC2R 2LS, UK
\end{center}

\begin{abstract}
In the $C^*$-algebraic formulation of quantum statistical mechanics, extensive quantities such as total conserved charges do not belong to the quasi-local observable algebra, but a Hilbert space of extensive observables can be constructed by quotienting and completing the algebra of local observables under the spatially summed connected two-point correlation form. While in general interacting lattice models this space and its induced dynamics remain abstract, here we carry out the entire construction explicitly for the one-dimensional free-fermion chain with nearest-neighbour hopping in its finite-temperature KMS state. We prove that the null space of the fluctuation form is exhausted by scalars and discrete spatial derivatives, and use the determinantal form of Wick's theorem to construct a unitary isomorphism from the Hilbert space of particle-number-preserving extensive observables onto a Fock-like direct sum of weighted antisymmetric $L^2$ spaces. We show that spatial truncations of the microscopic Heisenberg evolution induce a strongly continuous unitary group acting by phase multiplication on each particle-hole sector. This yields an exact characterization of the space of extensive conserved charges: all multi-particle-hole sectors carry purely absolutely continuous spectrum and decay weakly at long times, whereas the conserved subspace coincides with the single-particle-hole sector, is densely spanned by local quadratic densities, and rigorously realizes all free-fermion Generalized Gibbs Ensemble (GGE) charges with $L^2$ mode weights. As applications, we prove saturation of the Mazur bound, derive an explicit Euler-scale hydrodynamic projection formula governed by the single-particle group velocity, and evaluate the Drude weight of the particle current.
\end{abstract}

\tableofcontents

\section{Introduction}

Many-body systems composed of non-interacting fermions are simple integrable models, and as such, admit, in the thermodynamic limit, an infinite number of extensive conserved charges \cite{Caux_2011_integrability,Moore_2017_integrability,Ilievski_2016_quasilocal}. In general, in quantum systems on finite volume, there are naturally a very large number of linearly independent conserved operators (i.e.~that are preserved under time evolution) -- these are all the projections onto Hamiltonian eigenstates. But integrability implies the presence of {\em extensive} conserved charges: informally, conserved operators that scale, in an appropriate sense, linearly with the volume. In systems of non-interacting fermions, it is a common assumption that a basis for these can be taken as the set of all mode-counting operators (see e.g.~\cite{essler_short_2023}). For instance, for a chain of hopping fermions given formally by the Hamiltonian
\begin{equation}\label{Hintro}
    H = J \sum_{x \in \Z} (a_x^* a_{x+1} + a_{x+1}^* a_x),    
\end{equation}
the space of conserved charges is supposed to be, formally, the span of $c_k^* c_k$, $k\in[-\pi,\pi)$, where $c_k$ is the Fourier transform of $a_x$. Likewise, every generalised Gibbs ensemble (GGE) \cite{rigol_2007_relaxation, Fagotti_2013} is assumed to be described by the formal infinite-volume density operator $\exp -W$, where
\begin{equation}\label{Wintro}
    W=\int_{-\pi}^{\pi} \frac{dk}{2\pi}\,g(k)c_k^* c_k, 
\end{equation}
for some function $g(k)$. 

As is well understood, although the operators $c_k^* c_k$ are invariant under time evolution, it is a simple matter to argue that they are not extensive -- they are in fact super-extensive. Nevertheless, there is a space of functions $g$ for which $W$ is extensive. But in order to determine this, a clear and unambiguous definition of the space of extensive conserved charges is required.

Arguably the best notion is that proposed in \cite{doyon_thermalization_2017}. This extended and formalised earlier works on ``pseudolocal charges'' and ``quasilocal charges'' \cite{Ilievski_2016_quasilocal, essler_quench_2016}, which themselves extended the traditional notion of a conserved charge, expressed as a sum, over the lattice, of the translations of a local density supported on a finite number of sites. The proposal of \cite{doyon_thermalization_2017} lies within the setup of the $C^*$-algebra formulation of infinite-volume quantum lattice models \cite{bratteli_operator_1987,bratteli_operator_1997}, hence is directly within the thermodynamic limit, where the notion of extensivity can be defined. It is based on the sesquilinear form of macroscopic fluctuations first studied in \cite{israel_convexity_1979,goderis_theory_1989}, from which the Hilbert space of extensive observables is constructed \cite{doyon_thermalization_2017}. This Hilbert space depends not only on the model, but also on the state itself, as the state determines the sesquilinear form. The space of extensive conserved charges is then defined as the subspace that is invariant under the induced family of time-evolution automorphisms \cite{doyon_hydrodynamic_2022,ampelogiannis_long-time_2023}.

A few general results support the notion proposed in \cite{doyon_thermalization_2017}. It was shown in \cite{doyon_thermalization_2017}, for quantum lattices in arbitrary dimensions, how to define (generalised) Gibbs ensembles using extensive conserved charges, and how, under appropriate clustering conditions, evolution to large times converges to such states. The work \cite{buca_2023_unified} extended this to much more general types of time-evolution maps. It was also shown in the works \cite{doyon_hydrodynamic_2022,ampelogiannis_2023_almost,ampelogiannis_long-time_2023,ampelogiannis_2025_thesis}, in one then in higher dimensions, that Euler-scale projection onto extensive conserved charges holds for connected two-point correlation functions of local observables at large space-time separations (see \cite{doyon_nonlinear_2025} for higher-point functions); and in \cite{doyon_hydrodynamic_2022}, in one dimension, that the linearised Euler equation for local conserved densities emerges in the Euler scaling limit.

One limitation of the above works is that most results are expressed in the full generality of the setup -- the full space of extensive conserved charges, for any given model, was never constructed explicitly. This is an extremely difficult problem in interacting systems. For instance, the recent works on conserved charges with local densities \cite{shiraishi_2019_absence_local} do not answer this question, as the full space requires a Cauchy completion -- the consideration of charges with quasilocal densities, or more generally pseudolocal charges. This is not just a mathematical nicety, but a phenomenon with true physical consequences \cite{Ilievski_2016_quasilocal}. It points to an important problem in integrability: is the space of charges with local densities dense within the space of extensive conserved charges? That is, are there {\em non-trivial pseudolocal charges}, charges which, even though they are obtained as limits of extensive {\em observables} with local densities, are not obtained as limits of extensive {\em conserved charges} with local densities?

The question of determining and efficiently describing the full, exact space of extensive conserved charges for the KMS states of the fermion-hopping chain \eqref{Hintro}, and of the presence or not of non-trivial pseudolocal charges, is therefore very natural. But surprisingly, even though this is a free-fermion model, this problem  -- let alone that of the Hilbert space of extensive observables -- has not been addressed yet.

In this paper, we provide the full solution to this problem. In the finite-temperature KMS state for the model \eqref{Hintro}, we prove that the null space of the fluctuation form is given by scalars and discrete spatial derivatives (Theorem~\ref{thm:null_space}), and modding this out, we construct the explicit Hilbert space of particle-number-preserving extensive observables. Crucially, using the determinantal form of Wick's theorem, we construct a unitary isomorphism onto a Fock-like direct sum of weighted antisymmetric $L^2$ spaces, thus giving an explicit description of the space of extensive observables (Proposition~\ref{prop:decomposition} and Theorem~\ref{theorem:isomorphism}). We show how Heisenberg evolution induces a strongly continuous unitary group acting by phase multiplication on each particle-hole sector (Theorem~\ref{thm:unitary}). Then, we obtain an exact characterization of the space of extensive conserved charges; under the isomorphism, this amounts to the space of charges formally of the form \eqref{Wintro}, for all $g(k)$ within a weighted $L^2$ space, with weight $f(k)(1-f(k))$ where $f(k)$ is the Fermi-Dirac distribution (Theorem \ref{thm:H_inv_is_H1}). Importantly, we show that {\em there are no non-trivial pseudolocal charges} (Proposition \ref{prop:completeness_basis}). As an application, we show a hydrodynamic projection formula (Theorem~\ref{thm:hydrodynamic_projection}). This amounts to a combination of the general projection formula established in \cite[Th. 3.2.II]{doyon_hydrodynamic_2022} along with the solution to the linearised Euler equation established in \cite[Th. 3.3.II]{doyon_hydrodynamic_2022}, in a form where the flux Jacobian is diagonalised; we observe that the group velocity from the dispersion relation of our model gives the hydrodynamic mode velocities (the spectrum of the flux Jacobian). From this, we show saturation of the Mazur bound, and evaluate the Drude weight of the particle current.

The paper is organised as follows. In Section \ref{sectOveriew}, we provide an overview of the setup and of our main results. In Section \ref{sectMath}, we give the full mathematical setup, including the crucial known theorems for our free-fermion Hamiltonians. In Sections \ref{sec:fluctuation_form} and \ref{sectExtensive}, we explicitly construct the Hilbert space of extensive observables, along with the induced time evolution. In Section \ref{sectCons}, we construct the space of extensive conserved charges. Finally, in Section \ref{sectAppli} we develop the applications, including the hydrodynamic projection formula.

\section{Overview of results}\label{sectOveriew}

We consider a  free fermion chain with nearest-neighbour hopping $H = J \sum_{x \in \Z} (a_x^* a_{x+1} + a_{x+1}^* a_x)$,
described by the dynamical system $(\mathfrak{U}, \tau_t)$, where $\mathfrak{U} = \mathrm{CAR}(\ell^2(\Z))$ is the canonical anticommutation relations (CAR) $C^*$-algebra generated by the site creation and annihilation operators $a_x^*, a_x$ ($x \in \Z$), $\mathfrak{U}_{\mathrm{loc}} \subset \mathfrak{U}$ is the algebra of local observables, $\tau_x$ ($x \in \Z$) is the spatial translation automorphism ($\tau_x(a_y) = a_{y+x}$), and $\tau_t$ ($t \in \R$) is the Heisenberg time evolution. The system is in the unique $(\tau_t, \beta)$-KMS state $\omega_\beta$ at inverse temperature $0 < \beta < \infty$, which is a translation, time, and $U(1)$ invariant quasi-free state, characterised by the Fermi--Dirac distribution $f(k) = (1 + e^{\beta\epsilon(k)})^{-1}$ and $\tilde{f}(k) = 1 - f(k)$, where $\epsilon(k) = 2J\cos k$ is the single-particle dispersion, where $k \in \mathbb{T} = [-\pi, \pi)$.

Writing $\langle A, B \rangle_c := \omega_\beta(AB) - \omega_\beta(A)\omega_\beta(B)$ for the connected correlation function, our starting point is the macroscopic fluctuation form on the algebra of local, particle-number preserving observables,
\begin{equation} \label{eq:inner_product_overview}
\langle A, B \rangle = \sum_{x \in \Z} \big( \omega_\beta(\tau_x(A^*) B) - \omega_\beta(A^*)\omega_\beta(B) \big), \qquad A,B \in \mathfrak{U}_{\mathrm{loc}}^{U(1)},
\end{equation}
which is the correlation between the spatial fluctuations of $A$ and $B$. 

\begin{rema}
    In quantum spin lattice systems \cite{doyon_hydrodynamic_2022,ampelogiannis_long-time_2023}, this form and the Hilbert space of extensive observables are defined on the full local algebra. In fermionic systems, local operators with disjoint supports commute on the even subalgebra $\mathfrak{U}_{\mathrm{loc},e}$, and by the $U(1)$ particle-number superselection rule physical observables belong to the gauge-invariant subalgebra $\mathfrak{U}_{\mathrm{loc}}^{U(1)} \subset \mathfrak{U}_{\mathrm{loc},e}$ (spanned by monomials with equal numbers of creation and annihilation operators). Moreover, because both $\omega_\beta$ and $\tau_t$ are $U(1)$-invariant, sectors of non-zero $U(1)$ charge in $\mathfrak{U}_{\mathrm{loc},e}$ are orthogonal to $\mathfrak{U}_{\mathrm{loc}}^{U(1)}$ under $\langle \cdot, \cdot \rangle$ and dynamically decoupled under $\tau_t$: consequently, for all physical observables $A, B \in \mathfrak{U}_{\mathrm{loc}}^{U(1)}$ (such as local densities, currents, and $U(1)$-symmetric GGE generators), time evolution, Mazur projections, and Euler-scale hydrodynamics take place entirely within the $U(1)$-invariant sector. We therefore restrict throughout to $\mathfrak{U}_{\mathrm{loc}}^{U(1)}$ (noting also that \eqref{eq:inner_product_overview} describes homogeneous, i.e.\ $\tau_1$-translation-invariant, extensive quantities). One can similarly extend our momentum-space construction to the remaining charge sectors of $\mathfrak{U}_{\mathrm{loc},e}$.
\end{rema}

Quotienting $\mathfrak{U}_{\mathrm{loc}}^{U(1)}$ by the null space $\mathcal{N}$ of $\langle \cdot, \cdot \rangle$ (with equivalence relation $A \sim A'$ iff $\langle A' - A, A' - A \rangle = 0$) and completing gives the Hilbert space $\mathcal{H}$ of extensive observables: 
\begin{equation}
   \mathcal{H} = \bar{\mathcal{V}}, \quad \mathcal{V} = \mathfrak{U}_{\mathrm{loc}}^{U(1)} / \sim  = \mathfrak{U}_{\mathrm{loc}}^{U(1)} / \mathcal{N} , \quad \mathcal{N}= \{ A\in \mathfrak{U}_{\mathrm{loc}}^{U(1)} :  \langle A,A\rangle=0 \}
\end{equation}
Our main results are an explicit description of $\mathcal{H}$ by momentum-space complex-valued functions, of the time evolution on it, and of the extensive conserved charges, leading to the Euler-scale hydrodynamic projection principle \cite{doyon_hydrodynamic_2022, ampelogiannis_long-time_2023}. We state them here in the order in which they are proven; the precise statements and the notation used are in the corresponding sections.

\medskip
\noindent\textbf{1. The null space (Theorem~\ref{thm:null_space}).} An observable $A \in \mathfrak{U}_{\mathrm{loc}}^{U(1)}$ is null, i.e.\ $\langle A, A \rangle = 0$, if and only if
\begin{equation}
A = \omega_\beta(A)\mathbf{1} + \big( O - \tau_1(O) \big)
\end{equation}
for some $O \in \mathfrak{U}_{\mathrm{loc}}^{U(1)}$. The null space $\mathcal{N}$ is therefore spanned by scalars and lattice derivatives (by a telescoping argument, this includes every observable that is a difference of an observable and any finite translation of itself), and nothing else is removed: the quotient $\mathcal{V} = \mathfrak{U}_{\mathrm{loc}}^{U(1)}/\mathcal{N}$ has a basis given by the thermally ordered, anchored monomials $[:A_{0,W,Z}:_\omega]$. We denote canonically ordered monomials 
\begin{equation}
    A_{W,Z} = \prod_{w \in W} a_w^* \prod_{z \in Z} a_z
\end{equation}
with finite index sets $W, Z \subset \Z$ without multiplicities (which we will see as strictly increasing sequences). We call $A_{W,Z}$ \emph{anchored} (denoted $A_{0,W,Z}$) if its leftmost creation site is at the origin ($\min W = 0$), and write $:A_{0,W,Z}:_\omega$ for its \emph{thermal normal ordering} with respect to $\omega = \omega_\beta$, obtained by subtracting all internal Wick contractions (so that $\omega_\beta(:A_{0,W,Z}:_\omega) = 0$). 

\medskip
\noindent\textbf{2. Monomial basis for the quotient space {(Theorem~\ref{thm:quotient_basis})}.}
Since quotienting by $\mathcal{N}$ eliminates scalars and identifies every local operator with its spatial translates, the equivalence classes 
\begin{equation}
    \{ [:A_{0,W,Z}:_\omega] \} \text{ form a Hamel basis of } \mathcal{V} = \mathfrak{U}_{\mathrm{loc}}^{U(1)}/\mathcal{N}
\end{equation}
with monomials of different particle-hole degree $|W| = |Z|$ mutually orthogonal under $\langle \cdot, \cdot \rangle$.

\medskip
\noindent\textbf{3. Explicit Hilbert space (Proposition~\ref{prop:decomposition} and Theorem~\ref{theorem:isomorphism}).} Using the determinantal form of Wick's theorem, the form between monomials splits into contributions from the number $P$ of particle-hole ``bridges'' between the two observables, each a weighted $L^2$ inner product over momenta. This yields a unitary isomorphism $\overline{\Phi}$:
\begin{equation}
\overline{\Phi} : \mathcal{H} = \overline{\mathcal{V}} \;\xrightarrow{\;\sim\;}\; \mathcal{H}_{\rm macro} = \bigoplus_{P=1}^\infty \mathcal{H}_P, \qquad \mathcal{H}_P = L^2_{\mathrm{anti}}\big(\Sigma_P, d\mu_P\big) 
\end{equation}
where $\Sigma_P = \{(k,q) \in \mathbb{T}^{2P} : \sum_m k_m \equiv \sum_m q_m \} \simeq \mathbb{T}^{2P-1}$ is the $(2P-1)$-dimensional torus of $P$ particle momenta $k$ and $P$ hole momenta $q$ with total momentum conserved, the functions are antisymmetric in the $k$'s and in the $q$'s separately, and $d\mu_P = \frac{1}{(P!)^2 (2\pi)^{2P-1}} \prod_{m=1}^P f(k_m)\tilde{f}(q_m)\, d\sigma_P$, where $d\sigma_P = d^P k\, d^{P-1} q'$ is the $(2P-1)$-dimensional Lebesgue measure on $\Sigma_P \simeq \mathbb{T}^{2P-1}$, with $f$ the Fermi-Dirac distribution and $\tilde f = 1-f$. A thermally ordered monomial with $P$ creation and $P$ annihilation operators is mapped to a Slater-determinant function in the sector $\mathcal{H}_P$. In particular, we define the linear map $\Phi = \bigoplus_{P=1}^\infty \Phi_P : \mathcal{V} \to \mathcal{H}_{\rm macro} := \bigoplus_{P=1}^\infty \mathcal{H}_P$ (Definition~\ref{def:Phi_map}) by mapping each anchored, thermally ordered $P$-pair basis element $[:A_{0,W,Z}:_\omega]$ ($W = \{w_1 < \dots < w_P\}$, $Z = \{z_1 < \dots < z_P\}$) strictly into the $P$-th sector as a product of Slater determinants,
\begin{equation}
    \Phi_N\big([:A_{0,W,Z}:_\omega]\big)(k, q) = \delta_{N, P} \det_{1 \le a,b \le P}\!\big(e^{-i q_a w_b}\big) \det_{1 \le c,d \le P}\!\big(e^{i k_c z_d}\big)
\end{equation}
and extending linearly to $\mathcal{V}$.  Then $\Phi$ is an isometry ($\langle [A], [B] \rangle = \langle \Phi([A]), \Phi([B]) \rangle_{\mathcal{H}_{\rm macro}}$) with dense image in $\mathcal{H}_{\rm macro}$, and therefore extends uniquely by continuity to a unitary isomorphism $\overline{\Phi}$.
The relations between the spaces involved are summarised in the following diagram.

\[
\begin{tikzcd}[column sep=3.5em, row sep=3em]
  \mathfrak{U}_{\mathrm{loc}}^{U(1)}
    \arrow[r, twoheadrightarrow, "\pi"]
    \arrow[d, hook, "{\lVert\cdot\rVert_{C^*}}"'] &
  \mathcal{V} := \mathfrak{U}_{\mathrm{loc}}^{U(1)} / \mathcal{N}
    \arrow[r, "\Phi", "\sim"']
    \arrow[d, hook, "{\langle\cdot,\cdot\rangle}"'] &
  \Phi(\mathcal{V})
    \arrow[d, hook, "{\langle\cdot,\cdot\rangle_{\mathcal{H}_{\mathrm{macro}}}}"] \\
  \mathfrak{U} &
  \overline{\mathcal{V}}
    \arrow[r, "\overline{\Phi}", "\sim"'] &
  \mathcal{H}_{\mathrm{macro}} = \oplus L^2_{\mathrm{anti}} (\mathbb{T}^{2P-1}, dμ_P)
\end{tikzcd}
\]
\medskip
\noindent\textbf{4. Time evolution (Theorem~\ref{thm:unitary}).}  Because $\tau_t(A)$ is not strictly local for $t \neq 0$, we induce the macroscopic dynamics by spatially truncating the single-particle propagation $\tau_t(a_x^*), \tau_t(a_x)$ in $\tau_t(:A_{0,W,Z}:_\omega)$ to a finite box $[-R, R]$, obtaining strictly local approximants $A_{0,W,Z}^{(R)}(t) \in \mathfrak{U}_{\mathrm{loc}}^{U(1)}$ whose equivalence classes converge in $\mathcal{H}$ as $R \to \infty$. Extending linearly and by continuity gives a strongly continuous unitary group $U(t)$ on $\mathcal{H}$ that is compatible with microscopic dynamical correlations: $\langle [A], U(t)[B] \rangle = \sum_{x \in \Z} \langle \tau_x(A^*), \tau_t(B) \rangle_c$ for all $A, B \in \mathfrak{U}_{\mathrm{loc}}^{U(1)}$. We transfer the time evolution under the isomorphism $\overline{\Phi}$, $U_\Phi(t) := \overline{\Phi}\, U(t)\, \overline{\Phi}^{-1} = e^{it\mathbb{H}}$ (with self-adjoint generator $\mathbb{H}$) and show that it acts on each sector $\mathcal{H}_P$ by multiplication:
\begin{equation}
(U_\Phi(t) \Psi_P)(k,q) = e^{it\Delta\epsilon_P(k,q)} \Psi_P(k,q), \qquad \Delta\epsilon_P(k,q) = \sum_{m=1}^P \big(\epsilon(q_m) - \epsilon(k_m)\big), \qquad \Psi_P \in \mathcal{H}_P.
\end{equation}

\medskip
\noindent\textbf{5. Extensive conserved charges (Theorem~\ref{thm:H_inv_is_H1}, Corollary~\ref{cor:weak_decay}, Propositions~\ref{prop:completeness_basis} and~\ref{prop:GGE_realization}).}
Defining the space of extensive conserved charges as the $U(t)$-invariant subspace $\mathcal{Q} := \{ \Psi \in \mathcal{H} \mid U(t)\Psi = \Psi \; \forall t \in \mathbb{R} \}$, we show that for every multi-particle-hole sector $P \ge 2$ the zero-energy locus $\{\Delta\epsilon_P = 0\} \subset \Sigma_P$ (and in fact the preimage $\Delta\epsilon_P^{-1}(B)$ of every Lebesgue-null Borel set $B \subset \mathbb{R}$, in particular every energy level set) has $\mu_P$-measure zero. Consequently, all sectors $P \ge 2$ carry purely absolutely continuous spectrum, contain no non-zero conserved elements, and decay weakly to zero as $|t| \to \infty$, while the conserved subspace coincides exactly with the single-particle-hole sector:
\begin{equation}
\overline{\Phi}(\mathcal{Q}) = \mathcal{H}_1 = L^2\!\left(\mathbb{T},\, f(k)\tilde{f}(k)\frac{dk}{2\pi}\right), \qquad \mathcal{Q} = \overline{\Phi}^{-1}(\mathcal{H}_1).
\end{equation}
Moreover, $\mathcal{Q}$ is densely spanned by the strictly local quadratic densities $\{[a_r^* a_0] \mid r \in \mathbb{Z}\}$ (establishing the absence of non-trivial pseudolocal charges), and rigorously realizes all formal free-fermion GGE charges $Q(g) = \int_{-\pi}^{\pi} \frac{dk}{2\pi}\, g(k)\, c_k^* c_k$ with $g \in L^2(\mathbb{T}, f\tilde{f}\frac{dk}{2\pi})$ via local truncations, with $\overline{\Phi}(Q(g)) = \frac{1}{2\pi} g$.

\medskip
\noindent\textbf{6. Hydrodynamic projection (Theorem~\ref{thm:hydrodynamic_projection}).} 
Let $\mathbb{P}_{\rm inv} : \mathcal{H} \to \mathcal{Q}$ denote the orthogonal projection onto the space of extensive conserved charges (so that $\overline{\Phi}(\mathbb{P}_{\rm inv}[A]) = \Phi_1([A])$). For all $A, B \in \mathfrak{U}_{\mathrm{loc}}^{U(1)}$ and $k \in \mathbb{R}$, the Euler-scale correlation $\mathcal{S}(k;A,B) = \lim_{T\to\infty}\frac{1}{T}\int_0^T dt \sum_{x} e^{ik x/t} \langle \tau_x(\tau_t(A))^*, B \rangle_c$ exists and
\begin{equation}
\mathcal{S}(k; A, B) = \int_{-\pi}^{\pi} \frac{dp}{2\pi}\, f(p)\tilde f(p)\, \overline{\Phi_1([A])(p)}\, \Phi_1([B])(p)\, e^{ik v(p)}, \qquad v(p) = \epsilon'(p),
\end{equation}
i.e.\ it factors through the projection onto $\mathcal{Q}$. At $k=0$ this is the Mazur bound, which is saturated by the bilinear charges, and it gives for instance the Drude weight of the particle current (Corollary~\ref{cor:mazur_drude}):
\begin{equation}
D_j = \frac{1}{2}\lVert \mathbb{P}_{\text{inv}}[j_0] \rVert^2 = \frac{1}{2} \int_{-\pi}^{\pi} \frac{dp}{2\pi}\, f(p)\tilde{f}(p)\, v(p)^2 > 0.
\end{equation}

\medskip

\section{Mathematical set-up}\label{sectMath}
We follow the algebraic framework of statistical mechanics, based on the classic monographs by Bratteli \& Robinson \cite{bratteli_operator_1987,bratteli_operator_1997} and Araki's \& Moriya's extension of the framework to Fermion lattice systems \cite{araki_2003_fermion_lattice}. In this section, we outline the basic definitions and key properties that we will need to develop our results. We refer the reader to the above references for the complete theory, and proofs of the textbook results stated here.

\subsection{The CAR algebra}

Consider a Fermion chain, with one spinless Fermion at each site $x \in \Z$, described by the CAR algebra over $\ell^2(\Z)$, $\mathfrak{U}= \mathrm{CAR}(\ell^2(\Z))$ which is a UHF  C$^*$ algebra, defined as follows.
\begin{defn} \label{defn:CAR}
    The CAR algebra $\mathfrak{U}= \mathrm{CAR}(\ell^2(\Z))$ is the unital C$^*$ algebra generated by the elements  $\{a(f), a^*(f) \mid f \in \ell^2(\mathbb{Z})\}$, where $f \mapsto a^*(f)$ is linear, $a(f) = a^*(f)^*$, and the canonical anticommutation relations hold:
\begin{equation}
\{a(f), a^*(g)\} = \langle f, g \rangle_{\ell^2} \mathds{1}, \qquad \{a(f), a(g)\} = 0 \qquad \forall f, g \in \ell^2(\mathbb{Z}).
\end{equation}
The single-site operators $a_x := a(e_x)$ and $a_x^* := a^*(e_x)$ ($x \in \mathbb{Z}$), called   annihilation  and  creation operators, respectively, satisfy the  CAR (canonical anticommutation relations):
        \begin{equation}
            \{ a^*_i , a_j \} = δ_{i,j} \mathds 1, \quad \{ a^*_i,a_j^*\} = \{a_i,a_j\}=0
        \end{equation}        
      For each $Λ \subset \Z$ the C$^*$ subalgebra generated by $a_i,a_i^*,\mathds 1$, $i \in Λ$ is denoted  $\mathfrak{U}_Λ$, and  the algebra of local observables is
      \begin{equation}
          \mathfrak{U}_{\mathrm{loc}} = \bigcup_{Λ \in \mathcal{P}_f(\Z)} \mathfrak{U}_{Λ}
      \end{equation}
 which has the unique $C^*$-norm and $\mathfrak{U}= \overline{ \mathfrak{U}_{\mathrm{loc}}}$, where $\mathcal{P}_f(\mathbb{Z})$ is the collection of finite subsets of $\mathbb{Z}$.

Two groups of $^*-$automorphisms will be important in what follows:
\begin{enumerate}
\item The spatial translation group $\{\tau_x\}_{x \in \mathbb{Z}} \subset \mathrm{Aut}(\mathfrak{U})$ acts via $\tau_x(a(f)) := a(S_x f)$ with $(S_x f)_y := f_{y-x}$, i.e.\  $\tau_x(a_y) = a_{y+x}$.
\item The $U(1)$ gauge group  $\{\gamma_\theta\}_{\theta \in \mathbb{R}/2\pi\mathbb{Z}} \subset \mathrm{Aut}(\mathfrak{U})$, which acts via $\gamma_\theta(a^*(f)) := e^{i\theta}a^*(f)$. Its fixed-point subalgebra is $\mathfrak{U}^{U(1)}$ and contains observables with equal number of creation and annihilation operators, preserving the particle number. Its local part is $\mathfrak{U}_{\mathrm{loc}}^{U(1)} := \mathfrak{U}_{\mathrm{loc}} \cap \mathfrak{U}^{U(1)}$ and $\mathfrak{U}_{\Lambda}^{U(1)} := \mathfrak{U}_{\Lambda} \cap \mathfrak{U}^{U(1)}$. 
\end{enumerate}
\end{defn}
 By the above definition, $\mathfrak{U}_{\mathrm{loc}}$ is the (algebraic) linear span of monomials $a_{i_1}^\# a_{i_2}^\#  \ldots  a_{i_n}^\# $, where $a_{i_k}^\# $ is $a_{i_k}^*$ or $a_{i_k}$ for $i_k \in \Z$, and is dense in  $\mathfrak{U}$. However, the full set of monomials is redundant in describing the algebra. It suffices to consider the set of monomials that are both normal ordered, i.e.\ with all creations $a^*$ on the left and annihilations $a$ on the right, and with spatial indices ordered:
 
\begin{prop}[Monomial basis] \label{remark:monomials_span_algebra}
A monomial is canonically ordered if all creation operators appear to the left of all annihilation operators, and the spatial indices within each group are strictly increasing. Consider finite $Λ \subseteq \Z$, $\N_0 \ni N,M \leq |Λ| $, and the spatially ordered index sets over $Λ$: $I = \{ i_1, i_2, \ldots , i_N \}\subset Λ$, $i_1 < i_2 < \ldots < i_N$ and $J = \{ j_1, j_2, \ldots , j_M \} \subset Λ$, $j_1 < j_2 < \ldots < j_M$ (with the convention that an empty product equals $\mathds{1}$, so $A_{\emptyset,\emptyset} = \mathds{1}$). We define the canonically ordered monomials for the index sets $I,J$ as
\begin{equation}
    A_{IJ} = \prod_{i \in I} a^*_i \prod_{j \in J}a_j
\end{equation}
For each finite $\Lambda \subseteq \mathbb{Z}$, the canonically ordered monomials $A_{IJ}$ with $I, J \subseteq \Lambda$ spatially ordered span $\mathfrak{U}_\Lambda$. Consequently, the set $\mathcal{M}_{\mathrm{can}}$ of all (finite) canonically ordered monomials $A_{IJ}$, with $I, J \subset \mathbb{Z}$ finite and spatially ordered, spans $\mathfrak{U}_{\mathrm{loc}}$.
\end{prop}   

\begin{rema}[Canonically ordered monomial notation] \label{remark:monomial_notation}
    We will denote canonically ordered monomials by capital letters with capital subscripts, e.g. $A_{IJ}, B_{XY}, C_{WZ}$ etc. The subscripts will be subsets of $\Z$ with elements denoted by the respective lowercase letter, e.g. $I= \{ i_1 , i_2, \ldots , i_{|I|} \}, X = \{ x_1 , x_2 , \ldots , x_{|X|} \}$ etc.
\end{rema}

The CAR algebra $\mathfrak{U} = \mathrm{CAR}(\ell^2(\Z))$ has a quasi-local structure; the algebras $\mathfrak{U}_Λ = \mathrm{CAR}(\ell^2(Λ))$, for $Λ\in  \mathcal{P}_f(\Z) $ form an increasing net of $C^*$ algebras and the full algebra $\mathfrak{U}$ can be constructed as the inductive limit of this net.
With the automorphism $Θ( a(ψ))= -a(ψ)$, the increasing net $\{ \mathfrak{U}_Λ\}_{Λ\in  \mathcal{P}_f(\Z)}$ and the anti-commutation between algebras at disjoint sets that immediately follow from the above construction, we have the quasi-local structure of  $\mathfrak{U}$, see \cite[Def 2.6.3]{bratteli_operator_1987}. 

\begin{rema}
    For each finite $Λ\subset \Z$, the local subalgebra $\mathfrak{U}_Λ$ is isomorphic to $M_{2^{|Λ|}}(\C)$. $\mathfrak{U}$ together with its individual elements $\{ a_i, a_i^* | i \in \Z\}$   is isomorphic to the UHF algebra $\overline{\bigotimes_{i\in \Z} M_2( \C) }$. 
\end{rema}

Finally, the automorphism $Θ$ defines a grading of the algebra into even and odd elements:
\begin{equation}
    \mathfrak{U} = \mathfrak U _e\oplus \mathfrak U_o  
\end{equation}
where $\mathfrak U_e= \{ A\in \mathfrak U : Θ(A)= A \}$ and $\mathfrak U_o= \{ A\in \mathfrak U : Θ(A)=- A \}$. The even algebra is also referred to as the observable algebra.

\subsection{Free-fermion Hamiltonian and time evolution}
We consider a local Hamiltonian with nearest-neighbour hopping, defined for each finite $Λ\subset \Z$ with hopping parameter $J \in \R^*$
\begin{equation}\label{eq:local_hamiltonian}
  \mathfrak{U}_{\mathrm{loc}}^{U(1)} \ni   H_Λ = J \sum_{x \in Λ} ( a^*_x a_{x+1} + a^*_{x+1} a_x ), \quad Λ \in \mathcal{P}_f( \Z)
\end{equation}

Define the bounded self-adjoint single-particle hopping operator $h \in \mathcal{B}(\ell^2(\mathbb{Z}))$ by $(hf)_x := J(f_{x+1} + f_{x-1})$, which satisfies $\lVert h \rVert \le 2|J|$ and diagonalizes under the Fourier transform $(\mathcal{F}f)(k) = \hat{f}(k) := \sum_{x \in \mathbb{Z}} f_x e^{-ikx}$ as $(\mathcal{F} h \mathcal{F}^{-1}\hat{f})(k) = \epsilon(k)\hat{f}(k)$ with dispersion $\epsilon(k) := 2J\cos k$. Likewise, for each $\Lambda \in \mathcal{P}_f(\mathbb{Z})$, let $h_\Lambda \in \mathcal{B}(\ell^2(\mathbb{Z}))$ be the finite-rank self-adjoint operator with matrix elements
\begin{equation}
\langle e_u, h_\Lambda e_v \rangle_{\ell^2} := J \sum_{x \in \Lambda} \big(\delta_{u, x}\delta_{v, x+1} + \delta_{u, x+1}\delta_{v, x}\big),
\end{equation}
so that $H_\Lambda = \sum_{u, v \in \mathbb{Z}} \langle e_u, h_\Lambda e_v \rangle_{\ell^2} a_u^* a_v$ and $\lVert h_\Lambda \rVert \le 2|J|$ uniformly in $\Lambda \in \mathcal{P}_f(\mathbb{Z})$.

For each $\Lambda \in \mathcal{P}_f(\mathbb{Z})$ and $t \in \mathbb{R}$, the finite-volume Heisenberg time evolution is the inner $*$-automorphism $\tau_t^\Lambda \in \mathrm{Aut}(\mathfrak{U})$ given by $\tau_t^\Lambda(A) := e^{itH_\Lambda} A e^{-itH_\Lambda}$. Then, for every $\Lambda \in \mathcal{P}_f(\mathbb{Z})$, $t \in \mathbb{R}$, and $f \in \ell^2(\mathbb{Z})$,
\begin{equation} \label{eq:finite_vol_evol}
\tau_t^\Lambda(a^*(f)) = a^*(e^{ith_\Lambda} f), \qquad \tau_t^\Lambda(a(f)) = a(e^{ith_\Lambda} f).
\end{equation}

The existence of the infinite-volume limit of the dynamics for interacting fermion lattice models is a standard  result in literature, see \cite[Theorem 1.1]{matsui_1996_fermions} and the more modern and general statements \cite[Corollary 5.2]{bru_2017_LR}, \cite[Proposition 3.7]{bru_2021_fermions}. Along with a simple calculation for the time evolution on the site generators, we have the following:

\begin{theorem}[Existence of the Thermodynamic Limit Dynamics]\label{thm:TD_limit_dynamics}
There exists a unique strongly continuous one-parameter $*$-automorphism group $\{\tau_t\}_{t \in \mathbb{R}} \subset \mathrm{Aut}(\mathfrak{U})$ (i.e., $t \mapsto \tau_t(A)$ is norm-continuous for each $A \in \mathfrak{U}$) such that
\begin{enumerate}
\item $\tau_t(a^*(f)) = a^*(e^{ith} f)$ and $\tau_t(a(f)) = a(e^{ith} f)$ for all $f \in \ell^2(\mathbb{Z})$ and $t \in \mathbb{R}$;
\item for every $A \in \mathfrak{U}$ and every $T > 0$,
\begin{equation}
\lim_{\Lambda \uparrow \mathbb{Z}} \sup_{|t| \le T} \lVert \tau_t^\Lambda(A) - \tau_t(A) \rVert_{\mathfrak{U}} = 0,
\end{equation}
where the limit is taken along the directed net $\mathcal{P}_f(\mathbb{Z})$ ordered by inclusion;
\item on site generators, we have
\begin{equation}
\tau_t(a_w^*) = \sum_{u \in \mathbb{Z}} \mathcal{K}_t(u - w)\, a_u^*, \qquad \tau_t(a_z) = \sum_{v \in \mathbb{Z}} \overline{\mathcal{K}_t(v - z)}\, a_v,
\end{equation}
converging in $\mathfrak{U}$-norm, with dynamical kernel 
\begin{equation} \label{eq:dynamical_kernel}
    \mathcal{K}_t(x) := \int_{-\pi}^{\pi} \frac{dp}{2\pi}\, e^{ipx + i\epsilon(p)t}
\end{equation}
Moreover, $\tau_t$ commutes with $\tau_x$ ($x \in \mathbb{Z}$) and $\gamma_\theta$.
\end{enumerate}
\end{theorem}

 Note that for our specific model we don't necessarily need to use the general results cited above, as we can directly show existence of the limit and explicitly calculate it from the definition of \eqref{eq:finite_vol_evol}. The thermodynamic limit of time evolution is shown to exist after proving a Lieb-Robinson type bound (see Lemma~\ref{lem:K_decay} and Theorem~\ref{thm:lieb_robinson} below) for the finite-volume evolution, and using the bound to prove existence of the infinite volume limit. It would be a simple matter to show an LR bound for the finite-volume analogue of the dynamical kernel \eqref{eq:dynamical_kernel} and prove points 1 and 2 from the above theorem directly, but this is beyond our present scope. Besides being essential for proving existence of the dynamics, LR bounds provide local approximations of time-evolved observables (and establish the rapid spatial decay of $\mathcal{K}_t$, which we will use in Subsection~\ref{sec:time_evol}). We proceed to state a simple LR bound for $\mathcal{K}_t$, and the respective bound for the commutator of observables in $\mathfrak{U}^{U(1)}$.

\begin{lemma}[Exponential Decay Outside the Light Cone]\label{lem:K_decay}
For every $\kappa > 0$, $x \in \mathbb{Z}$, and $t \in \mathbb{R}$, the dynamical kernel satisfies
\begin{equation}
|\mathcal{K}_t(x)| \le e^{-\kappa(|x| - v_\kappa |t|)}, \qquad v_\kappa := 2|J|\frac{\sinh\kappa}{\kappa}.
\end{equation}
Note that $\lim_{\kappa \to 0} v_\kappa = 2|J| =: v_{\max}$ (the Lieb--Robinson velocity). In particular, $\mathcal{K}_t \in \ell^1(\mathbb{Z}) \cap \ell^2(\mathbb{Z})$ for every $t \in \mathbb{R}$.
\end{lemma}

\begin{theorem}[Local Approximation and Lieb--Robinson Commutator Bound]\label{thm:lieb_robinson}
For any finite subset $X \subset \mathbb{Z}$ and $r \in \mathbb{N}_0$, let $X_r := \{u \in \mathbb{Z} \mid \operatorname{dist}(u, X) \le r\}$.
\begin{enumerate}
\item For every $A \in \mathfrak{U}_X$, there exists a constant $C_A > 0$ and, for each $r \in \mathbb{N}_0$ and $t \in \mathbb{R}$, an approximant $A^{(r)}(t) \in \mathfrak{U}_{X_r}$ (belonging to $\mathfrak{U}_{X_r}^{U(1)}$ if $A \in \mathfrak{U}_X^{U(1)}$) such that for all $\kappa > 0$,
\begin{equation}
\lVert \tau_t(A) - A^{(r)}(t) \rVert_{\mathfrak{U}} \le C_A\, \big(1 - e^{-2\kappa}\big)^{-1/2}\, e^{-\kappa(r + 1 - v_\kappa |t|)}.
\end{equation}
\item For any finite sets $X, Y \subset \mathbb{Z}$ with $d := \operatorname{dist}(X, Y) \ge 1$ and any $U(1)$-invariant (hence even) observables $A \in \mathfrak{U}_X^{U(1)}$, $B \in \mathfrak{U}_Y^{U(1)}$,
\begin{equation}
\lVert [\tau_t(A), B] \rVert_{\mathfrak{U}} \le 2 C_A \lVert B \rVert_{\mathfrak{U}}\, \big(1 - e^{-2\kappa}\big)^{-1/2}\, e^{-\kappa(d - v_\kappa |t|)} \qquad \forall \kappa > 0,\; t \in \mathbb{R}.
\end{equation}
\end{enumerate}
\end{theorem}


\subsection{The quasi-free thermal KMS state}
A state over $\mathfrak{U}$ is a positive linear functional, normalised to $1$. Space invariance of a  state $ω$ is characterised by the property
\begin{equation}
    ω \circ τ_x = ω , \forall x \in \Z
\end{equation}
 A state $ω$ is called gauge-invariant when 
\begin{equation}
    ω \circ γ_θ = ω, \forall θ \in \R
\end{equation}
A gauge-invariant state vanishes on monomials with different number of creation and annihilation operators. It is immediate that every gauge-invariant state is also even, which means that it vanishes on all odd monomials.

An even state is called quasi-free if it is completely determined by its two point functions \cite[Section 5.2]{bratteli_operator_1997}.

\begin{defn}[quasi-free state] \label{defn:quasi-free}
    An even state $ω$ of $\mathfrak{U}$ is called quasi-free if, and only if, 
\begin{equation} \label{eq:quasi-free}
    ω( A_1 A_2 \cdots A_{2n} ) = \sum_{π} (-1)^{|π|} \prod_{k=1}^n ω( A_{π(2k-1)} A_{π(2k)} ) 
\end{equation}
for any $n\geq2$, any $x_1,\ldots, x_{2n} \in \Z$, and any set of basis generators $A_1, \ldots, A_{2n}$, with $A_i \in \{ a_{x_i}, a_{x_i}^* \}$. Here, the sum is over all ordered pairings $π$ of $\{1,\ldots , 2n\}$, i.e.\ over partitions $π\in \mathcal{S}_{2n}$ into pairs with $π(2k-1)< π(2k)$ and $π(2k-1)<π(2k+1)$.
\end{defn}

\begin{theorem}[Gauge-Invariant Quasi-Free States]\label{thm:quasi_free}
For every bounded self-adjoint operator $T \in \mathcal{B}(\ell^2(\mathbb{Z}))$ satisfying $0 \le T \le \mathbf{1}$, there exists a unique $U(1)$-gauge-invariant state $\omega_T$ on $\mathfrak{U}$ such that, for all $m, n \in \mathbb{N}_0$ and all $f_1, \dots, f_m, g_1, \dots, g_n \in \ell^2(\mathbb{Z})$,
\begin{equation}\label{eq:qf_det}
\omega_T\big(a^*(f_1)\cdots a^*(f_m)\, a(g_n)\cdots a(g_1)\big) = \delta_{m, n} \det_{1 \le i, j \le m} \langle g_j, T f_i \rangle_{\ell^2},
\end{equation}
with $\omega_T(\mathbf{1}) = 1$. Any such state $\omega_T$ is quasi-free in the sense of Definition~\ref{defn:quasi-free} and is called the \emph{gauge-invariant quasi-free state} with single-particle symbol (or covariance) $T$ \cite[Section~5.2.3]{bratteli_operator_1997}, \cite{powers_stormer_1970, araki_1970_quasifree}. Conversely, every gauge-invariant quasi-free state (and hence every gauge-invariant state satisfying \eqref{eq:qf_det}) arises from a unique operator $T \in \mathcal{B}(\ell^2(\mathbb{Z}))$ with $0 \le T \le \mathbf{1}$.
\end{theorem}
Quasi-freeness is defined by the vanishing of all odd expectations and all higher ($n \ge 3$) fermionic ($\mathbb{Z}_2$-graded) truncated (cumulant) correlation functionals of the site generators $A_1, \dots, A_n$, so that the state is uniquely determined by its two-point function. This is essentially the algebraic formulation of Wick's theorem, which reduces arbitrary $n$-point correlation functions to determinants of two-point functions. This mirrors centered Gaussian probability measures, which are likewise characterized by vanishing cumulants of order $n \ge 3$: quasi-freeness, Gaussianness and Wick's theorem are equivalent properties.  We summarise the connection between quasi-freeness and Wick's theorem, which we will use in our calculations in Section~\ref{sec:fluctuation_form} and Subsection~\ref{sec:hydro_proj}, in the following proposition.

\begin{prop}[Wick's Theorem]\label{prop:wick}
Let $\omega_T$ be a gauge-invariant quasi-free state on $\mathfrak{U} = \mathrm{CAR}(\ell^2(\mathbb{Z}))$ with symbol $0 \le T \le \mathbf{1}$.
\begin{enumerate}
\item Let $A_1, \dots, A_L$ be site generators with $A_\alpha \in \{a_{x_\alpha}^*, a_{x_\alpha}\}$ ($x_\alpha \in \mathbb{Z}$). Then $\omega_T(A_1 \cdots A_L) = 0$ whenever the number $m$ of creation operators differs from the number $n$ of annihilation operators. If $m = n = K$ (so $L = 2K$), with creation operators at positions $1 \le \alpha_1 < \dots < \alpha_K \le 2K$ and annihilation operators at positions $1 \le \beta_1 < \dots < \beta_K \le 2K$, then
\begin{equation}
\omega_T(A_1 \cdots A_{2K}) = \operatorname{sgn}(\sigma) \det_{1 \le i, j \le K} K_{i,j}, \qquad K_{i,j} := \begin{cases} \omega_T(A_{\alpha_i} A_{\beta_j}), & \alpha_i < \beta_j, \\ -\omega_T(A_{\beta_j} A_{\alpha_i}), & \beta_j < \alpha_i, \end{cases}
\end{equation}
where $\sigma$ is the permutation mapping $(1, \dots, 2K)$ to $(\alpha_1, \dots, \alpha_K, \beta_K, \dots, \beta_1)$.
\item For any two $U(1)$-monomials in the site basis,
\begin{equation}
X = a_{u_1}^* \cdots a_{u_M}^*\, a_{v_M} \cdots a_{v_1}, \qquad Y = a_{w_1}^* \cdots a_{w_N}^*\, a_{z_N} \cdots a_{z_1}
\end{equation}
($u_i, v_j, w_c, z_d \in \mathbb{Z}$), one has $\omega_T(X) = \det M^X$, $\omega_T(Y) = \det M^Y$, and
\begin{equation}
\omega_T(XY) = \det \mathbf{C}, \qquad \mathbf{C} := \begin{pmatrix} M^X & B^{XY} \\ -B^{YX} & M^Y \end{pmatrix},
\end{equation}
where the block matrices have entries $M^X_{i,j} = \omega_T(a_{u_i}^* a_{v_j})$, $M^Y_{c,d} = \omega_T(a_{w_c}^* a_{z_d})$, $B^{XY}_{i,d} = \omega_T(a_{u_i}^* a_{z_d})$, and $B^{YX}_{c,j} = \omega_T(a_{v_j} a_{w_c}^*)$ ($1 \le i,j \le M$, $1 \le c,d \le N$). In particular, the connected two-point correlator $\langle X, Y \rangle_c := \omega_T(XY) - \omega_T(X)\omega_T(Y)$ is
\begin{equation}
\langle X, Y \rangle_c = \det \mathbf{C} - \det(M^X)\det(M^Y).
\end{equation}
(If $X$ or $Y$ is ordered with non-reversed annihilation indices $a_{v_1}\cdots a_{v_M}$ or $a_{z_1}\cdots a_{z_N}$, the determinant formulas acquire the transposition signs $(-1)^{M(M-1)/2}$ and $(-1)^{N(N-1)/2}$, respectively.)
\end{enumerate}
\end{prop}
Part~(1) of Proposition~\ref{prop:wick} is the standard determinantal form of Wick's theorem for gauge-invariant quasi-free states on the CAR algebra \cite[Section~5.2.3]{bratteli_operator_1997}, \cite{powers_stormer_1970, araki_1970_quasifree} (see also \cite{gaudin_1960_wick}), while part~(2) follows directly as a block-matrix rewriting for pairs of $U(1)$-invariant monomials. For completeness, a self-contained proof of both parts starting directly from the ordered-pairings expansion \eqref{eq:quasi-free} is given in Appendix~\ref{app:wick_proof}.

Thermal equilibrium is described rigorously by the KMS condition. Araki's paper \cite{araki_2003_fermion_lattice} establishes equivalence between the Gibbs, KMS and variational conditions for thermal equilibrium. Here, we will directly consider the system to be in the unique finite temperature KMS equilibrium state, defined as follows \cite[Section 5.3]{bratteli_operator_1997}.

\begin{defn}[KMS Equilibrium State]\label{def:KMS_condition}
Fix an inverse temperature $0 < \beta < \infty$. A state $\omega$ on $\mathfrak{U}$ is called a \emph{$(\tau_t, \beta)$-KMS state} if for every pair $A, B \in \mathfrak{U}$ there exists a function $F_{A, B}$ bounded and continuous on the strip $\{z \in \mathbb{C} \mid 0 \le \operatorname{Im} z \le \beta\}$, analytic in the open strip $\{z \in \mathbb{C} \mid 0 < \operatorname{Im} z < \beta\}$, and satisfying the boundary conditions
\begin{equation}
F_{A, B}(t) = \omega\big(A\, \tau_t(B)\big), \qquad F_{A, B}(t + i\beta) = \omega\big(\tau_t(B)\, A\big) \qquad \forall t \in \mathbb{R}.
\end{equation}
\end{defn}

In { \cite[Section~5.3.1, Example~5.3.20]{bratteli_operator_1997}} it is established that the KMS state, as defined above, is unique, space and time invariant and in fact the unique gauge-invariant quasi-free state for $(\mathbf{1} + e^{\beta h})^{-1}$. These will be the essential properties on which the main results of our work rely; we summarise them in the following theorem.

\begin{theorem}[Existence, Uniqueness, and Properties of the KMS State]\label{thm:KMS_uniqueness}
For every $0 < \beta < \infty$, there exists a \emph{unique} $(\tau_t, \beta)$-KMS state $\omega_\beta$ on $\mathfrak{U}$. It is the gauge-invariant quasi-free state $\omega_\beta = \omega_{T_\beta}$ with Fermi--Dirac single-particle covariance operator
\begin{equation}
T_\beta := (\mathbf{1} + e^{\beta h})^{-1} \in \mathcal{B}(\ell^2(\mathbb{Z})).
\end{equation}
Furthermore, $\omega_\beta$ satisfies the following properties:
\begin{enumerate}
\item \emph{Bounds and faithfulness:} Since $\lVert h \rVert \le 2|J|$, one has $c_\beta^{-} \mathbf{1} \le T_\beta \le c_\beta^{+} \mathbf{1}$ where $c_\beta^{\pm} := (1 + e^{\mp 2\beta|J|})^{-1} \in (0, 1)$; in particular, $\omega_\beta$ is faithful on $\mathfrak{U}$.
\item \emph{Invariance and mixing:} $\omega_\beta$ is $\tau_x$-, $\gamma_\theta$-, and $\tau_t$-invariant, extremal among $(\tau_t, \beta)$-KMS states (a factor state), and strongly mixing with respect to both spatial translations $\tau_x$ and time evolution $\tau_t$:
\begin{equation}
\lim_{|x| \to \infty} \omega_\beta\big(A\, \tau_x(B)\big) = \omega_\beta(A)\omega_\beta(B), \qquad \lim_{|t| \to \infty} \omega_\beta\big(A\, \tau_t(B)\big) = \omega_\beta(A)\omega_\beta(B)
\end{equation}
for all $A, B \in \mathfrak{U}^{U(1)}$ (and in fact for all $A, B \in \mathfrak{U}$ upon $\mathbb{Z}_2$-grading).
\item \emph{Thermodynamic limit of finite-volume Gibbs states:} For any increasing net  $\Lambda \uparrow \mathbb{Z}$ in $\mathcal{P}_f(\mathbb{Z})$, the local Gibbs states $\omega_\beta^\Lambda(A) := \mathrm{Tr}\big(e^{-\beta H_\Lambda} A\big)/\mathrm{Tr}(e^{-\beta H_\Lambda})$ on $\mathfrak{U}_{\Lambda \cup (\Lambda+1)}$  weak-$^*$converge to $\omega_\beta$.

\end{enumerate}
\end{theorem}

By quasi-freeness, the $(\tau_t, \beta)$-KMS state $\omega_\beta$ is completely calculable based on Wick's theorem, Proposition \ref{prop:wick}, built from
\begin{equation}
M^X_{i,j} = G(v_j - u_i), \quad M^Y_{c,d} = G(z_d - w_c), \quad B^{XY}_{i,d} = G(z_d - u_i), \quad B^{YX}_{c,j} = \bar{G}(w_c - v_j),
\end{equation}
where $G(r) = \omega_\beta(a_0^* a_r)$ and $\bar{G}(r) = \omega_\beta(a_0 a_r^*) = \delta_{r,0} - G(-r)$.
\subsection{Two-point correlators and clustering}

Under the  Fourier transform $(\mathcal{F} f)(k) = \sum_{x \in \mathbb{Z}} f_x e^{-ikx}$ from $\ell^2(\mathbb{Z})$ onto $L^2(\mathbb{T}, \frac{dk}{2\pi})$ ($\mathbb{T} = [-\pi, \pi)$), the covariance operator $T_\beta = (\mathbf{1} + e^{\beta h})^{-1}$ is diagonalized to multiplication by the Fermi--Dirac distribution
\begin{equation}
f(k) := \big(1 + e^{\beta\epsilon(k)}\big)^{-1}, \qquad \tilde{f}(k) := 1 - f(k) = \big(1 + e^{-\beta\epsilon(k)}\big)^{-1}, \qquad \epsilon(k) = 2J\cos k.
\end{equation}
Since $0 < \beta < \infty$ and $|\epsilon(k)| \le 2|J|$, these weights satisfy the uniform bounds
\begin{equation}\label{eq:weight_bounds}
    0 < c_\beta^- \le f(k), \tilde{f}(k) \le c_\beta^+ < 1, \qquad 0 < c_\beta \le f(k)\tilde{f}(k) \le \frac{1}{4} \qquad \forall k \in \mathbb{T},
\end{equation}
where $c_\beta^\pm := (1 + e^{\mp 2\beta|J|})^{-1}$ and $c_\beta := c_\beta^- c_\beta^+ = (4\cosh^2(\beta|J|))^{-1}$.

\begin{prop}[Two-Point functions of $ω_β$]\label{prop:correlators}
Let $0 < \beta < \infty$ and let $\omega_\beta$ be the unique $(\tau_t, \beta)$-KMS state on $\mathfrak{U}$.
\begin{enumerate}
\item \emph{Single-particle representation:} For all $f, g \in \ell^2(\mathbb{Z})$ and $t \in \mathbb{R}$,
\begin{align}
\omega_\beta\big(\tau_t(a^*(f))\, a(g)\big) &= \big\langle g,\, e^{ith}(\mathbf{1} + e^{\beta h})^{-1} f \big\rangle_{\ell^2}, \\
\omega_\beta\big(\tau_t(a(g))\, a^*(f)\big) &= \big\langle g,\, e^{-ith}(\mathbf{1} + e^{-\beta h})^{-1} f \big\rangle_{\ell^2},
\end{align}
while all anomalous contractions $\omega_\beta(\tau_t(a^*(f))a^*(g))$ and $\omega_\beta(\tau_t(a(f))a(g))$ vanish identically.
\item \emph{Momentum-space correlators:} In the distributional sense on $\mathbb{T}$, the momentum operators $c_k, c_k^*$ (related formally to the site generators by $a_x = \frac{1}{\sqrt{2\pi}} \int_{-\pi}^\pi dk\, e^{ikx} c_k$) satisfy
\begin{equation}
\omega_\beta(c_k^* c_q) = \delta(k - q)\, f(k), \qquad \omega_\beta(c_k c_q^*) = \delta(k - q)\, \tilde{f}(k), \qquad \omega_\beta(c_k^* c_q^*) = \omega_\beta(c_k c_q) = 0.
\end{equation}
\item \emph{Position-space static propagators:} Defining $G(r) := \omega_\beta(a_0^* a_r)$ and $\bar{G}(r) := \omega_\beta(a_0 a_r^*)$ for $r \in \mathbb{Z}$, one has $\omega_\beta(a_w^* a_z) = G(z - w)$ and $\omega_\beta(a_v a_w^*) = \bar{G}(w - v)$, with explicit integral representations
\begin{equation}
G(r) = \int_{-\pi}^{\pi} \frac{dk}{2\pi}\, e^{ikr} f(k), \qquad \bar{G}(r) = \delta_{r, 0} - G(-r) = \int_{-\pi}^{\pi} \frac{dq'}{2\pi}\, e^{iq' r} \tilde{f}(q').
\end{equation}
Because $\epsilon(-k) = \epsilon(k)$ is real and even, $G(-r) = G(r) \in \mathbb{R}$ and $\bar{G}(-r) = \bar{G}(r) \in \mathbb{R}$ for all $r \in \mathbb{Z}$.
\item \emph{Position-space dynamical propagators:} For all $w, z, v \in \mathbb{Z}$ and $t \in \mathbb{R}$,
\begin{align}
\omega_\beta\big(\tau_t(a_w^*)\, a_z\big) &= \int_{-\pi}^{\pi} \frac{dk}{2\pi}\, e^{ik(z-w) + i\epsilon(k)t} f(k), \\
\omega_\beta\big(\tau_t(a_v)\, a_w^*\big) &= \int_{-\pi}^{\pi} \frac{dq}{2\pi}\, e^{iq(v-w) - i\epsilon(q)t} \tilde{f}(q).
\end{align}
\end{enumerate}
\end{prop}

\begin{prop}[Exponential Clustering]\label{prop:clustering}
Let $0 < \beta < \infty$ and $\eta_\beta := \operatorname{arsinh}\!\big(\frac{\pi}{2\beta|J|}\big) > 0$.
\begin{enumerate}
\item For every $0 < \eta < \eta_\beta$, there exists $C_\eta > 0$ such that
\begin{equation}
|G(r)| \le C_\eta\, e^{-\eta |r|}, \qquad |\bar{G}(r)| \le \delta_{r, 0} + C_\eta\, e^{-\eta |r|} \qquad \forall r \in \mathbb{Z},
\end{equation}
so $G, \bar{G} \in \ell^1(\mathbb{Z}) \cap \ell^2(\mathbb{Z})$.
\item Consequently, $\omega_\beta$ is exponentially clustering on $\mathfrak{U}_{\mathrm{loc}}^{U(1)}$: for any finite subsets $X, Y \subset \mathbb{Z}$ and any $A \in \mathfrak{U}_X^{U(1)}$, $B \in \mathfrak{U}_Y^{U(1)}$, there exists $C(A, B, \eta) > 0$ such that
\begin{equation}
\big|\omega_\beta(A B) - \omega_\beta(A)\omega_\beta(B)\big| \le C(A, B, \eta)\, e^{-\eta \operatorname{dist}(X, Y)}.
\end{equation}

\end{enumerate}
\end{prop}

\section{The macroscopic fluctuation sesquilinear form and the Hilbert space of extensive observables}\label{sec:fluctuation_form}
In the thermodynamic limit, formal extensive sums $\sum_{x \in \Z} \tau_x(A)$ of local observables $A \in \mathfrak{U}_{\mathrm{loc}}$ do not converge in the $C^*$-algebra $\mathfrak{U}$. As outlined in the Introduction, the spatial sum of connected two-point correlations in a clustering state $\omega$ provides a rigorous way to work with extensive quantities via their local densities---with the caveat that this coarse-graining only retains macroscopic information captured by normal-scale two-point correlations, discarding finer microscopic structure and higher-order cumulants (for clustering of higher-order connected correlations in $C^*$-dynamical systems, see \cite{ampelogiannis_clustering_2025}). Historically, this sesquilinear form appeared in equilibrium statistical mechanics as the static susceptibility and to identify physically equivalent interactions \cite{israel_convexity_1979, simon_statistical_2014}, in transport via the Mazur--Suzuki bound \cite{mazur_1969_nonergodicity, suzuki_1971_ergodicity}, in the non-commutative central limit theorem for macroscopic fluctuations \cite{hepp_lieb_1973_fluctuations, goderis_vets_1989_clt, goderis_theory_1989, goderis_dynamics_1990, matsui_2002_clt_xy, verbeure_2011_boson}, and in hydrodynamic projection theory and transport bounds \cite{doyon_drude_2017, doyon_2019_diffusion, doyon_hydrodynamic_2022, ampelogiannis_2023_almost, ampelogiannis_long-time_2023, ampelogiannis_2026_diffusion}. In this section we evaluate this form explicitly in the free-fermion KMS state $\omega_\beta$, decomposing it into orthogonal $P$-particle-hole momentum-space channels (Proposition~\ref{prop:decomposition}).

\subsection{The macroscopic fluctuation  form}\label{sectMacro}
Writing $\omega := \omega_\beta$ and $A_x := \tau_x(A)$ for brevity, we consider the spatial sum of the two-point connected correlation functions between local observables

\begin{equation} \label{eq:inner_product}
    \langle A, B\rangle \coloneqq \sum_{x \in \Z} \big( ω(A^*_x B) - ω(A^*)ω(B) \big) , \quad A,B \in \mathfrak{U}_{\mathrm{loc}}^{U(1)}
\end{equation}
(Here and in what follows we restrict to the particle-number-preserving subalgebra $\mathfrak{U}_{\mathrm{loc}}^{U(1)}$; by gauge invariance of $\omega$, sectors of different $U(1)$ charge are mutually orthogonal.) By clustering of the KMS state, the above sum converges, and $\langle \cdot , \cdot \rangle$ is called the macroscopic fluctuation form. Consider $A \in \mathfrak{U}_{\mathrm{loc}}^{U(1)}$, then its fluctuation $F(A)$ is defined as:
\begin{eqnarray}
   && F_{\Lambda_n}(A) = \frac{1}{\sqrt{|Λ_n|}} \sum_{x \in Λ_n} τ_x (A - ω(A))  \\
    &&F(A) = \lim_{n \to \infty}  F_{\Lambda_n}(A) \quad \text{(in the sense of correlation functions)}
\end{eqnarray}
where $Λ_n = [-n,n] \cap \Z$. Then, the form we defined above is the correlation between fluctuations of observables:
 \begin{equation}
  \lim_Λ   ω( F_Λ(A^*) F_Λ(B) ) = \sum_{x \in \Z} \big( ω(A^*_x B) - ω(A^*)ω(B) \big) = \langle A,B \rangle
 \end{equation}
 In particular, $\langle A, A \rangle = \lim_\Lambda \omega(F_\Lambda(A)^* F_\Lambda(A)) \ge 0$, so $\langle \cdot, \cdot \rangle$ is a positive semi-definite sesquilinear form (this also follows directly from Proposition~\ref{prop:decomposition}). These fluctuations are studied in \cite{goderis_dynamics_1990}, where it is shown for {\em quantum spin lattices} that the set of $F(A), A\in \mathfrak{U}_{\mathrm{loc}}^{(\rm spin)}$, with $A^* = A$, generates a representation of a CCR algebra, by:
 \begin{equation}
     [ F(A) , F(B)] = i 2  \mathrm{Im} \langle A, B \rangle  \mathds{1} \qquad (A^* = A,\, B^* = B)
  \end{equation}
Hence, the (local self-adjoint part of the) microscopic C$^*$ algebra $\mathfrak{U}^{(\rm spin)}$ is mapped into a CCR algebra of macroscopic fluctuations, giving a mathematically rigorous way of coarse graining.

The macroscopic fluctuation form \eqref{eq:inner_product} is used in \cite{doyon_hydrodynamic_2022,ampelogiannis_long-time_2023} to extract the hydrodynamics of quantum spin lattice systems, starting from the microscopic description, by defining a Hilbert space of extensive observables. We define the equivalence relation $A \sim A^{\prime}$ on $\mathfrak{U}_{\mathrm{loc}}^{U(1)}$  by 
\begin{equation}
    \langle A'-A,A'-A\rangle=0
\end{equation}
We denote by $[A]$ the equivalence class of $A \in \mathfrak{U}_{\mathrm{loc}}^{U(1)}$ and by $\mathcal{V}$ the set of equivalence classes, i.e.\ the quotient space:
\begin{equation}
    \mathcal{V} = \mathfrak{U}_{\mathrm{loc}}^{U(1)} / \sim
\end{equation}
By positive semi-definiteness and the Cauchy--Schwarz inequality, the null set $\mathcal{N} := \{ A \in \mathfrak{U}_{\mathrm{loc}}^{U(1)} : \langle A, A \rangle = 0 \}$ is a linear subspace and the form $\langle \cdot, \cdot\rangle$ is a scalar product on  $\mathcal{V}$. We form the completion of $\mathcal{V}$ to obtain the Hilbert space of extensive observables:
\begin{equation}
   \mathcal{H} =  \bar{ \mathcal{V}}
\end{equation}
We will construct $\mathcal{H}$ explicitly as an $L^2$ space of functions over momentum space.

\subsection{Calculation for 1 and 2 particles}

The elementary single-particle spatial propagators are defined by their Fourier transforms over $[-\pi, \pi)$:
\begin{align}
    G(|x - y|) &= \omega_\beta(a_x^* a_y) = \langle e_x, (1 + e^{\beta h})^{-1} e_y \rangle_{\ell^2} = \frac{1}{2\pi} \int_{-\pi}^{\pi} dk \frac{\cos(k|x - y|)}{1 + e^{2\beta J \cos(k)}} = \int_{-\pi}^{\pi} \frac{dk}{2\pi} e^{ik|x - y|} f(k) \\
    \bar{G}(r) &= \omega_\beta(a_0 a_r^*) = \int_{-\pi}^{\pi} \frac{dq}{2\pi} e^{iqr} \tilde{f}(q)
\end{align}
where $f(k)$ is the Fermi-Dirac distribution and $\tilde{f}(q) = 1 - f(q)$. Combined with the Fermionic Wick's Theorem { (Proposition~\ref{prop:wick})}, which is a consequence of the KMS state being quasi-free, we can calculate the expectation values of arbitrary monomials which span the algebra:
\begin{equation}
    \omega(A_1 A_2 \cdots A_{2n}) = \sum_{\pi} (-1)^{|\pi|} \prod_{k=1}^n \omega(A_{\pi(2k-1)} A_{\pi(2k)})
\end{equation}

We proceed with the calculation of $\langle A, B \rangle$ for 2 and 4 operator strings, see { Appendices~\ref{app:1pair} and~\ref{app:2pair}}, which yields an important insight for the general result.

\begin{itemize}
    \item Let $A = a_{x_1}^* a_{y_1}$ (with $A_j = a_{x_1+j}^* a_{y_1+j}$) and $B = a_{w_1}^* a_{z_1}$, then in { Appendix~\ref{app:1pair}} we have:
    \begin{align}
        S_{2B} = \langle a_{x_1}^* a_{y_1}, a_{w_1}^* a_{z_1} \rangle &= \int_{-\pi}^{\pi} \frac{dk}{2\pi} f(k)\tilde{f}(k)\, e^{ik(z_1 - y_1)} e^{ik(x_1 - w_1)} \nonumber \\
        &= \int_{-\pi}^{\pi} \frac{dk}{2\pi} f(k)\tilde{f}(k) \underbrace{\overline{e^{ik(y_1 - x_1)}}}_{\overline{Q_A(k)}} \underbrace{e^{ik(z_1 - w_1)}}_{Q_B(k)}
    \end{align}
    This suggests that the 1-particle operator $a_x^* a_y$ maps to a function $Q_A(k)$.

    \item Let $A = a_{x_1}^* a_{x_2}^* a_{y_1} a_{y_2}$ (with $A_j = a_{x_1+j}^* a_{x_2+j}^* a_{y_1+j} a_{y_2+j}$) and $B = a_{w_1}^* a_{w_2}^* a_{z_1} a_{z_2}$, then in { Appendix~\ref{app:2pair}} we calculate:
    \begin{align}
        \langle A, B \rangle &= S_{2B} + S_{4B} \\
        &= \int_{-\pi}^{\pi} \frac{dk}{2\pi} f(k)\tilde{f}(k)\, \overline{Q_A^{(4)}(k)} Q_B^{(4)}(k) + \frac{1}{4(2\pi)^3} \iiint_{[-\pi,\pi)^3} dk_1 dk_2 dq_1 \, f(k_1) f(k_2) \tilde{f}(q_1) \tilde{f}(q_2) \, \overline{\Psi_A^{(4)}} \Psi_B^{(4)} \Bigg|_{q_2 = k_1 + k_2 - q_1}
    \end{align}
    with
    \begin{align}
        Q_A^{(4)}(k) &= -\sum_{a=1}^2 \sum_{b=1}^2 (-1)^{a+b} \det\left(M_{\setminus(a,b)}^A\right) e^{ik(y_b - x_a)} \\
        Q_B^{(4)}(k) &= -\sum_{c=1}^2 \sum_{d=1}^2 (-1)^{c+d} \det\left(M_{\setminus(c,d)}^B\right) e^{ik(z_d - w_c)}
    \end{align}
    and
    \begin{equation}
        \Psi_A^{(4)}(k, q) = \det_{2\times 2}\left(e^{-iq_a x_b}\right) \det_{2\times 2}\left(e^{ik_a y_b}\right), \quad \Psi_B^{(4)}(k, q) = \det_{2\times 2}\left(e^{-iq_a w_b}\right) \det_{2\times 2}\left(e^{ik_a z_b}\right)
    \end{equation}
    This suggests that we should be able to construct the Hilbert space $\mathcal{H}$ as a direct sum over $n$-particle subspaces with $2n-1$-momenta. For example, the operator $a_{w_1}^* a_{w_2}^* a_{z_1} a_{z_2}$ will be mapped to the element $(Q_B^{(4)}(k), \Psi_B^{(4)}(k_1, k_2, q_1, q_2), 0, 0, \dots)$.
\end{itemize}
\subsection{Decomposition of inner product for particle-preserving monomials}

Consider two monomials $A_{XY}, B_{WZ} \in \mathfrak{U}_{\mathrm{loc}}^{U(1)}$; using Wick's theorem, we show that their macroscopic fluctuation form $\langle A_{XY}, B_{WZ} \rangle$ decomposes into a sum over the number of cross-contractions between $A$ and $B$. Each term in the sum is essentially an $L^2$ inner product $\int \overline{\Psi_A}\, \Psi_B\, d\mu$ between functions in momentum space which represent $A$ and $B$. This property is the key that will enable us to establish the Hilbert space isomorphism between the abstract completion of the quotient space $\mathcal{H} = \bar{\mathcal{V}}$ and an explicit Fock-like space of functions.

\begin{prop}[Decomposition of the inner product]\label{prop:decomposition}
Consider canonically ordered, particle-preserving monomials $A_{XY}, B_{WZ} \in \mathfrak{U}_{\mathrm{loc}}^{U(1)}$ with $|X| = |Y| = N \ge 1$ and $|W| = |Z| = M \ge 1$, where $X = \{x_1 < \dots < x_N\}$, $Y = \{y_1 < \dots < y_N\}$, $W = \{w_1 < \dots < w_M\}$, and $Z = \{z_1 < \dots < z_M\}$ are ordered subsets of $\mathbb{Z}$. The macroscopic fluctuation form $S := \langle A_{XY}, B_{WZ} \rangle$ decomposes as a sum over the number $P$ of creation-annihilation cross-contraction pairs (bridges) between $\tau_j(A_{XY}^*)$ and $B_{WZ}$:
\begin{equation}\label{eq:S_sum}
S = \sum_{P=1}^{\min(N,M)} S_{2P},
\end{equation}
where each channel $S_{2P}$ is given by
\begin{equation}\label{eq:S_2P}
S_{2P} = \frac{1}{(P!)^2 (2\pi)^{2P-1}} \int_{[-\pi, \pi)^{2P}} \delta_{2\pi}\!\left( \sum_{m=1}^P q_m - \sum_{m=1}^P k_m \right) \left[ \prod_{m=1}^P f(k_m)\tilde{f}(q_m) \right] \overline{\Psi_{A_{XY}}^{(P)}(k, q)}\, \Psi_{B_{WZ}}^{(P)}(k, q) \, d^P k \, d^P q
\end{equation}
with $\delta_{2\pi}(\Theta) := \sum_{n \in \mathbb{Z}} \delta(\Theta - 2\pi n)$. Here the functions $\Psi_{A_{XY}}^{(P)}, \Psi_{B_{WZ}}^{(P)} : \mathbb{T}^{2P} \to \mathbb{C}$ are given in terms of Slater determinants by
\begin{align}
\Psi_{A_{XY}}^{(P)}(k, q) &= (-1)^{\sigma(N,P)} \sum_{\substack{I, J \subset \{1,\ldots,N\} \\ |I| = |J| = P}} (-1)^{\Sigma I + \Sigma J} \det\!\left( M^A_{I^c, J^c} \right) \det_{P \times P}\!\Big( e^{-i q_m x_n} \Big)_{n \in I} \det_{P \times P}\!\Big( e^{i k_m y_n} \Big)_{n \in J}, \label{eq:Psi_A} \\
\Psi_{B_{WZ}}^{(P)}(k, q) &= (-1)^{\sigma(M,P)} \sum_{\substack{I, J \subset \{1,\ldots,M\} \\ |I| = |J| = P}} (-1)^{\Sigma I + \Sigma J} \det\!\left( M^B_{I^c, J^c} \right) \det_{P \times P}\!\Big( e^{-i q_m w_n} \Big)_{n \in I} \det_{P \times P}\!\Big( e^{i k_m z_n} \Big)_{n \in J}, \label{eq:Psi_B}
\end{align}
where
$\sigma(K, P) := \frac{K(K-1)}{2} - \frac{P(P-1)}{2}$ and $\Sigma I := \sum_{i \in I} i$; $I, J \subset \{1, \dots, N\}$ (resp.\ $I, J \subset \{1, \dots, M\}$) are subsets of cardinality $P$ indexing the bridging operators, with complements $I^c := \{1, \dots, N\} \setminus I$ and $J^c := \{1, \dots, N\} \setminus J$ (resp.\ in $\{1, \dots, M\}$); 
for an ordered subset $I = \{i_1 < \dots < i_P\}$, $\det_{P\times P}(e^{-iq_m x_n})_{n \in I}$ denotes the determinant of the $P\times P$ matrix with $(m, r)$-entry $e^{-iq_m x_{i_r}}$ ($1 \le m, r \le P$). Finally,
 $M^A$ and $M^B$ are the internal contraction matrices
\begin{equation}
M^A_{a,b} = G(y_b - x_a) \quad (\text{size } N \times N), \qquad M^B_{c,d} = G(z_d - w_c) \quad (\text{size } M \times M),
\end{equation}
with $M^A_{I^c, J^c} := (M^A_{a,b})_{a \in I^c, b \in J^c}$ and the convention $\det(M_{\emptyset, \emptyset}) := 1$.

\end{prop}

To prove the proposition, we will utilise Fermionic Wick's theorem (quasi-freeness), Laplace expansion for determinants, and the following Lemma \cite{andreief_1886, forrester_2019_andreief} to ``commute'' determinants inside integrals.
\begin{lemma}[Andreief's Identity]\label{lem:andreief}
Let $(\Omega, d\nu)$ be a measure space with $\nu$ a complex Borel measure of finite total variation, and let $\alpha_a, \beta_b \in L^\infty(\Omega, |\nu|)$ for $1 \le a, b \le P$. Then
\begin{equation}\label{eq:andreief}
\det_{1 \le a, b \le P}\!\left( \int_\Omega \alpha_a(u)\,\beta_b(u)\, d\nu(u) \right) = \frac{1}{P!} \int_{\Omega^P} \det_{1 \le m, a \le P}\!\big(\alpha_a(u_m)\big) \det_{1 \le m, b \le P}\!\big(\beta_b(u_m)\big) \prod_{m=1}^P d\nu(u_m).
\end{equation}
\end{lemma}

\subsection{Proof of the decomposition}

\begin{proof}[Proof of Proposition~\ref{prop:decomposition}]
Consider the canonically ordered monomials $A = A_{XY} = a_{x_1}^* \cdots a_{x_N}^* a_{y_1} \cdots a_{y_N}$ ($X = \{x_1 < \dots < x_N\}$, $Y = \{y_1 < \dots < y_N\}$) and $B = B_{WZ} = a_{w_1}^* \cdots a_{w_M}^* a_{z_1} \cdots a_{z_M}$ ($W = \{w_1 < \dots < w_M\}$, $Z = \{z_1 < \dots < z_M\}$), with $N, M \ge 1$. Taking the adjoint of $A$ reverses all $2N$ factors and conjugates them; reordering the $N$ creation operators $a_{y_N}^* \cdots a_{y_1}^*$ and the $N$ annihilation operators $a_{x_N} \cdots a_{x_1}$ into increasing order requires $\frac{N(N-1)}{2} + \frac{N(N-1)}{2} = N(N-1)$ anticommutations (which is even), so
\begin{equation}
    A^* = (-1)^{N(N-1)} a_{y_1}^* \cdots a_{y_N}^* a_{x_1} \cdots a_{x_N} = A_{YX}.
\end{equation}
Setting $A_j^* := \tau_j(A^*) = a_{y_1+j}^* \cdots a_{y_N+j}^* a_{x_1+j} \cdots a_{x_N+j}$, our aim is to evaluate the spatial sum of connected correlations
\begin{equation}
    S = \sum_{j \in \mathbb{Z}} \langle A_j^*, B \rangle_c = \sum_{j \in \mathbb{Z}} \big( \omega_\beta(A_j^* B) - \omega_\beta(A^*) \omega_\beta(B) \big).
\end{equation}

Since $A_j^*$ and $B$ are $U(1)$-monomials in the site basis with non-reversed annihilation indices, Proposition~\ref{prop:wick}(2) (using $\tau_j$-invariance of $\omega_\beta$, so $\omega_\beta(A_j^*) = \omega_\beta(A^*)$) yields immediately
\begin{equation}
    \langle A_j^*, B \rangle_c = (-1)^{\frac{N(N-1)}{2} + \frac{M(M-1)}{2}} \Big( \det \mathbf{C} - \det(M^{A^*}) \det(M^B) \Big),
\end{equation}
where $\mathbf{C}$ is the $(N+M) \times (N+M)$ block matrix
\begin{equation}
    \mathbf{C} = \begin{pmatrix} M^{A^*} & B^{AB}(j) \\ -B^{BA}(j) & M^B \end{pmatrix},
\end{equation}
with block entries given by Proposition~\ref{prop:correlators}(3) as
\begin{align}
    M^{A^*}_{\alpha,\beta} &= \omega_\beta(a_{y_\alpha+j}^* a_{x_\beta+j}) = G(x_\beta - y_\alpha) && (1 \le \alpha, \beta \le N), \\
    B^{AB}_{\alpha,d}(j) &= \omega_\beta(a_{y_\alpha+j}^* a_{z_d}) = G(z_d - y_\alpha - j) && (1 \le \alpha \le N,\; 1 \le d \le M), \\
    B^{BA}_{c,\beta}(j) &= \omega_\beta(a_{x_\beta+j} a_{w_c}^*) = \bar{G}(w_c - x_\beta - j) && (1 \le c \le M,\; 1 \le \beta \le N), \\
    M^B_{c,d} &= \omega_\beta(a_{w_c}^* a_{z_d}) = G(z_d - w_c) && (1 \le c, d \le M).
\end{align}

To separate the bridges from the internal contractions, we apply the Generalized Laplace Expansion along the first $N$ rows $\{1, \dots, N\}$ of $\mathbf{C}$. Every selection of $N$ columns from $\{1, \dots, N+M\}$ is uniquely determined by an integer $0 \le P \le \min(N, M)$ (the number of bridges) together with a subset $I_A^c \subset \{1, \dots, N\}$ of cardinality $N - P$ (with complement $I_A := \{1, \dots, N\} \setminus I_A^c$ of cardinality $P$) and a subset $N + J_B := \{N + d \mid d \in J_B\} \subset \{N+1, \dots, N+M\}$ with $J_B \subset \{1, \dots, M\}$ of cardinality $P$:
\begin{equation}
    \det \mathbf{C} = \sum_{P=0}^{\min(N,M)} \sum_{\substack{|I_A|=P \\ |J_B|=P}} (-1)^{E_1} \det(\mathbf{C}_{\mathrm{Top}}) \det(\mathbf{C}_{\mathrm{Bot}}),
\end{equation}
where $\mathbf{C}_{\mathrm{Top}}$ has rows $\{1, \dots, N\}$ and columns $I_A^c \cup (N+J_B)$, $\mathbf{C}_{\mathrm{Bot}}$ has rows $\{N+1, \dots, N+M\}$ and columns $I_A \cup (N+J_B^c)$, and, using $\Sigma I_A + \Sigma I_A^c = \frac{N(N+1)}{2}$,
\begin{equation}
    E_1 = \frac{N(N+1)}{2} + \Sigma I_A^c + PN + \Sigma J_B \equiv \Sigma I_A + \Sigma J_B + PN \pmod 2.
\end{equation}
Next, we expand $\det(\mathbf{C}_{\mathrm{Top}})$ along its $P$ right-most columns ($N + J_B$), selecting $P$ rows $J_A \subset \{1, \dots, N\}$, and $\det(\mathbf{C}_{\mathrm{Bot}})$ along its $P$ left-most columns ($I_A$), selecting $P$ rows $I_B \subset \{1, \dots, M\}$:
\begin{align}
    \det(\mathbf{C}_{\mathrm{Top}}) &= \sum_{\substack{J_A \subset \{1,\dots,N\} \\ |J_A|=P}} (-1)^{E_2} \det\!\big(B^{AB}_{J_A, J_B}(j)\big) \det\!\big(M^{A^*}_{J_A^c, I_A^c}\big), & E_2 &= \Sigma J_A + PN - \frac{P(P-1)}{2}, \\
    \det(\mathbf{C}_{\mathrm{Bot}}) &= \sum_{\substack{I_B \subset \{1,\dots,M\} \\ |I_B|=P}} (-1)^{E_3} \det\!\big(-B^{BA}_{I_B, I_A}(j)\big) \det\!\big(M^B_{I_B^c, J_B^c}\big), & E_3 &= \Sigma I_B + \frac{P(P+1)}{2}.
\end{align}
Factoring out $\det(-B^{BA}_{I_B,I_A}(j)) = (-1)^P \det(B^{BA}_{I_B,I_A}(j))$ produces the combined sign $(-1)^{\Xi}$ with $\Xi := E_1 + E_2 + E_3 + P \equiv \Sigma I_A + \Sigma J_A + \Sigma I_B + \Sigma J_B \pmod 2$. Moreover, since $f(k)$ is real-valued and even, $G(-r) = G(r) \in \mathbb{R}$, so $M^{A^*}_{a,b} = G(x_b - y_a) = \overline{M^A_{b,a}}$ and hence $\det(M^{A^*}_{J_A^c, I_A^c}) = \overline{\det((M^A_{I_A^c, J_A^c})^T)} = \overline{\det(M^A_{I_A^c, J_A^c})}$. Observing that $(-1)^{\frac{N(N-1)}{2} + \frac{M(M-1)}{2}} = (-1)^{\sigma(N,P) + \sigma(M,P)}$ (since $P(P-1)$ is even) and that the $P = 0$ term of $\det\mathbf{C}$ equals $\det(M^{A^*})\det(M^B)$ (canceling $-\det(M^{A^*})\det(M^B)$), we obtain
\begin{equation}\label{eq:connected_laplace}
    \langle A_j^*, B \rangle_c = \sum_{P=1}^{\min(N,M)} (-1)^{\sigma(N,P)+\sigma(M,P)} \sum_{\substack{|I_A|=|J_A|=P \\ |I_B|=|J_B|=P}} (-1)^{\Xi} \overline{\det\!\big(M^A_{I_A^c, J_A^c}\big)} \det\!\big(M^B_{I_B^c, J_B^c}\big) \det\!\big(B^{AB}_{J_A, J_B}(j)\big) \det\!\big(B^{BA}_{I_B, I_A}(j)\big).
\end{equation}

We now express the bridge determinants in momentum space and apply Lemma~\ref{lem:andreief}. Write the ordered subsets as $J_A = \{a_1 < \dots < a_P\}$, $I_A = \{b_1 < \dots < b_P\}$, $I_B = \{c_1 < \dots < c_P\}$, and $J_B = \{d_1 < \dots < d_P\}$. For $1 \le r, s \le P$, the top-right bridge entries read
\begin{equation}
B^{AB}_{a_r, d_s}(j) = \omega_\beta(a^*_{y_{a_r}+j} a_{z_{d_s}}) = G(z_{d_s} - y_{a_r} - j) = \int_{-\pi}^{\pi} \frac{dk}{2\pi}\, f(k)\, e^{-ikj}\, e^{-ik y_{a_r}}\, e^{ik z_{d_s}}.
\end{equation}
Applying Lemma~\ref{lem:andreief} on $\Omega = [-\pi, \pi)$ with $d\nu(k) = \frac{dk}{2\pi} f(k) e^{-ikj}$, $\alpha_r(k) = e^{-ik y_{a_r}}$, and $\beta_s(k) = e^{ik z_{d_s}}$ yields
\begin{equation}\label{eq:det_BAB}
\det\!\big(B^{AB}_{J_A, J_B}(j)\big) = \frac{1}{P!} \int_{[-\pi, \pi)^P} \left(\prod_{m=1}^P \frac{dk_m}{2\pi}\, f(k_m)\, e^{-ik_m j}\right) \det_{P \times P}\!\Big(e^{-ik_m y_a}\Big)_{a \in J_A} \det_{P \times P}\!\Big(e^{ik_m z_d}\Big)_{d \in J_B}.
\end{equation}
Similarly, using $\{a_{x_{b_s}+j}, a^*_{w_{c_r}}\} = \delta_{x_{b_s}+j, w_{c_r}}\mathbf{1}$ and $\delta_{u,0} = \int_{-\pi}^{\pi} \frac{dq}{2\pi} e^{iqu}$, the bottom-left bridge entries read
\begin{equation}
B^{BA}_{c_r, b_s}(j) = \omega_\beta(a_{x_{b_s}+j} a^*_{w_{c_r}}) = \delta_{x_{b_s}+j, w_{c_r}} - G(x_{b_s} + j - w_{c_r}) = \int_{-\pi}^{\pi} \frac{dq}{2\pi}\, \tilde{f}(q)\, e^{iqj}\, e^{-iq w_{c_r}}\, e^{iq x_{b_s}}.
\end{equation}
Applying Lemma~\ref{lem:andreief} with $d\tilde{\nu}(q) = \frac{dq}{2\pi} \tilde{f}(q) e^{iqj}$, $\tilde{\alpha}_r(q) = e^{-iq w_{c_r}}$, and $\tilde{\beta}_s(q) = e^{iq x_{b_s}}$ yields
\begin{equation}\label{eq:det_BBA}
\det\!\big(B^{BA}_{I_B, I_A}(j)\big) = \frac{1}{P!} \int_{[-\pi, \pi)^P} \left(\prod_{m=1}^P \frac{dq_m}{2\pi}\, \tilde{f}(q_m)\, e^{iq_m j}\right) \det_{P \times P}\!\Big(e^{-iq_m w_c}\Big)_{c \in I_B} \det_{P \times P}\!\Big(e^{iq_m x_b}\Big)_{b \in I_A}.
\end{equation}

Substituting \eqref{eq:det_BAB} and \eqref{eq:det_BBA} into \eqref{eq:connected_laplace} and pulling the finite sums over $(I_A, J_A)$ and $(I_B, J_B)$ inside the integral over $[-\pi, \pi)^{2P}$, the integrand factors directly into $\overline{\Psi_{A_{XY}}^{(P)}(k, q)}\, \Psi_{B_{WZ}}^{(P)}(k, q)$ as defined in \eqref{eq:Psi_A}--\eqref{eq:Psi_B}:
\begin{equation}
\langle A_j^*, B \rangle_c = \sum_{P=1}^{\min(N,M)} c_P(j),
\end{equation}
where
\begin{equation}
c_P(j) := \frac{1}{(P!)^2 (2\pi)^{2P}} \int_{[-\pi, \pi)^{2P}} e^{ij\big(\sum_{m=1}^P q_m - \sum_{m=1}^P k_m\big)} \left[\prod_{m=1}^P f(k_m)\tilde{f}(q_m)\right] \overline{\Psi_{A_{XY}}^{(P)}(k, q)}\, \Psi_{B_{WZ}}^{(P)}(k, q)\, d^P k\, d^P q.
\end{equation}

Finally, to perform the spatial sum over $j \in \mathbb{Z}$, fix $1 \le P \le \min(N, M)$ and make the volume-preserving change of variables $(k_1,\dots,k_P, q_1,\dots,q_P) \mapsto (k_1,\dots,k_P, q_1,\dots,q_{P-1}, \Theta)$ on $\mathbb{T}^{2P}$, where $\Theta \equiv \sum_{m=1}^P q_m - \sum_{m=1}^P k_m \pmod{2\pi}$ and $q_P(\Theta) \equiv \Theta + \sum_{m=1}^P k_m - \sum_{m=1}^{P-1} q_m \pmod{2\pi}$. By Fubini's theorem,
\begin{equation}
c_P(j) = \int_{-\pi}^{\pi} \frac{d\Theta}{2\pi}\, e^{ij\Theta}\, H_P(\Theta) = \widehat{H_P}(-j),
\end{equation}
with $H_P : \mathbb{T} \to \mathbb{C}$ given by
\begin{multline}
H_P(\Theta) := \frac{1}{(P!)^2 (2\pi)^{2P-1}} \int_{\mathbb{T}^{2P-1}} \left[\prod_{m=1}^{P-1} f(k_m)\tilde{f}(q_m)\right] f(k_P)\,\tilde{f}\big(q_P(\Theta)\big)\, \\ \times \overline{\Psi_{A_{XY}}^{(P)}\big(k, q', q_P(\Theta)\big)}\, \Psi_{B_{WZ}}^{(P)}\big(k, q', q_P(\Theta)\big)\, d^P k\, d^{P-1} q'
\end{multline}
Since $0 < \beta < \infty$ implies $f, \tilde{f} \in C^\infty(\mathbb{T})$ and $\Psi_{A_{XY}}^{(P)}, \Psi_{B_{WZ}}^{(P)}$ are trigonometric polynomials in $C^\infty(\mathbb{T}^{2P})$, differentiating under the integral sign over the compact torus $\mathbb{T}^{2P-1}$ shows that $H_P \in C^\infty(\mathbb{T})$. Consequently, $(c_P(j))_{j\in\mathbb{Z}} = (\widehat{H_P}(-j))_{j\in\mathbb{Z}} \in \ell^1(\mathbb{Z})$, so $\sum_{j\in\mathbb{Z}}$ commutes with the finite sum over $P$, and the pointwise Fourier Inversion Theorem at $\Theta = 0$ yields
\begin{equation}
S_{2P} = \sum_{j \in \mathbb{Z}} c_P(j) = \sum_{j \in \mathbb{Z}} \widehat{H_P}(-j) = H_P(0),
\end{equation}
which coincides with \eqref{eq:S_2P}. Summing over $1 \le P \le \min(N, M)$ gives \eqref{eq:S_sum}.
\end{proof}

\section{The explicit form of the Hilbert space of extensive observables}\label{sectExtensive}

In general interacting lattice models, the quotient space $\mathcal{V}$ and its completion $\mathcal{H}$ remain abstract objects: while scalars and discrete spatial derivatives are always null elements, showing that they exhaust the null space $\mathcal{N}$ or finding an explicit functional description of $\mathcal{H}$ is generally out of reach, and the macroscopic unitary time evolution must be constructed indirectly via Lieb--Robinson clustering bounds \cite{doyon_hydrodynamic_2022, ampelogiannis_long-time_2023}. For the free-fermion chain, the momentum-space decomposition of Proposition~\ref{prop:decomposition} allows us to carry out the entire construction explicitly. In this section we prove that $\mathcal{N}$ contains nothing beyond scalars and lattice derivatives, construct a Hamel basis of $\mathcal{V}$ via anchored thermally normal-ordered monomials that orthogonalizes the particle-hole sectors, establish a unitary isomorphism $\overline{\Phi}$ mapping $\mathcal{H}$ onto a Fock-like direct sum of weighted antisymmetric $L^2$ spaces over momentum-conserving tori, and construct the macroscopic unitary group $U(t)$ directly from spatial truncations of the microscopic dynamics.

\subsection{The abstract Hilbert space construction}

\begin{defn} \label{defn:extensive_hilbert_spcae}
    Consider   the equivalence relation $A \sim A^{\prime}$ on $\mathfrak{U}_{\mathrm{loc}}^{U(1)}$ induced by the macroscopic fluctuation form: 
\begin{equation}
    \langle A'-A,A'-A\rangle=0
\end{equation}
We denote by $[A]$ the equivalence class of $A \in \mathfrak{U}_{\mathrm{loc}}^{U(1)}$ and by $\mathcal{V}$ the set of equivalence classes, i.e.\ the quotient space of $\mathfrak{U}_{\mathrm{loc}}^{U(1)}$ by the set of null elements of $ \langle \cdot,\cdot \rangle$:
\begin{equation}
    \mathcal{V} = \mathfrak{U}_{\mathrm{loc}}^{U(1)} / \sim  = \mathfrak{U}_{\mathrm{loc}}^{U(1)} / \mathcal{N} , \quad \mathcal{N}= \{ A\in \mathfrak{U}_{\mathrm{loc}}^{U(1)} :  \langle A,A\rangle=0 \}
\end{equation}
The form $\langle \cdot, \cdot\rangle$ is a scalar product on  $\mathcal{V}$. We form the completion of $\mathcal{V}$ to obtain the Hilbert space of extensive observables:
\begin{equation}
   \mathcal{H} =  \bar{ \mathcal{V}}
\end{equation}
\end{defn}

We will first construct the quotient space abstractly, by constructing an appropriate basis for it, from equivalence classes of monomials. Subsequently, we isomorphically map $\mathcal{H}$ to an orthogonal sum of $L^2$ spaces of functions over momentum space, thus obtaining an explicit construction of the space of extensive observables.

\subsection{The null space}

It is immediate from the definition of $\langle \cdot, \cdot\rangle$ that the scalars and discrete spatial derivatives are null elements. Indeed, that is natural in order to have a space of extensive observables; every observable $A\in \mathfrak{U}_{\mathrm{loc}}^{U(1)}$ is equivalent to its space translates $A\sim A_x$, $\forall x \in \Z$. We can show that there are no other null elements.

\begin{theorem}\label{thm:null_space}
Let $A$ be a local observable in $\mathfrak{U}_{\mathrm{loc}}^{U(1)}$. The operator $A$ belongs to the  null space $\mathcal{N}$ if and only if it can be written as:
\begin{equation}
    A = \omega(A)\mathbf{1} + \big( O - \tau_1(O) \big)
\end{equation}
for some local observable $O \in \mathfrak{U}_{\mathrm{loc}}^{U(1)}$.

Therefore, the null space $\mathcal{N}$ of the fluctuation form \eqref{eq:inner_product} is spanned by the identity operator and the set of all spatial lattice derivatives. That is,
\begin{equation}
  \mathcal{N} = \mathbb{C}\mathbf{1} \oplus \mathrm{Span}_{\mathbb{C}}\!\big\{ O - \tau_1(O) \;\big|\; O \in \mathfrak{U}_{\mathrm{loc}}^{U(1)} \big\}
\end{equation}
\end{theorem}
The proof is done in Appendix \ref{app:null_space}.

\subsection{The quotient space}
To construct a quotient space $Q= X / N$ from a vector space $X$ and a null space $N$, one finds a basis $B_N$ for $N$ and extends it to a Hamel basis $B_X = B_N \cup B_Q$ for $X$; then the set $\{ [x] : x \in B_Q \}$ is a Hamel basis for the quotient.

Proceeding with this plan in mind,  we need to find a convenient basis  for $\mathfrak{U}_{\mathrm{loc}}^{U(1)}$, which extends from a basis of $\mathcal{N}$.  We require an ordering that resolves the anticommutation redundancy and naturally separates physical fluctuations from the null space.
Let us start by defining the quotient space:
\begin{equation}
    \mathcal{V} = \mathfrak{U}_{\mathrm{loc}}^{U(1)} / \mathcal{N}
\end{equation}
For any $A \in \mathfrak{U}_{\mathrm{loc}}^{U(1)}$, we denote its equivalence class in $\mathcal{V}$ by $[A]$. The form $\langle \cdot , \cdot \rangle$ induces a strictly positive-definite inner product on $\mathcal{V}$.

The suitable basis will be made up of thermally normal ordered monomials. Since the null space ``removes'' space translations, we will express these monomials in terms of monomials ``anchored'' to $0$, i.e.\ of the form $a^{\#}_0 a^{\#}_x \ldots $, where the first operator from the left is always at $x=0$. We give the following definitions.
\begin{defn}[Thermal Ordering]\label{def:thermal_ordering}
The thermally ordered monomial $:A_{W,Z}:_\omega$ is defined by subtracting all internal Wick contractions with respect to the state $\omega$ (see~\eqref{eq:thermal_wick_def} in Appendix~\ref{app:null_space} for the explicit recursive definition). It satisfies $\omega(:A_{W,Z}:_\omega) = 0$ for any non-empty sets $W, Z$.
\end{defn}

\begin{defn}[Anchored Monomials]\label{def:anchored}
A canonically ordered, particle-number-preserving monomial $A_{W,Z} = \prod_{w \in W} a^*_w \prod_{z \in Z} a_z \in \mathcal{M}_{\mathrm{can}} \cap \mathfrak{U}_{\mathrm{loc}}^{U(1)}$ with $|W| = |Z| \ge 1$ is called anchored if $\min W = 0$. We denote such anchored monomials by $A_{0,W,Z}$ and their set by $\mathcal{M}_0$.
\end{defn}

Any arbitrary thermal-ordered monomial in $\mathfrak{U}_{\mathrm{loc}}^{U(1)}$ can be uniquely written as a spatial translation $\tau_x(:A_{0, W,Z}:_\omega)$ for some $x \in \Z$ and $W,Z\subset \Z$ spatially ordered with $|W| = |Z| \ge 1$. Thus, the standard basis for $\mathfrak{U}_{\mathrm{loc}}^{U(1)}$ (proved in Lemma~\ref{lem:B_std_basis} of Appendix~\ref{app:null_space}) can be written as:
\begin{equation}
    \mathcal{B}_{\mathrm{std}} = \{ \mathds{1} \} \cup \big\{ \tau_x(:A_{0, W,Z}:_ω) \mid A_{0,W,Z} \in \mathcal{M}_0, \, x \in \Z \big\}.
\end{equation}
We now construct an adapted basis for $\mathfrak{U}_{\mathrm{loc}}^{U(1)}$ that  incorporates a basis for the null space $\mathcal{N}$. 

\begin{defn}
For any anchored monomial $A_{0, W,Z}$ and any $x \in \Z$, define the discrete derivative by:
\begin{equation}
    D_{x}(:A_{0,W,Z}:_\omega) = \tau_x(:A_{0, W,Z}:_\omega) - \tau_{x+1}(:A_{0, W,Z}:_\omega).
\end{equation}
\end{defn}

\begin{lemma} \label{lem:linear_indep_diff}
The set of derivatives of anchored monomials $S_D = \{ D_{x}(:A:_\omega) \mid A\in \mathcal{M}_0, x \in \Z \}$ is linearly independent.
\end{lemma}
\begin{proof}
Consider a finite set of discrete derivatives $D_{x_j}(:A_i:_\omega) \in S_D$,  $i=1,\ldots,n$, $j=1,\ldots,m$, and a linear combination that evaluates to zero:
\begin{equation} \label{eq:diff_lin_comb}
    \sum_{i=1}^n \sum_{j=1}^m c_{ij} D_{x_j}(:A_i:_\omega) = 0
\end{equation}
Suppose $x_1 < x_2 < \ldots < x_m =: x_{\max}$.

Expanding the definition of $ D_{x_j}(:A_i:_\omega)$, the operator $\tau_{x_{\max}+1}(:A_i:_\omega)$ appears only in the term $D_{x_{\max}}(:A_i:_\omega)$ (with a coefficient of $-c_{i, m}$). It cannot be cancelled by any other term in the sum because all other terms involve translations of $:A_i:_\omega$ by shifts $x \leq x_{\max}$. Since the set of all translated monomials $\mathcal{B}_{\mathrm{std}}$ is a basis, they are linearly independent. Thus, the coefficient of $\tau_{x_{\max}+1}(:A_i:_\omega)$ must be zero, implying $c_{i, m} = 0$ for all $i$. 

Repeating this argument inductively for $j = m-1, \dots, 1$ forces $c_{ij} = 0$ for all $i, j$. Hence, $S_D$ is linearly independent.
\end{proof}

\begin{prop}[Adapted Basis] \label{thm:adapted_basis}
The set
\begin{equation}
    \mathcal{B}_{\mathrm{adapt}} = \{ \mathds{1} \} \cup \{ D_x(:A_{0,W,Z}:_\omega) \mid A_{0,W,Z} \in \mathcal{M}_0, x \in \Z \} \cup \{ :A_{0, W,Z}:_ω \mid A_{0,W,Z} \in \mathcal{M}_0 \}
\end{equation}
is a Hamel basis for $\mathfrak{U}_{\mathrm{loc}}^{U(1)}$.
\end{prop}
\begin{proof}
We must show that $\mathcal{B}_{\mathrm{adapt}}$ spans $\mathfrak{U}_{\mathrm{loc}}^{U(1)}$ and is linearly independent. 
Since $\mathcal{B}_{\mathrm{std}}$ spans $\mathfrak{U}_{\mathrm{loc}}^{U(1)}$, it suffices to show that any $\tau_n(:A_{0, W,Z}:_\omega)$ can be written as a finite linear combination of elements in $\mathcal{B}_{\mathrm{adapt}}$. We proceed via telescoping sums. If $n > 0$:
\begin{equation}
    \tau_n(\wick{A_{0, W,Z}}) = \wick{A_{0, W,Z}} - \sum_{k=0}^{n-1} \big( \tau_k(\wick{A_{0, W,Z}}) - \tau_{k+1}(\wick{A_{0, W,Z}}) \big) = \wick{A_{0, W,Z}} - \sum_{k=0}^{n-1} D_{ k}(\wick{A_{0, W,Z}}).
\end{equation}
If $n < 0$:
\begin{equation}
    \tau_n(\wick{A_{0, W,Z}}) = \wick{A_{0, W,Z}} + \sum_{k=n}^{-1} \big( \tau_k(\wick{A_{0, W,Z}}) - \tau_{k+1}(\wick{A_{0, W,Z}}) \big) = \wick{A_{0, W,Z}} + \sum_{k=n}^{-1} D_{k}(\wick{A_{0, W,Z}}).
\end{equation}
For $n=0$, $:A_{0, W,Z}:_\omega \in \mathcal{B}_{\mathrm{adapt}}$. Thus, $\mathcal{B}_{\mathrm{adapt}}$ spans $\mathfrak{U}_{\mathrm{loc}}^{U(1)}$. For linear independence, suppose a finite linear combination vanishes:
\begin{equation}
    c_0 \mathds{1} + \sum_{i=1}^n \sum_{j=1}^m c_{ij} D_{x_j}(\wick{A_i}) + \sum_{i=1}^n d_i \,\wick{A_i} = 0,
\end{equation}
where $A_1, \dots, A_n \in \mathcal{M}_0$ are distinct. Applying the $\tau_x$-invariant state $\omega$ annihilates every $:A_i:_\omega$ and $D_{x_j}(:A_i:_\omega)$ (since $\omega(:A_i:_\omega) = 0$), forcing $c_0 = 0$. Expanding the remaining identity in the Hamel basis $\mathcal{B}_{\mathrm{std}}$, the coefficient of $\tau_x(:A_i:_\omega)$ must vanish for every $i \in \{1,\dots,n\}$ and every $x \in \mathbb{Z}$. For each fixed $i$, summing these $\mathcal{B}_{\mathrm{std}}$-coefficients over all $x \in \mathbb{Z}$ cancels all difference terms $D_{x_j}(:A_i:_\omega) = \tau_{x_j}(:A_i:_\omega) - \tau_{x_j+1}(:A_i:_\omega)$ and yields $d_i = 0$. The relation thus reduces to $\sum_{i=1}^n \sum_{j=1}^m c_{ij} D_{x_j}(:A_i:_\omega) = 0$, whence Lemma~\ref{lem:linear_indep_diff} forces $c_{ij} = 0$ for all $i, j$. Hence $\mathcal{B}_{\mathrm{adapt}}$ is linearly independent.
\end{proof}

\subsubsection{Basis for the quotient space}

\begin{theorem}[Basis for $\mathfrak{U}_{\mathrm{loc}}^{U(1)}/\mathcal{N}$]\label{thm:quotient_basis}
Let $[A] \in \mathcal{V}$ denote the equivalence class of $A \in \mathfrak{U}_{\mathrm{loc}}^{U(1)}$ modulo the null space $\mathcal{N}$. The set of equivalence classes of anchored (canonically and thermally ordered) monomials,
\begin{equation}
    \mathcal{B}_{\mathcal{V}} = \big\{ [:A_{0, W,Z}:_ω] \mid A_{0,W,Z} \in \mathcal{M}_0  \big\},
\end{equation}
forms a basis for the quotient space $\mathcal{V}$.
\end{theorem}
\begin{proof}
By Theorem \ref{thm:null_space}, the null space $\mathcal{N}$ is spanned by $\mathds{1}$ and the lattice derivatives. Note that any lattice derivative $C - \tau_1(C)$ can be expressed as a linear combination of the fundamental differences $D_{ x}(:A:_\omega)$. Thus, the basis for $\mathcal{N}$ is:
\begin{equation}
    \mathcal{B}_{\mathcal{N}} = \{ \mathds{1} \} \cup \{ D_{ x}(:A:_\omega) \mid A \in \mathcal{M}_0, x \in \Z \}.
\end{equation}
From Proposition \ref{thm:adapted_basis}, the adapted basis for the full space $\mathfrak{U}_{\mathrm{loc}}^{U(1)}$ is $\mathcal{B}_{\mathrm{adapt}} = \mathcal{B}_{\mathcal{N}} \cup \{ :A_{0, W,Z}:_\omega \mid A_{0,W,Z} \in \mathcal{M}_0 \}$. 

Therefore, after modding out the basis for the null space $\mathcal{B}_{\mathcal{N}}$, the quotient space is linearly spanned by the equivalence classes of the remaining basis elements $\{ [ :A_{0,W,Z} :_ω ] \}$, which are the anchored canonically and thermally ordered monomials.
\end{proof}

\begin{rema}
    The use of thermal Wick ordering $:A_{0, W,Z}:_\omega$ as opposed to purely standard canonical ordering is physically critical. The sesquilinear form $\langle \cdot, \cdot \rangle$ equips the quotient space $\mathcal{V}$ with an inner product. Because internal contractions are subtracted in the thermal normal ordering (see Lemma~\ref{lem:Psi_thermal}), thermally normal-ordered monomials belonging to different particle sectors (i.e., different numbers of creation and annihilation operators) are strictly orthogonal, whereas bare monomials of different degrees are not. The basis $\mathcal{B}_{\mathcal{V}}$ therefore rigorously block-diagonalizes the inner product space of macroscopic fluctuations into dynamically independent sectors.

\end{rema}

\subsection{Embedding to $L^2$}
The spatial sum of the connected correlations defines a positive semi-definite sesquilinear form on $\mathfrak{U}_{\mathrm{loc}}^{U(1)}$:
\begin{equation}
     \langle A, B \rangle =  \sum_{x \in \Z} \big( ω(A^*_x B) - ω(A^*)ω(B) \big) , \quad A,B \in \mathfrak{U}_{\mathrm{loc}}^{U(1)}
\end{equation}
By modding out the null space to form $\mathcal{V}= \mathfrak{U}_{\mathrm{loc}}^{U(1)} / \mathcal{N}$,  and taking the Cauchy completion, this form uniquely generates a Hilbert space $\mathcal{H} = \overline{ \mathcal{V}}$. We want to explicitly construct this Hilbert space as a space of functions. To get an idea for how to do this, we look at  Proposition \ref{prop:decomposition} which shows that the macroscopic fluctuation form between monomials decomposes into a sum $\sum_P$ of integrals of complex functions over $[-\pi,\pi)^{2P}$ with some integration weight. Each term in the sum can be seen as a weighted $L^2$-inner product, implying that $\mathcal{H}$ is isomorphic to a direct sum of $L^2$ function spaces. Two things are important to note:
\begin{itemize}
    \item To establish an isomorphism between two Hilbert spaces $ H_1 \to H_2$ one needs to find a bijection $F$ that preserves the inner product: $\langle x , y \rangle_1 = \langle F(x), F(y)\rangle_2$. Proposition~\ref{prop:decomposition} does this in part, by defining an isometry (which is immediately injective) between the abstract Hilbert space $\mathcal{H}$ and a direct sum of $L^2$ spaces; the macroscopic fluctuation form $\langle A , B\rangle$ between monomials $A,B$ becomes a sum of integrals, which can be seen as $L^2$ inner products. 
    \item The anchored, thermally \& canonically ordered monomials, with equal number of creation and annihilation operators, span the particle preserving part of the quotient $\mathcal{V}$. Therefore, it suffices to define the isometry on these monomials, and trivially extend by linearity.
\end{itemize}

With these ideas in mind, we will prove the following.
\begin{theorem} \label{theorem:isomorphism}
    The  Hilbert space of extensive observables $\mathcal{H}$, Definition \ref{defn:extensive_hilbert_spcae}, is isomorphic to the orthogonal direct sum of the $L^2$-spaces $\mathcal{H}_P := L^2_{\mathrm{anti}}(\Sigma_P, d\mu_P)$:
\begin{equation}
    \mathcal{H} \cong \mathcal{H}_{\rm macro} := \bigoplus_{P=1}^\infty \mathcal{H}_P
\end{equation}
where  $\mathcal{H}_P$ is the Hilbert space of complex-valued functions $\Psi(k, q)$, defined on the $2P-1$ dimensional torus $\Sigma_P := \left\{ (k_1, \dots, k_P \, ; \, q_1, \dots, q_P) \in [-\pi, \pi)^{2P} \;\Bigg|\; \sum_{m=1}^P k_m \equiv \sum_{m=1}^P q_m \pmod{2\pi} \right\} \cong \mathbb{T}^{2P-1}$, that are fully anti-symmetric under the exchange of any two particle momenta ($k_a \leftrightarrow k_b$) and anti-symmetric under the exchange of any two hole momenta ($q_a \leftrightarrow q_b$). In the global coordinates $(k_1,\dots,k_P; q_1,\dots,q_{P-1}) \in \mathbb{T}^{2P-1}$ with $q_P \equiv \sum_{m=1}^P k_m - \sum_{m=1}^{P-1} q_m \pmod{2\pi}$ and $(2P-1)$-dimensional Lebesgue measure $d\sigma_P := d^P k\, d^{P-1} q'$ on $\Sigma_P \cong \mathbb{T}^{2P-1}$, the weighted sector measure $d\mu_P$ (normalized by the combinatorial and Fourier factor $(P!)^{-2}(2\pi)^{-(2P-1)}$) is
\begin{equation}
\begin{aligned}
    d\mu_P &:= \frac{1}{(P!)^2 (2\pi)^{2P-1}} \left(\prod_{m=1}^P f(k_m) \tilde{f}(q_m)\right) d\sigma_P \\
    &= \frac{1}{(P!)^2 (2\pi)^{2P-1}}\, \delta_{2\pi}\!\left(\sum_{m=1}^P q_m - \sum_{m=1}^P k_m\right) \left(\prod_{m=1}^P f(k_m) \tilde{f}(q_m)\right) d^P k\, d^P q.
\end{aligned}
\end{equation}
\end{theorem}

Hence, the geometry of $\mathcal{H}_P$ is given by the weighted $L^2$ inner product on $\Sigma_P \cong \mathbb{T}^{2P-1}$:
\begin{equation}
\begin{aligned}
    \langle \Psi, \Omega \rangle_{\mathcal{H}_P} &= \int_{\Sigma_P} \overline{\Psi(k,q)}\, \Omega(k,q)\, d\mu_P(k,q) \\
    &= \frac{1}{(P!)^2 (2\pi)^{2P-1}} \int_{[-\pi,\pi)^{2P}} \delta_{2\pi}\!\left( \sum_{m=1}^P q_m - \sum_{m=1}^P k_m \right) \left[ \prod_{m=1}^P f(k_m)\tilde{f}(q_m) \right] \\
    &\qquad\qquad\qquad\qquad\qquad\qquad \times \overline{\Psi(k,q)} \, \Omega(k,q) \, d^P k \, d^P q.
\end{aligned}
\end{equation}
Note that for $P = 1$, the antisymmetry condition is vacuous, $\Sigma_1 = \{(k, k) \mid k \in \mathbb{T}\} \cong \mathbb{T}$, and the measure $d\mu_1$ reduces to $f(k)\tilde{f}(k)\frac{dk}{2\pi}$, so $\mathcal{H}_1 \cong L^2(\mathbb{T}, f(k)\tilde{f}(k)\frac{dk}{2\pi})$; in this sector we will write $\Psi_1(k) := \Psi_1(k, k)$ and $\Phi_1([A])(k) := \Phi_1([A])(k, k)$.
To establish the isomorphism, we first show the following Lemma which uses Proposition \ref{prop:decomposition} in order to establish an isometry between the quotient space $\mathcal{V}$ and  $\oplus_P \mathcal{H}_P$.

We define a linear mapping from the pre-Hilbert space $\mathcal{V}$ into $\mathcal{H}_{\text{macro}}$ by specifying its action on the basis $\mathcal{B}_\mathcal{V}$ and extending by linearity.

\begin{defn}[The Mapping $\Phi$]\label{def:Phi_map}
Let $[:A_{0,W,Z}:_ω] \in \mathcal{B}_\mathcal{V}$ with $|W|=|Z|=P$ number of creation and annihilation operators, where $W = \{0 = \tilde{w}_1 < \tilde{w}_2 < \dots < \tilde{w}_P\}$ and $Z = \{\tilde{z}_1 < \dots < \tilde{z}_P\}$ denote the anchored site coordinates (that is, for any translate $A_{W', Z'} = \tau_{w'_1}(A_{0,W,Z})$, $\tilde{w}_b := w'_b - w'_1$ and $\tilde{z}_d := z'_d - w'_1$ for $1 \le b, d \le P$). We define the map $\Phi: \mathcal{V} \to \mathcal{H}_{\text{macro}}$ such that its projection onto the $N$-th sector $\mathcal{H}_N$ is:
\begin{equation}
    \Phi_N\left( [:A_{0,W,Z}:_ω] \right)(k, q) = 
    \begin{cases} 
      0 & \text{if } N \neq P \\
      \det_{P \times P} \Big( e^{-i q_a \tilde{w}_b} \Big) \det_{P \times P} \Big( e^{i k_c \tilde{z}_d} \Big) & \text{if } N = P 
   \end{cases}
\end{equation}
For an arbitrary element $[A] = \sum_{i} \lambda_{i} [:A{_{0,W_i,Z_i}}:_ω] \in \mathcal{V}$, $[:A_{0,W_i,Z_i}:_\omega] \in \mathcal{B}_{\mathcal{V}}$,  the map is extended by linearity:
\begin{equation}
    \Phi([A]) = \sum_{i} \lambda_{i} \Phi\left( [:A{_{0,W_i,Z_i}}:_ω] \right)
\end{equation}
\end{defn}

\begin{lemma}
For any $[:A{_{0,W_i,Z_i}}:_ω] \in \mathcal{B}_\mathcal{V}$, the mapped function $\Phi_P([:A{_{0,W_i,Z_i}}:_ω])$ belongs to $\mathcal{H}_P$.
\end{lemma}
\begin{proof}
{ Writing $W = W_i$ and $Z = Z_i$ ($|W| = |Z| = P$), the function $\Phi_P([:A_{0,W,Z}:_\omega])(k, q) = \det_{P\times P}(e^{-iq_a \tilde{w}_b})\det_{P\times P}(e^{ik_c \tilde{z}_d})$ from Definition~\ref{def:Phi_map} is continuous and bounded on the compact torus $\Sigma_P$, and therefore belongs to $L^2(\Sigma_P, d\mu_P)$ since $d\mu_P$ is a finite measure. Exchanging any two particle momenta $k_c \leftrightarrow k_{c'}$ swaps two rows of the second determinant, and exchanging any two hole momenta $q_a \leftrightarrow q_{a'}$ swaps two rows of the first determinant, reversing the sign in both cases. Thus $\Phi_P([:A_{0,W,Z}:_\omega]) \in L^2_{\mathrm{anti}}(\Sigma_P, d\mu_P) = \mathcal{H}_P$.}
\end{proof}

\begin{corollary}\label{cor:Phi_monomials}
    The linear map $Φ:\mathcal{V} \to  \bigoplus_{P=1}^\infty \mathcal{H}_P $ defined above, acts on canonically ordered monomials $A= A_{WZ} \in \mathfrak{U}_{\mathrm{loc}}^{U(1)}$ with $|W| = |Z| = N$ by
\begin{equation}
    \Phi([A]) = \Phi_1([A]) \oplus \Phi_2([A]) \oplus \dots \oplus \Phi_N([A]) \oplus 0 \oplus 0 \dots
\end{equation}
with
   \begin{align}   
    \Phi_P([A])(k, q) &= (-1)^{\sigma(N,P)} \sum_{\substack{I_A, J_A \subset \{1,\dots,N\} \\ |I_A| = |J_A| = P}} (-1)^{\Sigma I_A + \Sigma J_A} \det \left( M^A_{I_A^c, J_A^c} \right) \det_{P \times P} \Big( e^{-i q_m w_n} \Big)_{n \in I_A} \det_{P \times P} \Big( e^{i k_m z_n} \Big)_{n \in J_A}
\end{align}

\end{corollary}
\begin{proof}
    This follows from Lemma~\ref{lem:Psi_thermal} in Appendix~\ref{app:null_space}.
\end{proof}
\begin{lemma}\label{lem:Phi_isometry}
     $Φ$ has the following properties:
    \begin{enumerate}
        \item it is an  isometry 
        \item  its image $Φ(\mathcal{V})$ is dense in $ \bigoplus_{P=1}^\infty \mathcal{H}_ P$.
    \end{enumerate}
\end{lemma}
\begin{proof}[Proof of Lemma~\ref{lem:Phi_isometry}(1)]
{By sesquilinearity of both inner products, it suffices to check the identity on canonically ordered monomials $A = A_{XY}, B = B_{WZ} \in \mathfrak{U}_{\mathrm{loc}}^{U(1)}$ with $|X|=|Y|=N$ and $|W|=|Z|=M$. Comparing Proposition~\ref{prop:decomposition} with Corollary~\ref{cor:Phi_monomials} shows that $\Psi_{A_{XY}}^{(P)}|_{\Sigma_P} = \Phi_P([A])$ and $\Psi_{B_{WZ}}^{(P)}|_{\Sigma_P} = \Phi_P([B])$ for every $1 \le P \le \min(N,M)$, so each channel $S_{2P}$ in \eqref{eq:S_2P} coincides with $\langle \Phi_P([A]), \Phi_P([B]) \rangle_{\mathcal{H}_P}$.}
Hence, by sesquilinearity, for any $A,B \in \mathfrak{U}_{\mathrm{loc}}^{U(1)}$ the spatial sum is decomposed into an orthogonal geometric inner product (a finite sum since $A, B$ have bounded degree):
\begin{equation}
    \langle A, B \rangle =  \langle \Phi([A]), \Phi([B]) \rangle_{\mathcal{H}_{\mathrm{macro}}} \equiv  \sum_{P=1}^{\infty} \langle \Phi_P([A]), \Phi_P([B]) \rangle_{\mathcal{H}_P}
\end{equation}
Therefore, $Φ$ is an isometry.

\end{proof}

\subsection{Completion}
The map $Φ$ defined in Definition~\ref{def:Phi_map} isometrically maps arbitrary monomials $\prod_i a^{\#}_i$ to functions in $\oplus \mathcal{H}_P$. First, we show that the image $Φ(\mathcal{V})$ is dense in $\oplus \mathcal{H}_P$, proving property $2$ of Lemma~\ref{lem:Phi_isometry}. This will allow us to extend $Φ:\mathcal{V} \to \oplus \mathcal{H}_P $ (by the Bounded Linear Transformation Theorem) 
to a map $\overline{Φ}$ over $\mathcal{H}$. Density of $Φ(\mathcal{V})$ and isometry of $Φ$ will imply $\overline{Φ}$ is an isomorphism between the abstract Hilbert space of extensive observables $\mathcal{H}$ and the explicit Hilbert space $\oplus \mathcal{H}_P $.

\begin{proof}[Proof of Lemma~\ref{lem:Phi_isometry}(2)]
Let $\mathcal{V}_P := \mathrm{Span}\{[:A_{0,W,Z}:_\omega] \in \mathcal{B}_{\mathcal{V}} \mid |W|=|Z|=P\} \subset \mathcal{V}$. By Definition~\ref{def:Phi_map}, $\Phi(\mathcal{V}_P)$ lies purely in the $P$-th sector $\mathcal{H}_P$ (with $\Phi_N(\mathcal{V}_P) = \{0\}$ for $N \neq P$), so to prove density of $\Phi(\mathcal{V})$ in $\bigoplus_{P=1}^\infty \mathcal{H}_P$ it suffices to show that $\Phi_P(\mathcal{V}_P)$ is dense in $\mathcal{H}_P$ for every $P \ge 1$.

By the Stone--Weierstrass theorem, the algebra of all trigonometric polynomials on $\Sigma_P \cong \mathbb{T}^{2P-1}$ is uniformly dense in $C(\Sigma_P)$, and hence dense in $L^2(\Sigma_P, d\mu_P)$ since $d\mu_P$ is a finite Radon measure. Because $d\mu_P$ is invariant under the permutation group $\mathcal{S}_P \times \mathcal{S}_P$ acting independently on $(k_1,\dots,k_P)$ and $(q_1,\dots,q_P)$, the antisymmetrization operator
\begin{equation}
(\mathcal{P}_{\mathrm{anti}} F)(k, q) := \frac{1}{(P!)^2} \sum_{\pi, \sigma \in \mathcal{S}_P} \mathrm{sgn}(\pi)\,\mathrm{sgn}(\sigma)\, F\big(k_{\pi(1)},\dots,k_{\pi(P)};\, q_{\sigma(1)},\dots,q_{\sigma(P)}\big)
\end{equation}
is an orthogonal projection from $L^2(\Sigma_P, d\mu_P)$ onto $L^2_{\mathrm{anti}}(\Sigma_P, d\mu_P) = \mathcal{H}_P$. Applying $\mathcal{P}_{\mathrm{anti}}$ to any Fourier character $e^{-i\sum_{m=1}^P q_m w_m + i\sum_{m=1}^P k_m z_m}$ on $\Sigma_P$ ($w_m, z_m \in \mathbb{Z}$) yields $\frac{1}{(P!)^2}\det_{P\times P}(e^{-iq_m w_n})\det_{P\times P}(e^{ik_m z_n})$, which vanishes if any two $w_m$ or any two $z_m$ coincide, and otherwise equals (up to a sign and the factor $(P!)^{-2}$) $\Phi_P([:A_{0, W_0, Z_0}:_\omega])$ for the anchored shift $(W_0, Z_0)$ of $(W, Z)$. Thus $\mathcal{P}_{\mathrm{anti}}$ maps the dense space of trigonometric polynomials into $\Phi_P(\mathcal{V}_P)$. By continuity of the orthogonal projection $\mathcal{P}_{\mathrm{anti}}$, $\Phi_P(\mathcal{V}_P)$ is dense in $\mathcal{H}_P$.

Consequently, for any $\epsilon > 0$ and any $\Psi = (\Psi_P)_{P=1}^\infty \in \mathcal{H}_{\text{macro}}$, choosing $N$ large enough that $\sum_{P > N} \lVert \Psi_P \rVert_{\mathcal{H}_P}^2 < \epsilon^2/2$ and picking $[A_P] \in \mathcal{V}_P$ with $\lVert \Psi_P - \Phi_P([A_P]) \rVert_{\mathcal{H}_P}^2 < \epsilon^2/(2N)$ for $1 \le P \le N$, the finite sum $[A] := \sum_{P=1}^N [A_P] \in \mathcal{V}$ satisfies:
\begin{equation}
    ||\Psi - \Phi([A])||_{\mathcal{H}_{\text{macro}}} < \epsilon
\end{equation}
proving the density of the image.
\end{proof}

The above is just the abstract completion of the pre-Hilbert space. It can be insightful to look at what type of observables complete this space.  Let's start with a simple operator $a^*_0 a_x$ and consider linear combinations 
\begin{equation}
    A(g) = \sum_{x \in \mathbb{Z}} g(x) a_0^* a_x 
\end{equation}
For this to be a well-defined local observable, $g$ needs to have finite support, hence we construct a sequence of truncated smearing functions $g_m$:
\begin{equation}
    g_m(x) = \begin{cases} 
      g(x) & \text{for } |x| \le m \\ 
      0 & \text{for } |x| > m 
   \end{cases}
\end{equation}
{ Since $\Phi_1([A(g_m)])(k) = \sum_{|x| \le m} g(x) e^{ikx}$ and $\Phi_P([A(g_m)]) = 0$ for $P \ge 2$, the isometry of $\Phi$, the bounds \eqref{eq:weight_bounds}, and Parseval's identity on $\mathbb{T}$ give}
\begin{equation}
    c_\beta \sum_{n < |x| \le m} |g(x)|^2 \le \, || [A(g_m)] - [A(g_n)] ||_{\mathcal{H}}^2 \le \frac{1}{4} \sum_{n < |x| \le m} |g(x)|^2
\end{equation}
Thus, for $[A(g_m)]$ to be a Cauchy sequence, $g$ has to be an $\ell^2$ function. In the completion, $\lim [A(g_m)] \in \mathcal{H}$, and in $\mathcal{H}_1$ (i.e.\ in $L^2$-norm) we can in fact calculate:
\begin{equation}
    \lim_{m\to\infty} \Phi_1([A(g_m)]) (k) = \sum_x g(x) e^{ikx} = \check{g}(k)
\end{equation}
Therefore, any square-summable function $g(x)$ (by finitely-supported truncations) gives rise to  a Cauchy-sequence of extensive observables in the quotient $\mathcal{V}$, and the limit of this Cauchy-sequence, which lives in the completion $\mathcal{H}$ is the Fourier transform of $g$.

We can follow the same procedure for higher order monomials. Consider a thermal canonically-ordered monomial of $N$ pairs. Let $g : \mathbb{Z}^N \times \mathbb{Z}^N \to \mathbb{C}$ be a smearing function with finite support (meaning $g(w, z)$ is non-zero only for a finite number of lattice sites). We define the multi-local operator:
\begin{equation}
    B(g) = \sum_{w \in \mathbb{Z}^N} \sum_{z \in \mathbb{Z}^N} g(w_1, \dots, w_N ; z_1, \dots, z_N) : a_{w_1}^* \dots a_{w_N}^* a_{z_1} \dots a_{z_N} :_\omega
\end{equation}
Because $g$ has finite support, $B(g)$ is a finite linear combination of local operators, so $B(g) \in \mathfrak{U}_{\mathrm{loc}}^{U(1)}$.

Apply the map $\Phi$ to this  operator: because the map is linear, it commutes with the sum over the spatial coordinates $w$ and $z$. A similar calculation gives:
\begin{equation}
    \Phi_N([B(g)])(k, q) = \sum_{w, z} g(w; z) \det_{N \times N} \Big( e^{-i q_a w_b} \Big) \det_{N \times N} \Big( e^{i k_c z_d} \Big)
\end{equation}
By expanding the determinants as sums over permutations $\pi, \sigma \in S_N$, we can rewrite this as $(N!)^2$ times the  multi-dimensional discrete Fourier transform of the fully anti-symmetrized smearing function restricted to $\Sigma_N$:
\begin{equation}
    \Phi_N([B(g)])(k, q) = (N!)^2 \, \check{g}_{\mathrm{anti}}(k_1, \dots, k_N ; q_1, \dots, q_N)\big|_{\Sigma_N}
\end{equation}
where $\check{g}_{\mathrm{anti}}(k, q)|_{\Sigma_N} \in \mathcal{H}_N = L^2_{\mathrm{anti}}(\Sigma_N, d\mu_N)$ is a trigonometric polynomial in $2N$ variables restricted to the $(2N-1)$-dimensional torus $\Sigma_N$.

Combining the isometry and density established in Lemma~\ref{lem:Phi_isometry}, we now complete the proof of Theorem~\ref{theorem:isomorphism}, showing that $\Phi$ extends uniquely to a unitary isomorphism $\overline{\Phi} : \mathcal{H} = \overline{\mathcal{V}} \xrightarrow{\sim} \mathcal{H}_{\mathrm{macro}} = \bigoplus_{P=1}^\infty \mathcal{H}_P$.

\begin{proof}[Proof of Theorem~\ref{theorem:isomorphism}]
The map $\Phi: \mathcal{V} \to \mathcal{H}_{\text{macro}}$ is a densely defined, norm-preserving linear operator (an isometry). By the Bounded Linear Transformation (B.L.T.) theorem, any isometry defined on a dense subspace of a Hilbert space extends uniquely to a continuous isometry $\overline{\Phi} : \overline{\mathcal{V}} \to \mathcal{H}_{\mathrm{macro}}$ on the completion of that subspace. 

Since the image $\Phi(\mathcal{V})$ is dense in the complete target space $\mathcal{H}_{\text{macro}}$, the unique extension $\overline{\Phi}$ has a closed image that must be the entirety of $\mathcal{H}_{\text{macro}}$. Therefore, $\overline{\Phi}$ is surjective. An isometry that is surjective is a unitary operator, establishing the  Hilbert space isomorphism $\overline{\mathcal{V}} \cong \mathcal{H}_{\text{macro}}$.
\end{proof}

\subsection{Time evolution on the space of extensive observables}\label{sec:time_evol}

Let $\tau_t$ be the Heisenberg time-evolution $*$-automorphism on the quasi-local $C^*$-algebra $\mathfrak{U}$ generated by the local Hamiltonian \eqref{eq:local_hamiltonian}, with smooth dispersion $\epsilon \in C^\infty(\mathbb{T})$ ( $\epsilon(k) = 2J\cos k$). We want to transfer the microscopic quantum time evolution to the macroscopic Hilbert space of extensive observables. Let us start with some preliminaries. On momentum generators, $\tau_t(c_k^*) = e^{i\epsilon(k)t} c_k^*$ and $\tau_t(c_k) = e^{-i\epsilon(k)t} c_k$. Using $a_x = \frac{1}{\sqrt{2\pi}} \int_{-\pi}^\pi dk \, e^{ikx} c_k$, the action on lattice generators in  $\mathfrak{U}$ is:
\begin{equation}
    \tau_t(a_w^*) = \sum_{u \in \mathbb{Z}} \mathcal{K}_t(u - w) a_u^*, \qquad \tau_t(a_z) = \sum_{v \in \mathbb{Z}} \overline{\mathcal{K}_t(v - z)} a_v
\end{equation}
where the single-particle dynamical kernel is:
\begin{equation}
    \mathcal{K}_t(x) = \int_{-\pi}^\pi \frac{dp}{2\pi} \, e^{i p x + i \epsilon(p) t}
\end{equation}

\begin{lemma}[Rapid Decay and Uniform Fourier Convergence]
\label{lem:kernel}
For every $t \in \mathbb{R}$, $\mathcal{K}_t \in \ell^1(\mathbb{Z})$. Consequently, for any $w \in \mathbb{Z}$, the truncated sum
\begin{equation}
    S_R(p; w) := \sum_{u = -R}^R \mathcal{K}_t(u - w) e^{-i p u}
\end{equation}
converges uniformly for $p \in [-\pi, \pi)$ as $R \to \infty$ to $e^{i \epsilon(p) t} e^{-i p w}$.
\end{lemma}
\begin{proof}
Since $p \mapsto e^{i \epsilon(p) t}$ is smooth and $2\pi$-periodic, repeated integration by parts gives $|\mathcal{K}_t(x)| \le C_m (1 + |x|)^{-m}$ for all $m \in \mathbb{N}$; taking $m = 2$ yields $\mathcal{K}_t \in \ell^1(\mathbb{Z})$. Moreover, $\mathcal{K}_t(u - w) = \int_{-\pi}^\pi \frac{dp}{2\pi} (e^{i \epsilon(p) t} e^{-i p w}) e^{i p u}$ is the $u$-th Fourier coefficient of the smooth function $p \mapsto e^{i \epsilon(p) t} e^{-i p w}$. Since $\sum_{u \in \mathbb{Z}} |\mathcal{K}_t(u - w)| = \lVert \mathcal{K}_t \rVert_{\ell^1} < \infty$, the Weierstrass M-test implies that $S_R(p; w)$ converges uniformly on $[-\pi, \pi)$ to $e^{i \epsilon(p) t} e^{-i p w}$.
\end{proof}

\begin{lemma}[Compatibility with Thermal Normal Ordering]
\label{lem:wick_commute}
Thermal normal ordering extends continuously in $\mathfrak{U}$-norm (linearly in each $f_i$ and conjugate-linearly in each $g_j$) to arbitrary products $:a^*(f_1)\dots a^*(f_P) a(g_1)\dots a(g_P):_\omega$ with $f_i, g_j \in \ell^2(\mathbb{Z})$ (antisymmetric under permutations of the $f_i$ or of the $g_j$, and vanishing on repeated site indices within each group separately). For any $w_1, \dots, w_P, z_1, \dots, z_P \in \mathbb{Z}$, we have that time evolution commutes with thermal ordering
\begin{equation}
    \tau_t\big( : a_{w_1}^* \dots a_{w_P}^* a_{z_1} \dots a_{z_P} :_\omega \big) = \ : \tau_t(a_{w_1}^*) \dots \tau_t(a_{w_P}^*) \tau_t(a_{z_1}) \dots \tau_t(a_{z_P}) :_\omega
\end{equation}

\end{lemma}
\begin{proof}
We extend the recursive definition \eqref{eq:thermal_wick_def} to arbitrary tuples $f = (f_1,\dots,f_P),\, g = (g_1,\dots,g_P) \in \ell^2(\mathbb{Z})^P$ by setting $A_{f,g} := a^*(f_1)\cdots a^*(f_P)\, a(g_1)\cdots a(g_P)$, $M^A_{a,b} := \omega(a^*(f_a)a(g_b)) = \langle g_b, T_\beta f_a \rangle_{\ell^2}$ ($1 \le a,b \le P$), and defining recursively in $P \ge 1$
\begin{equation*}
    :A_{f,g}:_\omega \;:=\; A_{f,g} - \omega(A_{f,g})\mathbf{1} - \sum_{K=1}^{P-1} (-1)^{\sigma(P,K)} \sum_{\substack{I,J \subset \{1,\dots,P\} \\ |I|=|J|=K}} (-1)^{\Sigma I + \Sigma J} \det\!\big(M^A_{I^c, J^c}\big)\, :A_{f_I, g_J}:_\omega,
\end{equation*}
where $A_{f_I,g_J} := \prod_{i \in I} a^*(f_i) \prod_{j \in J} a(g_j)$ with indices in $I, J$ ordered increasingly, and $\omega(A_{f,g}) = (-1)^{P(P-1)/2}\det M^A$ by Theorem~\ref{thm:quasi_free} (reversing the $P$ anticommuting annihilation operators). This agrees with \eqref{eq:thermal_wick_def} when $f_a = e_{w_a}$, $g_b = e_{z_b}$ with strictly increasing site indices.

We check multilinearity, boundedness, and antisymmetry by induction on $P \ge 1$. For $P = 1$, $\wick{a^*(f_1)a(g_1)} = a^*(f_1)a(g_1) - \langle g_1, T_\beta f_1 \rangle_{\ell^2}\mathbf{1}$ is linear in $f_1$, conjugate-linear in $g_1$, satisfies $\lVert :a^*(f_1)a(g_1):_\omega \rVert_{\mathfrak{U}} \le 2\lVert f_1 \rVert_{\ell^2}\lVert g_1 \rVert_{\ell^2}$ (since $\lVert a^*(f) \rVert_{\mathfrak{U}} = \lVert a(f) \rVert_{\mathfrak{U}} = \lVert f \rVert_{\ell^2}$ and $\lVert T_\beta \rVert \le 1$), and antisymmetry is vacuous. Assume the claims hold for all degrees $1 \le K \le P-1$. In every term of the recursion, each $f_a$ appears exactly once (linearly, either in $A_{f,g}$, in row $a$ of $M^A_{I^c,J^c}$ if $a \in I^c$, or in $:A_{f_I,g_J}:_\omega$ if $a \in I$), and each $g_b$ appears exactly once (conjugate-linearly, either in $A_{f,g}$, in column $b$ of $M^A_{I^c,J^c}$ if $b \in J^c$, or in $:A_{f_I,g_J}:_\omega$ if $b \in J$). Since $|M^A_{a,b}| \le \lVert f_a \rVert_{\ell^2}\lVert g_b \rVert_{\ell^2}$, the Leibniz determinant expansion gives $|\det M^A_{I^c,J^c}| \le (P-K)!\prod_{a\in I^c}\lVert f_a\rVert_{\ell^2}\prod_{b\in J^c}\lVert g_b\rVert_{\ell^2}$, and the triangle inequality yields
\begin{equation*}
    \lVert :A_{f,g}:_\omega \rVert_{\mathfrak{U}} \le C_P \prod_{i=1}^P \lVert f_i \rVert_{\ell^2}\lVert g_i \rVert_{\ell^2}, \qquad C_P := 1 + P! + \sum_{K=1}^{P-1} \binom{P}{K}^2 (P-K)!\, C_K
\end{equation*}
(with $C_1 = 2$). Together with multilinearity, this gives joint continuity in $\mathfrak{U}$-norm on $\ell^2(\mathbb{Z})^{2P}$.

To prove antisymmetry in $f$, consider swapping two adjacent arguments $f_r \leftrightarrow f_{r+1}$ ($1 \le r \le P-1$). Both $A_{f,g}$ and $\omega(A_{f,g})\mathbf{1}$ change sign because $\{a^*(f_r), a^*(f_{r+1})\} = 0$. In the sum over $I, J$ (for fixed $K$ and $J$), there are three cases:
\begin{itemize}
    \item If $r, r+1 \in I^c$, two adjacent rows of $M^A_{I^c,J^c}$ are exchanged, negating $\det(M^A_{I^c,J^c})$ while leaving $(-1)^{\Sigma I}$ and $:A_{f_I,g_J}:_\omega$ unchanged.
    \item If $r, r+1 \in I$, two adjacent creation arguments of $:A_{f_I,g_J}:_\omega$ are exchanged, negating it by the induction hypothesis while leaving $(-1)^{\Sigma I}$ and $\det(M^A_{I^c,J^c})$ unchanged.
    \item If $|I \cap \{r, r+1\}| = 1$, pair $I$ with $I' := I \triangle \{r, r+1\}$. Since $r$ and $r+1$ occupy the exact same relative position in the increasing orderings of $I, I'$ (and of $I^c, (I')^c$), swapping $f_r \leftrightarrow f_{r+1}$ sends $\det(M^A_{I^c,J^c})\, :A_{f_I,g_J}:_\omega$ identically to $\det(M^A_{(I')^c,J^c})\, :A_{f_{I'},g_J}:_\omega$, whereas $\Sigma I' - \Sigma I = \pm 1$ flips $(-1)^{\Sigma I}$.
\end{itemize}
Hence every adjacent transposition negates $:A_{f,g}:_\omega$, so $:A_{f,g}:_\omega$ is antisymmetric under all permutations of $(f_1,\dots,f_P)$. The exact same argument applies to adjacent swaps $g_s \leftrightarrow g_{s+1}$ (using $\{a(g_s), a(g_{s+1})\} = 0$ and column swaps of $M^A_{I^c,J^c}$). In particular, $\wick{A_{f,g}} = 0$ whenever $f_a = f_b$ or $g_a = g_b$ for $a \neq b$ (and hence on repeated site indices within each group separately).

Finally, because $\tau_t$ is a linear Bogoliubov $*$-automorphism and the Gibbs state $\omega$ is $\tau_t$-invariant ($\omega(\tau_t(X) \tau_t(Y)) = \omega(XY)$), every internal contraction of the time-evolved generators equals the corresponding $t=0$ contraction. Applying $\tau_t$ to the finite Wick expansion of $: a_{w_1}^* \dots a_{z_P} :_\omega$ therefore yields $: \tau_t(a_{w_1}^*) \dots \tau_t(a_{z_P}) :_\omega$.
\end{proof}

Because $\tau_t(A) \notin \mathfrak{U}_{\mathrm{loc}}$ for $t \neq 0$, we cannot apply the quotient map $[\,\cdot\,]$ directly to $\tau_t(A)$. Instead, we truncate the spatial sums of Lemma \ref{lem:wick_commute} to a finite box $[-R, R]$.

\begin{defn}[Spatially Truncated Basis Elements]
\label{def:truncation}
For each basis element $[:A_{0,W,Z}:_ω] \in \mathcal{B}_{\mathcal{V}}$ (with $|W|=|Z|=P$, $W = \{0 = \tilde{w}_1 < \dots < \tilde{w}_P\}$, $Z = \{\tilde{z}_1 < \dots < \tilde{z}_P\}$) and each cutoff $R \in \mathbb{N}$, define the strictly local operator $A_{0,W,Z}^{( R)}(t) \in \mathfrak{U}_{\mathrm{loc}}^{U(1)}$ by:
\begin{equation}
    A_{0,W,Z}^{( R)}(t) := \sum_{x_1 = -R}^R \dots \sum_{x_P = -R}^R \sum_{y_1 = -R}^R \dots \sum_{y_P = -R}^R \left( \prod_{b=1}^P \mathcal{K}_t(x_b - \tilde{w}_b) \prod_{d=1}^P \overline{\mathcal{K}_t(y_d - \tilde{z}_d)} \right) : a_{x_1}^* \dots a_{x_P}^* a_{y_1} \dots a_{y_P} :_\omega
\end{equation}
Note that since this sum is finite, it is a local observable, so its equivalence class  is  well-defined.
\end{defn}

\begin{theorem}[Cauchy Convergence and Phase Factorization on Basis Elements]
\label{thm:basis_phase}
For every basis element $[:A_{0,W,Z}:_ω] \in \mathcal{B}_{\mathcal{V}}$ and every $t \in \mathbb{R}$:
\begin{enumerate}
    \item The sequence of equivalence classes $\big( [A_{0,W,Z}^{( R)}(t)] \big)_{R=1}^\infty$ is a Cauchy sequence in $\mathcal{V}$ with respect to $\lVert \cdot \rVert_{\mathcal{V}}$, and therefore converges to a unique element in the completion $\overline{\mathcal{V}}$.
    \item Under the extended isomorphism $\overline{\Phi} : \overline{\mathcal{V}} \xrightarrow{\sim} \mathcal{H}_{\mathrm{macro}}$, the limit lies strictly in $\mathcal{H}_P$ and is given on $\Sigma_P$ by:
    \begin{equation}
        \overline{\Phi}_P\left( \lim_{R \to \infty} [A_{0,W,Z}^{( R)}(t)] \right)(k, q) = \exp\left( i t \sum_{m=1}^P \big( \epsilon(q_m) - \epsilon(k_m) \big) \right) \Phi_P\big([:A_{0,W,Z}:_ω]\big)(k, q)
    \end{equation}
\end{enumerate}
\end{theorem}
\begin{proof}
By linearity of the quotient map $[\,\cdot\,]$ and of $\Phi$ on finite sums, we apply Lemma~\ref{lem:Psi_thermal} term-by-term to Definition \ref{def:truncation} (note that although Lemma~\ref{lem:Psi_thermal} is stated for strictly ordered index sets, both $:a_{x_1}^* \dots a_{x_P}^* a_{y_1} \dots a_{y_P}:_\omega$---by Lemma~\ref{lem:wick_commute}---and $\det_{P\times P}(e^{-iq_a x_b})\det_{P\times P}(e^{ik_c y_d})$ are antisymmetric under permutations of $(x_1,\dots,x_P)$ and of $(y_1,\dots,y_P)$ and vanish on repeated indices, so \eqref{eq:Psi_on_thermal} extends identically to arbitrary unordered tuples in $\mathbb{Z}^P$). For $N \neq P$, $\Phi_N([A_{0,W,Z}^{(R)}(t)]) = 0$. For $N = P$ and $(k, q) \in \Sigma_P$:
\begin{multline}
    \Phi_P\big([A_{0,W,Z}^{( R)}(t)]\big)(k, q) = \left[ \sum_{x_1,\dots,x_P = -R}^R \left( \prod_{b=1}^P \mathcal{K}_t(x_b - \tilde{w}_b) \right) \det_{P \times P}\Big( e^{-i q_a x_b} \Big) \right] \\
   \times \left[ \sum_{y_1,\dots,y_P = -R}^R \left( \prod_{d=1}^P \overline{\mathcal{K}_t(y_d - \tilde{z}_d)} \right) \det_{P \times P}\Big( e^{i k_c y_d} \Big) \right]
\end{multline}
In the matrix $(e^{-i q_a x_b})_{a,b=1}^P$, column $b$ depends solely on the summation index $x_b$. By multilinearity of the determinant with respect to its columns, we bring each sum $\sum_{x_b = -R}^R \mathcal{K}_t(x_b - \tilde{w}_b)$ inside column $b$, and similarly bring $\sum_{y_d = -R}^R \overline{\mathcal{K}_t(y_d - \tilde{z}_d)}$ inside column $d$ of the second determinant:
\begin{align}
    \Phi_P\big([A_{0,W,Z}^{(R)}(t)]\big)(k, q) &= \det_{P \times P}\left( \sum_{x_b = -R}^R \mathcal{K}_t(x_b - \tilde{w}_b) e^{-i q_a x_b} \right) \det_{P \times P}\left( \sum_{y_d = -R}^R \overline{\mathcal{K}_t(y_d - \tilde{z}_d)} e^{i k_c y_d} \right) \nonumber \\
    &= \det_{P \times P}\Big( S_R(q_a; \tilde{w}_b) \Big) \det_{P \times P}\Big( \overline{S_R(k_c; \tilde{z}_d)} \Big)
\end{align}

By Lemma \ref{lem:kernel}, as $R \to \infty$, $S_R(q_a; \tilde{w}_b) \to e^{i \epsilon(q_a) t} e^{-i q_a \tilde{w}_b}$ and $\overline{S_R(k_c; \tilde{z}_d)} \to e^{-i \epsilon(k_c) t} e^{i k_c \tilde{z}_d}$ uniformly on $[-\pi, \pi)$, with uniform bound $|S_R| \le \lVert \mathcal{K}_t \rVert_{\ell^1}$. Since polynomials of uniformly convergent bounded functions converge uniformly, the product of the two determinants converges uniformly on $\Sigma_P$ to:
\begin{equation}
    \Psi_{W, Z, t}^{(P)}(k, q) := \det_{P \times P}\Big( e^{i \epsilon(q_a) t} e^{-i q_a \tilde{w}_b} \Big) \det_{P \times P}\Big( e^{-i \epsilon(k_c) t} e^{i k_c \tilde{z}_d} \Big)
\end{equation}
In the first determinant, the factor $e^{i \epsilon(q_a) t}$ depends only on the row index $a$; in the second determinant, $e^{-i \epsilon(k_c) t}$ depends only on the row index $c$. By multilinearity of the determinant with respect to its rows, we factor these scalars out of each row $1, \dots, P$:
\begin{align}
    \Psi_{W, Z, t}^{(P)}(k, q) &= \left( \prod_{a=1}^P e^{i \epsilon(q_a) t} \right) \det_{P \times P}\Big( e^{-i q_a \tilde{w}_b} \Big) \left( \prod_{c=1}^P e^{-i \epsilon(k_c) t} \right) \det_{P \times P}\Big( e^{i k_c \tilde{z}_d} \Big) \nonumber \\
    &= \exp\left( i t \sum_{m=1}^P \big( \epsilon(q_m) - \epsilon(k_m) \big) \right) \Phi_P\big([:A_{0,W,Z}:_ω]\big)(k, q)
\end{align}

Because the measure $d\mu_P$ on $\Sigma_P$ is finite, uniform convergence on $\Sigma_P$ implies convergence in $\mathcal{H}_P = L^2_{\mathrm{anti}}(\Sigma_P, d\mu_P)$. Thus $\big( \Phi([A_{0,W,Z}^{( R)}(t)]) \big)_{R=1}^\infty$ converges in $\mathcal{H}_{\text{macro}}$, and is therefore Cauchy in $\mathcal{H}_{\text{macro}}$. Since $\Phi : \mathcal{V} \to \mathcal{H}_{\text{macro}}$ is an isometry,
\begin{equation}
    \big\lVert [A_{0,W,Z}^{( R)}(t)] - [A_{0,W,Z}^{( R')}(t)] \big\rVert_{\mathcal{V}} = \big\lVert \Phi([A_{0,W,Z}^{( R)}(t)]) - \Phi([A_{0,W,Z}^{( R')}(t)]) \big\rVert_{\mathcal{H}_{\mathrm{macro}}} \xrightarrow[R, R' \to \infty]{} 0
\end{equation}
proving $(1)$. Claim $(2)$ then follows immediately from the continuity of the extension $\overline{\Phi} : \overline{\mathcal{V}} \to \mathcal{H}_{\text{macro}}$.
\end{proof}

\subsection{Unitary macroscopic time evolution}

\begin{defn}[Time Evolution on $\mathcal{H}$]
For each $t \in \mathbb{R}$, $[:A_{0,W,Z}:_\omega] \in \mathcal{B}_{\mathcal{V}}$ we define the linear map ${U}(t) : \mathcal{V} \to \overline{\mathcal{V}}$ on the basis $\mathcal{B}_{\mathcal{V}}$ by
\begin{equation}
    {U}(t)[:A_{0,W,Z}:_ω] := \lim_{R \to \infty} [A_{0,W,Z}^{( R)} (t)] \in \overline{\mathcal{V}}
\end{equation}
where $A_{0,W,Z}^{(R)}(t) \in \mathfrak{U}_{\mathrm{loc}}^{U(1)}$ is the spatial truncation of $\tau_t(:A_{0,W,Z}:_\omega)$ from Definition~\ref{def:truncation}, and extend ${U}(t)$ uniquely to all of $\mathcal{V}$ by linearity.
\end{defn}

\begin{theorem}[Unitary Extension]
\label{thm:unitary}
For every $t \in \mathbb{R}$, ${U}(t) : \mathcal{V} \to \overline{\mathcal{V}}$ is an isometry. Its unique continuous extension $\tilde{U}(t) : \overline{\mathcal{V}} \to \overline{\mathcal{V}}$ forms a strongly continuous one-parameter unitary group on $\mathcal{H}=\overline{\mathcal{V}}$. 

Under the isomorphism $\overline{\Phi} : \mathcal{H}\xrightarrow{\sim} \mathcal{H}_{\mathrm{macro}}$, the operator $U_{\Phi}(t) := \overline{\Phi} \tilde{U}(t) \overline{\Phi}^{-1}$ acts on each sector $\mathcal{H}_P$ by multiplication:
\begin{equation} \label{eq:explicit_time_evol}
    (U_{\Phi}(t) \Psi_P)(k, q) = e^{i t \Delta\epsilon_P(k, q)} \Psi_P(k, q), \qquad \Delta\epsilon_P(k, q) := \sum_{m=1}^P \big( \epsilon(q_m) - \epsilon(k_m) \big)
\end{equation}

\end{theorem}
\begin{proof}
{Let $[A] = \sum_{P=1}^{P_{\max}} \sum_{\substack{A_{0,W,Z} \in \mathcal{M}_0 \\ |W|=|Z|=P}} \lambda_{W,Z}^{(P)} [:A_{0,W,Z}:_\omega] \in \mathcal{V}$ be an arbitrary finite linear combination in the basis $\mathcal{B}_{\mathcal{V}}$. Because the phase factor $e^{i t \Delta\epsilon_P(k, q)}$ in Theorem~\ref{thm:basis_phase} depends only on $P$ and $(k, q)$ (and not on the index sets $W, Z$), linearity of $U(t)$ and $\overline{\Phi}$ yields:
\begin{equation}
    \overline{\Phi}_P\big(U(t)[A]\big)(k, q) = \sum_{\substack{A_{0,W,Z} \in \mathcal{M}_0 \\ |W|=|Z|=P}} \lambda_{W,Z}^{(P)} e^{i t \Delta\epsilon_P(k, q)} \Phi_P\big([:A_{0,W,Z}:_\omega]\big)(k, q) = e^{i t \Delta\epsilon_P(k, q)} \Phi_P([A])(k, q)
\end{equation}}
Since $\epsilon$ is real-valued, $|e^{i t \Delta\epsilon_P(k, q)}| = 1$ everywhere on $\Sigma_P$. Consequently, for any $[A], [B] \in \mathcal{V}$,
\begin{equation}
    \big\langle U(t)[A], U(t)[B] \big\rangle_{\overline{\mathcal{V}}} = \sum_{P=1}^\infty \int_{\Sigma_P} \overline{e^{i t \Delta\epsilon_P}} e^{i t \Delta\epsilon_P} \overline{\Phi_P([A])} \Phi_P([B]) \, d\mu_P = \langle [A], [B] \rangle_{\mathcal{H}}
\end{equation}
Thus $U(t)$ is an isometry on the dense subspace $\mathcal{V} \subset \overline{\mathcal{V}}$, and extends uniquely via the B.L.T. theorem to a continuous isometry $\tilde{U}(t) : \overline{\mathcal{V}} \to \overline{\mathcal{V}}$ satisfying \eqref{eq:explicit_time_evol}. Clearly $\tilde{U}(t)$ satisfies $\tilde{U}(0) = \mathbb{I}$, $\tilde{U}(t)\tilde{U}(s) = \tilde{U}(t+s)$, and $\tilde{U}(t)^{-1} = \tilde{U}(-t)$, making $\tilde{U}(t)$ unitary. Strong continuity follows from the Dominated Convergence Theorem (applied to $\lVert (U_\Phi(t) - \mathbb{I})\Psi \rVert_{\mathcal{H}_{\mathrm{macro}}}^2 = \sum_{P=1}^\infty \int_{\Sigma_P} |e^{i t \Delta\epsilon_P} - 1|^2 |\Psi_P|^2\, d\mu_P$ for $\Psi = (\Psi_P)_{P=1}^\infty \in \mathcal{H}_{\mathrm{macro}}$), since $|e^{i t \Delta\epsilon_P} - 1|^2 |\Psi_P|^2 \le 4|\Psi_P|^2$ with $\sum_{P=1}^\infty \int_{\Sigma_P} 4|\Psi_P|^2\, d\mu_P = 4\lVert \Psi \rVert_{\mathcal{H}_{\mathrm{macro}}}^2 < \infty$ and vanishes pointwise as $t \to 0$.
\end{proof}

\begin{prop}[Compatibility with Dynamical Correlation Sums]\label{prop:compat_dyn}
For any strictly local operators $A, B \in \mathfrak{U}_{\mathrm{loc}}^{U(1)}$ and any $t \in \mathbb{R}$, the macroscopic dynamical correlation sum (evaluated in the $C^*$-algebra $\mathfrak{U}$) satisfies:
\begin{align}
    \sum_{x \in \mathbb{Z}} \Big( \omega\big( \tau_x(A^*) \tau_t(B) \big) - \omega(A^*) \omega(\tau_t(B)) \Big) &= \big\langle \Phi([A]), U_\Phi(t)\Phi([B]) \big\rangle_{\mathcal{H}_{\mathrm{macro}}} \\
    \sum_{x \in \mathbb{Z}} \Big( \omega\big( \tau_x(\tau_t(A)^*) B \big) - \omega(\tau_t(A)^*) \omega(B) \Big) &= \big\langle U_\Phi(t)\Phi([A]), \Phi([B]) \big\rangle_{\mathcal{H}_{\mathrm{macro}}}
\end{align}
\end{prop}
\begin{proof}
By sesquilinearity, it suffices to prove the identities for bare canonically ordered monomials $A, B \in \mathfrak{U}_{\mathrm{loc}}^{U(1)}$ (the case $A = \mathbf{1}$ or $B = \mathbf{1}$ is trivial since connected correlations with $\mathbf{1}$ vanish and $[\mathbf{1}] = 0$). Using the momentum-space extension $\widetilde{\Phi}_P$, phase $\Delta_P$, and $P$-bridge functional $\mathcal{G}_{P,t}^{(A,B)}$ defined in Subsection~\ref{sec:hydro_proj} prior to Lemma~\ref{lem:P_bridge_ray}---whose proof is self-contained and relies only on Wick's theorem, Generalized Laplace expansion, Andreief's identity, and Fourier inversion---evaluating Lemma~\ref{lem:P_bridge_ray} at $\eta = 0$ gives absolute convergence of the spatial sum and
\begin{align}
    \sum_{x \in \mathbb{Z}} \langle \tau_x(\tau_t(A)^*), B \rangle_c &= \sum_{P=1}^{\min(M,N)} \mathcal{G}_{P, t}^{(A, B)}(0) \nonumber \\
    &= \sum_{P=1}^{\min(M,N)} \int_{\Sigma_P} \overline{e^{it\Delta\epsilon_P(p,q)} \Phi_P([A])(p,q)}\, \Phi_P([B])(p,q)\, d\mu_P(p,q),
\end{align}
where we used $\Delta_P(p, q', 0) = -\Delta\epsilon_P(p, q)$ and $\widetilde{\Phi}_P(\cdot)|_{\Sigma_P} = \Phi_P([\cdot])$. By Theorem~\ref{thm:unitary}, the right-hand side equals $\langle U_\Phi(t)\Phi([A]), \Phi([B]) \rangle_{\mathcal{H}_{\mathrm{macro}}}$, proving the second identity. The first identity follows from the second via $\tau_t$-invariance of $\omega$, $\tau_x \circ \tau_t = \tau_t \circ \tau_x$, and unitarity $U_\Phi(t)^* = U_\Phi(-t)$.
\end{proof}

\section{Space of extensive conserved charges}\label{sectCons}

Having established an unambiguous way to define time evolution as a unitary operator $U(t)$ on the Hilbert space of extensive observables $\mathcal{H}$, we obtain a natural, intrinsic definition of extensive conserved charges as the $U(t)$-invariant subspace $\mathcal{Q} \subset \mathcal{H}$ \cite{doyon_thermalization_2017, doyon_hydrodynamic_2022, ampelogiannis_long-time_2023}. In integrable lattice systems, macroscopic dynamics and relaxation to Generalized Gibbs Ensembles (GGEs) are governed by an infinite hierarchy of conservation laws extending beyond strictly local densities to quasilocal and pseudolocal charges \cite{rigol_2007_relaxation, Fagotti_2013, Ilievski_2016_quasilocal, essler_quench_2016, doyon_thermalization_2017}; because $\mathcal{H}$ is complete, $\mathcal{Q}$ automatically encompasses all such pseudolocal charges obtained as limits of local densities in the fluctuation norm. Determining $\mathcal{Q}$ and proving completeness of a given family of charges is generally a formidable problem in interacting models. Here, the explicit momentum-space form of $U_\Phi(t)$ allows us to classify $\mathcal{Q}$ completely: we show that all higher particle-hole sectors ($P \ge 2$) carry purely absolutely continuous spectrum and contain no non-zero conserved vectors, so that $\overline{\Phi}(\mathcal{Q})$ coincides with the single-particle-hole sector $\mathcal{H}_1$, is densely spanned by strictly local quadratic densities, and rigorously realizes all formal free-fermion GGE charges with $L^2$ mode weights.

\begin{defn}[Space of Extensive Conserved Charges]\label{def:H_inv}
Let $U(t)$ be the unitary time evolution of the space of extensive observables $\mathcal{H}$ and 
$U_Φ(t)=\bar {Φ} U(t) \bar {Φ}^{-1} $ the  time evolution on 
$\mathcal{H}_{\rm macro}$, under the isomorphism $\bar {Φ}$.
The space of extensive conserved charges is defined as 
\begin{equation}
    \mathcal{Q} = \{ \Psi \in \mathcal{H} \mid U(t)\Psi = \Psi \; \forall t \in \mathbb{R} \}
\end{equation}
Equivalently, its momentum-space image in $\mathcal{H}_{\rm macro}$ is 
\begin{equation}
    \overline{\Phi}(\mathcal{Q} ) = \{ Ψ \in \mathcal{H}_{\rm macro} \mid U_{\Phi}(t)\Psi = \Psi \; \forall t \in \mathbb{R} \}
\end{equation}
\end{defn}

Since $U(t)$ is a strongly continuous unitary group, both $ \mathcal{Q}$ and $\overline{\Phi} (\mathcal{Q} )$ are closed  subspaces. Moreover, because $U_Φ(t)$ leaves each sector $\mathcal{H}_P$ invariant, as calculated in \eqref{eq:explicit_time_evol}, $\overline{\Phi} (\mathcal{Q} )$ decomposes orthogonally as
\begin{equation}\label{eq:sector_decomp}
 \overline{\Phi} (\mathcal{Q} ) = \bigoplus_{P=1}^\infty \big( \overline{\Phi} (\mathcal{Q} ) \cap \mathcal{H}_P\big).
\end{equation}
The goal of this section is to explicitly characterise $\overline{\Phi} (\mathcal{Q} )$. 

\begin{rema}[Notation for the extended time evolution]
In what follows, for lightness of notation, we drop the tilde and simply write $U(t)$ for the extended unitary group $\tilde{U}(t)$ on $\mathcal{H} = \overline{\mathcal{V}}$, and $U_\Phi(t) := \overline{\Phi}\, U(t)\, \overline{\Phi}^{-1}$ for the induced unitary group on $\mathcal{H}_{\mathrm{macro}}$.
\end{rema}

\subsection{Classification of the conserved charges}

We first characterize the invariant subspace within each fixed particle-hole sector $\mathcal{H}_P$ in terms of the zero-energy surface
\begin{equation}
Z_P := \big\{ (k, q) \in \Sigma_P \;\big|\; \Delta\epsilon_P(k, q) = 0 \big\}.
\end{equation}

\begin{lemma}\label{lem:sector_kernel}
For every $P \in \mathbb{N}$ and $\Psi_P \in \mathcal{H}_P$, we have $\Psi_P \in \overline{\Phi} (\mathcal{Q} ) \cap \mathcal{H}_P$ if and only if $\Psi_P(k, q) = 0$ for $\mu_P$-almost every $(k, q) \in \Sigma_P \setminus Z_P$.
\end{lemma}

\begin{proof}
Since $\Delta\epsilon_P : \Sigma_P \to \mathbb{R}$ is continuous on the compact space $\Sigma_P$, it is bounded: $|\Delta\epsilon_P(k, q)| \le 4P|J|$. Consequently, the self-adjoint generator $\mathbb{H}$ of $U_\Phi(t) = e^{it\mathbb{H}}$ restricts on $\mathcal{H}_P$ to the bounded self-adjoint multiplication operator $(\mathbb{H}_P \Psi_P)(k, q) = \Delta\epsilon_P(k, q)\Psi_P(k, q)$ defined on all of $\mathcal{H}_P$. By Stone's theorem, $U_\Phi(t)\Psi_P = \Psi_P$ for all $t \in \mathbb{R}$ if and only if $\mathbb{H}_P \Psi_P = 0$ in $\mathcal{H}_P$, i.e.,
\begin{equation}
\lVert \mathbb{H}_P \Psi_P \rVert_{\mathcal{H}_P}^2 = \int_{\Sigma_P} |\Delta\epsilon_P(k, q)|^2 |\Psi_P(k, q)|^2\, d\mu_P(k, q) = 0.
\end{equation}
Since $|\Delta\epsilon_P(k, q)|^2 > 0$ everywhere on $\Sigma_P \setminus Z_P$, this holds if and only if $\Psi_P = 0$ $\mu_P$-almost everywhere on $\Sigma_P \setminus Z_P$.
\end{proof}

\begin{lemma}\label{lem:level_sets}
Let $P \ge 2$ and $\epsilon(k) = 2J\cos k$ ($J \neq 0$). For every $E \in \mathbb{R}$, the level set
\begin{equation}
Z_P(E) := \big\{ (k, q) \in \Sigma_P \;\big|\; \Delta\epsilon_P(k, q) = E \big\}
\end{equation}
satisfies $\sigma_P(Z_P(E)) = 0$ (where $\sigma_P$ is the $(2P-1)$-dimensional Lebesgue measure on $\Sigma_P \cong \mathbb{T}^{2P-1}$) and hence $\mu_P(Z_P(E)) = 0$. More generally, for every Borel set $B \subset \mathbb{R}$ of one-dimensional Lebesgue measure $|B| = 0$, we have $\mu_P(\Delta\epsilon_P^{-1}(B)) = 0$.
\end{lemma}

\begin{proof}
In the global coordinates $(k_1,\dots,k_P, q_1,\dots,q_{P-1}) \in \mathbb{T}^{2P-1}$ on $\Sigma_P$ with $q_P \equiv \sum_{m=1}^P k_m - \sum_{m=1}^{P-1} q_m \pmod{2\pi}$, define
\begin{equation}
\theta := \sum_{m=2}^P k_m - \sum_{m=1}^{P-1} q_m \pmod{2\pi}.
\end{equation}
Then $\Delta\epsilon_P$ reads
\begin{equation}
F_P(k_1, \dots, k_P, q_1, \dots, q_{P-1}) = 2J\big(\cos(k_1 + \theta) - \cos k_1\big) + C,
\end{equation}
where $C := \sum_{m=1}^{P-1} 2J\cos q_m - \sum_{m=2}^P 2J\cos k_m$ is independent of $k_1$. Setting $A(\theta) := 2J(\cos\theta - 1)$ and $B(\theta) := -2J\sin\theta$, we have
\begin{equation}
F_P(k_1, \dots) = A(\theta)\cos k_1 + B(\theta)\sin k_1 + C.
\end{equation}
Since $P \ge 2$, the coordinate $q_1$ appears linearly in $\theta$, so the exceptional set
\begin{equation}
\Gamma := \big\{ (k_2,\dots,k_P, q_1,\dots,q_{P-1}) \in \mathbb{T}^{2P-2} \;\big|\; \theta \equiv 0 \pmod{2\pi} \big\}
\end{equation}
is the graph $q_1 \equiv \sum_{m=2}^P k_m - \sum_{m=2}^{P-1} q_m \pmod{2\pi}$ over $\mathbb{T}^{2P-3}$, and thus has $(2P-2)$-dimensional Lebesgue measure zero by Tonelli's theorem.

Fix any point $(k_2,\dots,k_P, q_1,\dots,q_{P-1}) \in \mathbb{T}^{2P-2} \setminus \Gamma$, so that $\theta \not\equiv 0 \pmod{2\pi}$. Then $R(\theta) := \sqrt{A(\theta)^2 + B(\theta)^2} = 4|J|\,|\sin(\theta/2)| > 0$. Writing $A(\theta)\cos k_1 + B(\theta)\sin k_1 = R(\theta)\cos(k_1 - \phi(\theta))$ for a phase $\phi(\theta) \in \mathbb{T}$, the slice map $g(k_1) := R(\theta)\cos(k_1 - \phi(\theta)) + C$ has only two critical points $k_1 = \phi(\theta)$ and $k_1 = \phi(\theta) + \pi$ in $\mathbb{T}$, and restricts on each of the two complementary open intervals $I_1, I_2 \subset \mathbb{T}$ to a $C^\infty$ diffeomorphism onto $(-R(\theta)+C, R(\theta)+C)$. Consequently, for every Borel set $B \subset \mathbb{R}$ with $|B| = 0$, the preimage $g^{-1}(B)$ consists of at most the two critical points together with the images of $B \cap (-R(\theta)+C, R(\theta)+C)$ under $(g|_{I_1})^{-1}$ and $(g|_{I_2})^{-1}$, which have one-dimensional Lebesgue measure zero because smooth diffeomorphisms preserve Lebesgue null sets. Hence
\begin{equation}
\int_{\mathbb{T}} \mathbf{1}_{\Delta\epsilon_P^{-1}(B)}(k_1, \dots)\, dk_1 = 0 \qquad \forall (k_2,\dots,k_P, q_1,\dots,q_{P-1}) \in \mathbb{T}^{2P-2} \setminus \Gamma.
\end{equation}
By Tonelli's theorem,
\begin{equation}
\sigma_P(\Delta\epsilon_P^{-1}(B)) = \int_{\mathbb{T}^{2P-2} \setminus \Gamma} \left(\int_{\mathbb{T}} \mathbf{1}_{\Delta\epsilon_P^{-1}(B)}(k_1,\dots)\, dk_1\right) dk_2\cdots dq_{P-1} = 0.
\end{equation}
Since $d\mu_P \le \frac{(c_\beta^+)^{2P}}{(P!)^2 (2\pi)^{2P-1}}\, d\sigma_P \le d\sigma_P$ by \eqref{eq:weight_bounds}, it follows that $\mu_P(\Delta\epsilon_P^{-1}(B)) = 0$. Taking $B = \{E\}$ yields $\mu_P(Z_P(E)) = 0$.
\end{proof}

\begin{theorem}[Explicit space of extensive charges]\label{thm:H_inv_is_H1}
At finite temperature $0 < \beta < \infty$ with $J \neq 0$, the space of extensive conserved charges coincides exactly with the $P = 1$ sector:
\begin{equation}
 \overline{\Phi} (\mathcal{Q} ) = \mathcal{H}_1 = L^2\!\left(\mathbb{T},\, f(k)\tilde{f}(k)\frac{dk}{2\pi}\right), \qquad \mathcal{Q} = \overline{\Phi}^{-1}(\mathcal{H}_1).
\end{equation}
\end{theorem}

\begin{proof}
For $P = 1$, every $(k_1, q_1) \in \Sigma_1$ satisfies $k_1 \equiv q_1 \pmod{2\pi}$, so $\Delta\epsilon_1(k_1, q_1) = \epsilon(q_1) - \epsilon(k_1) \equiv 0$. By \eqref{eq:explicit_time_evol}, $U_\Phi(t)|_{\mathcal{H}_1} = \mathbb{I}_{\mathcal{H}_1}$ for all $t \in \mathbb{R}$, whence $\mathcal{H}_1 \subset \overline{\Phi} (\mathcal{Q} )$.

Conversely, for any $P \ge 2$ and $\Psi_P \in \overline{\Phi} (\mathcal{Q} ) \cap \mathcal{H}_P$, Lemma~\ref{lem:sector_kernel} implies $\Psi_P = 0$ $\mu_P$-almost everywhere on $\Sigma_P \setminus Z_P(0)$, while Lemma~\ref{lem:level_sets} (with $E = 0$) gives $\mu_P(Z_P(0)) = 0$. Therefore $\Psi_P = 0$ $\mu_P$-almost everywhere on $\Sigma_P$, so $\overline{\Phi} (\mathcal{Q} ) \cap \mathcal{H}_P = \{0\}$ for all $P \ge 2$. By \eqref{eq:sector_decomp}, $\overline{\Phi} (\mathcal{Q} ) = \mathcal{H}_1$, and unitarity of $\overline{\Phi}$ yields $\mathcal{Q} = \overline{\Phi}^{-1}(\mathcal{H}_1)$.
\end{proof}

\begin{corollary}[Absolutely Continuous Spectrum and Weak Decay for $P \ge 2$]\label{cor:weak_decay}
Consider the unitary time evolution $U_Φ(t)$ and its generator $\mathbb{H}$, so that  $U_Φ(t)=e^{it \mathbb{H}}$. For every $P \ge 2$, the restriction $\mathbb{H}_P = \mathbb{H}|_{\mathcal{H}_P}$ has purely absolutely continuous spectrum, and 
\begin{equation}
    U_Φ(t)\Psi_P \rightharpoonup 0
\end{equation}weakly in $\mathcal{H}_P$ as $|t| \to \infty$ for all $\Psi_P \in \mathcal{H}_P$. Consequently, $\mathbb{H}$ has purely absolutely continuous spectrum on $\bigoplus_{P=2}^\infty \mathcal{H}_P = \overline{\Phi}(\mathcal{H} \ominus \mathcal{Q})$, and $U(t)\xi \rightharpoonup 0$ weakly in $\mathcal{H}$ as $|t| \to \infty$ for all $\xi \in \mathcal{H} \ominus \mathcal{Q}$.
\end{corollary}

\begin{proof}
Let $P \ge 2$ and $\Psi_P, \Omega_P \in \mathcal{H}_P$. On $\mathcal{H}_P$ the time evolution-generator $\mathbb{H}_P$ acts simply as multiplication by the function $\Delta\epsilon_P : \Sigma_P \to \mathbb{R}$. Therefore, the complex spectral measure $\nu_{\Omega_P, \Psi_P}$ of the operator $\mathbb{H}_P$ on $\mathbb{R}$ is given for Borel sets $B \subset \mathbb{R}$ by
\begin{equation}
\nu_{\Omega_P, \Psi_P}(B) = \int_{\Delta\epsilon_P^{-1}(B)} \overline{\Omega_P(k, q)}\, \Psi_P(k, q)\, d\mu_P(k, q).
\end{equation}
By Lemma~\ref{lem:level_sets}, $|B| = 0$ implies $\mu_P(\Delta\epsilon_P^{-1}(B)) = 0$ and hence $\nu_{\Omega_P, \Psi_P}(B) = 0$. Thus $\nu_{\Omega_P, \Psi_P} \ll dx$ is absolutely continuous with respect to Lebesgue measure on $\mathbb{R}$, i.e.\ for every Borel set $B \subset \R$, $\int_B dx=0 \implies \nu_{\Omega_P, \Psi_P}(B)=0$. Thus, its Radon--Nikodym derivative $h_P := d\nu_{\Omega_P, \Psi_P}/dx$ lies in $L^1(\mathbb{R}, dx)$. By the Riemann--Lebesgue lemma,
\begin{equation}
\langle \Omega_P, U_Φ(t)\Psi_P \rangle_{\mathcal{H}_P} =   \int_{\mathbb{R}} e^{iEt}\, d\nu_{\Omega_P, \Psi_P}(E)=\int_{\mathbb{R}} e^{itE}\, h_P(E)\, dE \xrightarrow{|t|\to\infty} 0.
\end{equation}
For general $\Psi = (\Psi_P)_{P \ge 2},\, \Omega = (\Omega_P)_{P \ge 2} \in \bigoplus_{P=2}^\infty \mathcal{H}_P$, Cauchy--Schwarz gives $\sum_{P=2}^\infty \lVert \Omega_P \rVert_{\mathcal{H}_P} \lVert \Psi_P \rVert_{\mathcal{H}_P} \le \lVert \Omega \rVert \lVert \Psi \rVert < \infty$. Hence the spectral measure $\nu_{\Omega, \Psi} = \sum_{P=2}^\infty \nu_{\Omega_P, \Psi_P}$ of $\mathbb{H}|_{\bigoplus_{P \ge 2}\mathcal{H}_P}$ converges in total variation and vanishes whenever $|B| = 0$, while $|\langle \Omega_P, U_\Phi(t)\Psi_P \rangle_{\mathcal{H}_P}| \le \lVert \Omega_P \rVert_{\mathcal{H}_P} \lVert \Psi_P \rVert_{\mathcal{H}_P}$ yields $\langle \Omega, U_\Phi(t)\Psi \rangle_{\mathcal{H}_{\mathrm{macro}}} = \sum_{P=2}^\infty \langle \Omega_P, U_\Phi(t)\Psi_P \rangle_{\mathcal{H}_P} \to 0$ as $|t| \to \infty$ by dominated convergence. Applying $\overline{\Phi}^{-1}$ (and noting that $U(t)$ leaves $\mathcal{H} \ominus \mathcal{Q}$ invariant) gives $U(t)\xi \rightharpoonup 0$ weakly in $\mathcal{H}$ for all $\xi \in \mathcal{H} \ominus \mathcal{Q}$.
\end{proof}

{
\begin{rema}[Absence of higher-order conserved charges and dispersive decay]
On finite volumes (or in Fock space), arbitrary products of mode occupation numbers $c_{k_1}^* c_{k_1} \cdots c_{k_P}^* c_{k_P}$ commute with the free-fermion Hamiltonian, so one might naively expect higher ($P \ge 2$) sectors of $\mathcal{H}$ to also contain conserved charges. Theorem~\ref{thm:H_inv_is_H1} shows why they do not: in the macroscopic fluctuation Hilbert space $\mathcal{H}$ at finite temperature, spatial translation invariance restricts $P$-particle-hole fluctuations to the momentum-conserving torus $\Sigma_P$, on which the zero-energy locus $Z_P(0) = \{\Delta\epsilon_P = 0\}$ has measure zero for every $P \ge 2$. Higher products of mode occupations fail to be extensive (their connected spatial sums do not produce independent normal-scale conserved fluctuations beyond the quadratic $P = 1$ sector). Moreover, Corollary~\ref{cor:weak_decay} establishes that on $\mathcal{H} \ominus \mathcal{Q} = \bigoplus_{P \ge 2} \mathcal{H}_P$, the macroscopic generator $\mathbb{H}$ has purely absolutely continuous spectrum: there are neither higher-order conserved charges nor oscillatory (non-zero eigenvalue) extensive modes, and every multi-particle-hole fluctuation disperses and decays weakly to zero as $|t| \to \infty$.
\end{rema}
}
\subsection{Completeness of the conserved charges}

We now show that the strictly local quadratic densities $\{a_r^* a_0 \mid r \in \mathbb{Z}\}$ generate a complete set in $\mathcal{Q}$ both in the Hilbert-space sense and in the dynamical (mean-ergodic) sense. That is, there are no non-trivial pseudolocal charges.

\begin{prop}[Totality and Orthonormal Basis of $\mathcal{Q}$]\label{prop:completeness_basis}
For every $r \in \mathbb{Z}$, the quadratic local operator $a_r^* a_0 \in \mathfrak{U}_{\mathrm{loc}}^{U(1)}$ satisfies $[a_r^* a_0] \in \mathcal{Q}$ and
\begin{equation}
\Phi_P([a_r^* a_0])(k) = \delta_{P, 1}\, e^{-ikr} \qquad (k \in \mathbb{T}).
\end{equation}
Furthermore:
\begin{enumerate}
\item The set $\{[a_r^* a_0] \mid r \in \mathbb{Z}\}$ is total in $\mathcal{Q}$, i.e., $\overline{\operatorname{span}\{[a_r^* a_0] \mid r \in \mathbb{Z}\}} = \mathcal{Q}$.
\item Defining the Hermitian local charges $Q_0^+ := a_0^* a_0$, $Q_r^+ := \frac{1}{2}(a_r^* a_0 + a_0^* a_r)$ ($r \ge 1$), and $Q_r^- := \frac{1}{2i}(a_r^* a_0 - a_0^* a_r)$ ($r \ge 1$), the family $\{[Q_0^+]\} \cup \{[Q_r^+], [Q_r^-] \mid r \ge 1\}$ is total in $\mathcal{Q}$.
\item The family $\{\xi_n\}_{n \in \mathbb{Z}} \subset \mathcal{Q}$ defined by $\xi_n := \overline{\Phi}^{-1}(\psi_n)$, where
\begin{equation}
\psi_n(k) := \big(f(k)\tilde{f}(k)\big)^{-1/2} e^{-ink} \in \mathcal{H}_1,
\end{equation}
forms an  orthonormal basis of $\mathcal{Q}$.
\end{enumerate}
\end{prop}

\begin{proof}
Since $a_r^* a_0 = \ :a_r^* a_0:_\omega + G(-r)\mathbf{1}$ and $\mathbf{1} \in \mathcal{N}$, translation invariance in the quotient ($\tau_r(:a_0^* a_{-r}:_\omega) = \, :a_r^* a_0:_\omega$) gives $[a_r^* a_0] = [:a_r^* a_0:_\omega] = [:a_0^* a_{-r}:_\omega] \in \mathcal{B}_{\mathcal{V}}$. By Definition~\ref{def:Phi_map} with anchored coordinates $\tilde{w}_1 = 0$, $\tilde{z}_1 = -r$, and $q_1 = k_1 =: k$ on $\Sigma_1$,
\begin{equation}
\Phi_P([a_r^* a_0])(k) = \delta_{P, 1}\, e^{-ik\cdot 0} e^{ik(-r)} = \delta_{P, 1}\, e^{-ikr}.
\end{equation}
By Theorem~\ref{thm:H_inv_is_H1}, $[a_r^* a_0] \in \mathcal{Q}$.

For (1), trigonometric polynomials $\operatorname{span}\{e^{-ikr} \mid r \in \mathbb{Z}\}$ are dense in $C(\mathbb{T})$ with respect to the uniform norm $\lVert\cdot\rVert_\infty$ by the Stone--Weierstrass theorem, and $C(\mathbb{T})$ is dense in $L^2(\mathbb{T}, f\tilde{f}\frac{dk}{2\pi})$ since $f(k)\tilde{f}(k)\frac{dk}{2\pi}$ is a finite Radon measure on $\mathbb{T}$. Because $\lVert \varphi \rVert_{\mathcal{H}_1} \le \frac{1}{2}\lVert \varphi \rVert_\infty$ by \eqref{eq:weight_bounds}, trigonometric polynomials are dense in $\mathcal{H}_1 = \overline{\Phi} (\mathcal{Q} )$. Since $\overline{\Phi}$ is an isometry, $\operatorname{span}\{[a_r^* a_0] \mid r \in \mathbb{Z}\}$ is dense in $\mathcal{Q}$. Claim (2) follows immediately because $[a_0^* a_r] = [\tau_r(a_{-r}^* a_0)] = [a_{-r}^* a_0]$, so $\Phi_1([Q_0^+])(k) = 1$, $\Phi_1([Q_r^+])(k) = \cos(rk)$, and $\Phi_1([Q_r^-])(k) = -\sin(rk)$ span the same space of trigonometric polynomials.

For (3), by \eqref{eq:weight_bounds}, $(f\tilde{f})^{-1/2}$ is bounded and continuous on $\mathbb{T}$ with $(f(k)\tilde{f}(k))^{-1/2} \le c_\beta^{-1/2}$, so $\psi_n \in \mathcal{H}_1$. For $m, n \in \mathbb{Z}$,
\begin{equation}
\langle \psi_m, \psi_n \rangle_{\mathcal{H}_1} = \int_{-\pi}^{\pi} \frac{dk}{2\pi}\, f(k)\tilde{f}(k)\, \big(f(k)\tilde{f}(k)\big)^{-1} e^{i(m-n)k} = \int_{-\pi}^{\pi} \frac{dk}{2\pi}\, e^{i(m-n)k} = \delta_{mn}.
\end{equation}
If $\varphi \in \mathcal{H}_1$ satisfies $\langle \psi_n, \varphi \rangle_{\mathcal{H}_1} = 0$ for all $n \in \mathbb{Z}$, then $(f\tilde{f})^{1/2}\varphi \in L^2(\mathbb{T}, \frac{dk}{2\pi})$ has all Fourier coefficients equal to zero, forcing $(f\tilde{f})^{1/2}\varphi = 0$ almost everywhere and hence $\varphi = 0$ in $\mathcal{H}_1$ since $f\tilde{f} > 0$. Thus $\{\psi_n\}_{n\in\mathbb{Z}}$ is an orthonormal basis of $\mathcal{H}_1$, and by unitarity of $\overline{\Phi}$, $\{\xi_n\}_{n\in\mathbb{Z}}$ is an orthonormal basis of $\mathcal{Q}$.
\end{proof}

\subsection{Connection with Generalized Gibbs Ensemble (GGE) charges}

The steady states of integrable systems are described using a Generalized Gibbs Ensemble, which incorporates all extensive conserved charges of the system. For the free-fermion chain the GGE is formulated in terms of extensive conserved charges indexed by a ``charge density'' $g : \mathbb{T} \to \mathbb{C}$, formally written as momentum-space bilinears
\begin{equation}\label{eq:formal_GGE}
Q(g) = \int_{-\pi}^{\pi} \frac{dk}{2\pi}\, g(k)\, c_k^* c_k = \frac{1}{2\pi} \sum_{r, y \in \mathbb{Z}} \tilde{g}(r)\, a_{y+r}^* a_y, \qquad \tilde{g}(r) := \int_{-\pi}^{\pi} \frac{dk}{2\pi}\, g(k)\, e^{ikr}.
\end{equation}
For example, $g(k)=2\pi$ gives the particle number, $g(k)=2\pi\epsilon(k)$ the energy, $g(k)=2\pi\sin(k)$ the momentum, etc.

However, formal infinite sums such as $Q(g)$ do not belong to the $C^*$-algebra $\mathfrak{U}$. Moreover, even the single-site formal density $q_0 = \frac{1}{2\pi} \sum_{r\in\mathbb{Z}} \tilde{g}(r)\, a_r^* a_0$ does not lie in $\mathfrak{U}_{\mathrm{loc}}^{U(1)}$ unless $g$ is a trigonometric polynomial, so $[q_0]$ and $\Phi([q_0])$ are not directly defined. In this section we show how these formal GGE charges fit in our construction; in particular  the Hilbert space $\mathcal{Q} \cong \mathcal{H}_1$ provides the rigorous realization of all such charges via local approximations.

\begin{prop}[Rigorous Realization of GGE Charges]\label{prop:GGE_realization}
Let $g \in L^2(\mathbb{T}, f\tilde{f}\frac{dk}{2\pi}) = \mathcal{H}_1$. By \eqref{eq:weight_bounds}, $g \in L^2(\mathbb{T}, \frac{dk}{2\pi})$, so its Fourier coefficients $\tilde{g}(r) = \int_{-\pi}^{\pi} \frac{dk}{2\pi} g(k) e^{ikr}$ belong to $\ell^2(\mathbb{Z})$. For each $R \in \mathbb{N}$, define the strictly local truncated density
\begin{equation}
q_0^{(R)} := \frac{1}{2\pi} \sum_{r=-R}^{R} \tilde{g}(r)\, a_r^* a_0 \in \mathfrak{U}_{\mathrm{loc}}^{U(1)}.
\end{equation}
Then:
\begin{enumerate}
\item The sequence $([q_0^{(R)}])_{R \ge 1}$ is Cauchy in $(\mathcal{V}, \langle \cdot, \cdot \rangle)$ and converges in $\overline{\mathcal{V}}$ to a unique element $Q(g) \in \mathcal{Q}$ satisfying
\begin{equation}
\overline{\Phi}(Q(g)) = \frac{1}{2\pi} g \in \mathcal{H}_1.
\end{equation}
\item The mapping $g \mapsto Q(g)$ is a linear bijection (and, up to the constant factor $(2\pi)^{-1}$, a unitary isomorphism) from $L^2(\mathbb{T}, f\tilde{f}\frac{dk}{2\pi})$ onto $\mathcal{Q}$:
\begin{equation}
\langle Q(g_1), Q(g_2) \rangle = \frac{1}{(2\pi)^2} \int_{-\pi}^{\pi} \frac{dk}{2\pi}\, f(k)\tilde{f}(k)\, \overline{g_1(k)}\, g_2(k).
\end{equation}
\item For every $B \in \mathfrak{U}_{\mathrm{loc}}^{U(1)}$, writing $F_L(A) := L^{-1/2}\sum_{x=1}^L (\tau_x(A) - \omega_\beta(A))$ for the normal-fluctuation operator,
\begin{equation}
\lim_{R\to\infty} \lim_{L\to\infty} \omega_\beta\big(F_L(q_0^{(R)})^* F_L(B)\big) = \langle Q(g), [B] \rangle = \frac{1}{2\pi} \int_{-\pi}^{\pi} \frac{dk}{2\pi}\, f(k)\tilde{f}(k)\, \overline{g(k)}\, \Phi_1([B])(k).
\end{equation}
\end{enumerate}
\end{prop}

\begin{proof}
Since $f\tilde{f} \ge c_\beta > 0$ by \eqref{eq:weight_bounds}, we have $\lVert g \rVert_{L^2(\mathbb{T}, dk/2\pi)}^2 \le c_\beta^{-1} \lVert g \rVert_{\mathcal{H}_1}^2 < \infty$, so $(\tilde{g}(r))_{r\in\mathbb{Z}} \in \ell^2(\mathbb{Z})$ by Plancherel's theorem and the partial sums $S_R(g)(k) := \sum_{r=-R}^{R} \tilde{g}(r) e^{-ikr}$ converge to $g$ in $L^2(\mathbb{T}, \frac{dk}{2\pi})$ as $R \to \infty$. By Proposition~\ref{prop:completeness_basis} and linearity of $\Phi$,
\begin{equation}
\Phi_P([q_0^{(R)}])(k) = \delta_{P, 1}\, \frac{1}{2\pi} S_R(g)(k).
\end{equation}
For $M > R \ge 1$, the isometry of $\Phi$ and \eqref{eq:weight_bounds} yield
\begin{equation}
\lVert [q_0^{(M)}] - [q_0^{(R)}] \rVert_{\mathcal{V}}^2 = \frac{1}{(2\pi)^2} \int_{-\pi}^{\pi} \frac{dk}{2\pi}\, f(k)\tilde{f}(k)\, |S_M(g)(k) - S_R(g)(k)|^2 \le \frac{1}{16\pi^2} \sum_{R < |r| \le M} |\tilde{g}(r)|^2 \xrightarrow{R,M\to\infty} 0.
\end{equation}
Thus $([q_0^{(R)}])_{R\ge 1}$ is Cauchy in $\mathcal{V}$ and converges to a limit $Q(g) \in \overline{\mathcal{V}}$. By continuity of $\overline{\Phi}$, $\overline{\Phi}(Q(g)) = \lim_{R\to\infty} \Phi([q_0^{(R)}]) = \frac{1}{2\pi} g \in \mathcal{H}_1$, so $Q(g) \in \mathcal{Q}$ by Theorem~\ref{thm:H_inv_is_H1}. This proves (1), and (2) follows directly from the unitarity of $\overline{\Phi} : \mathcal{Q} \to \mathcal{H}_1$.

For (3), for each fixed $R \in \mathbb{N}$, the identity $\lim_{L\to\infty} \omega_\beta(F_L(A)^* F_L(B)) = \langle A, B \rangle$ holds for all $A, B \in \mathfrak{U}_{\mathrm{loc}}^{U(1)}$, so $\lim_{L\to\infty} \omega_\beta(F_L(q_0^{(R)})^* F_L(B)) = \langle [q_0^{(R)}], [B] \rangle$. Letting $R \to \infty$ and using $[q_0^{(R)}] \to Q(g)$ in $\overline{\mathcal{V}}$ together with the unitarity of $\overline{\Phi}$ gives (3).
\end{proof}

{
\begin{rema}[Static susceptibilities]
Physically, the inner products in Proposition~\ref{prop:GGE_realization}(2)--(3) are the static equilibrium susceptibilities of the chain \cite{doyon_lecture_2020, doyon_hydrodynamic_2022}. Specifically, $\langle Q(g), [B] \rangle$ in (3) is the static cross-susceptibility measuring the linear response $-\partial \omega_{\mathrm{GGE}}(B)/\partial \beta_g$ of the local observable $B$ under an infinitesimal GGE perturbation $\beta H \mapsto \beta H + \beta_g Q(g)$ around $\omega_\beta$, while $\langle Q(g_1), Q(g_2) \rangle$ in (2) gives the static charge susceptibility matrix (the $C$-matrix of generalized hydrodynamics), weighted by the fermionic mode occupation variance $f(k)\tilde{f}(k) = f(k)(1 - f(k))$.
\end{rema}
}

\section{Ergodicity and hydrodynamic projection}\label{sectAppli}
Having explicitly identified the unitary dynamics $U(t)$ on $\mathcal{H}$ and the complete space of extensive conserved charges $\mathcal{Q} = \overline{\Phi}^{-1}(\mathcal{H}_1)$, we now turn to the long-time asymptotic behaviour of dynamical correlation functions. Although a general local observable $A \in \mathfrak{U}_{\mathrm{loc}}^{U(1)}$ maps under $\Phi$ to components across multiple particle-hole sectors $\mathcal{H}_P$, Corollary~\ref{cor:weak_decay} shows that all multi-particle-hole components ($P \ge 2$) evolve under a purely absolutely continuous spectrum and decay weakly to zero as $|t| \to \infty$. Consequently, under long-time averaging, only the component in the conserved one-particle-hole sector $\mathcal{Q} \cong \mathcal{H}_1$ survives. This is the mechanism of \emph{hydrodynamic projection} \cite{spohn_large_1991, doyon_hydrodynamic_2022, ampelogiannis_2023_almost, ampelogiannis_long-time_2023}: at macroscopic times, correlations of arbitrary local observables reduce to their orthogonal projections onto the extensive conserved charges, which here evaluate to explicit one-dimensional momentum integrals via the map $\Phi_1$.

\subsection{Mean ergodic theorem and Mazur bound saturation}

We first consider spatially integrated dynamical correlations, corresponding to the zero-wavenumber ($k = 0$) case of the full Euler-scale hydrodynamic projection theorem proved in Subsection~\ref{sec:hydro_proj}. Applying von Neumann's mean ergodic theorem to the strongly continuous unitary group $U(t)$ on $\mathcal{H}$ shows that time-averaged macroscopic correlations project directly onto $\mathcal{Q}$ via $\mathbb{P}_{\mathrm{inv}}$. For autocorrelation functions ($A = B$), projecting onto any subset of conserved charges yields the classical Mazur--Suzuki lower bound \cite{mazur_1969_nonergodicity, suzuki_1971_ergodicity}; because $\mathcal{Q}$ contains \emph{all} extensive conserved charges of the chain and is spanned by the local quadratic densities (Proposition~\ref{prop:completeness_basis}), the Mazur bound is saturated into an exact equality \cite{prosen_2013_families, Ilievski_2016_quasilocal, doyon_drude_2017, doyon_hydrodynamic_2022}. Physically, a strictly positive projection $\lVert \mathbb{P}_{\mathrm{inv}}[A] \rVert^2 > 0$ signifies non-ergodic, persistent correlations: when applied to a local current such as the particle current $j_0$, it yields a strictly positive Drude weight (evaluated explicitly in Corollary~\ref{cor:mazur_drude}), demonstrating ideal ballistic transport at finite temperature.

\begin{theorem}[Mean ergodic theorem and Mazur bound]\label{thm:dynamical_completeness}
Let $\mathbb{P}_{\mathrm{inv}} : \mathcal{H} \to \mathcal{Q}$ be the orthogonal projection onto $\mathcal{Q}$.
\begin{enumerate}
\item For every $\xi \in\mathcal{H}$,
\begin{equation}
\lim_{T \to \infty} \frac{1}{T} \int_0^T U(t)\xi\, dt = \mathbb{P}_{\mathrm{inv}}\xi \qquad \text{in } \overline{\mathcal{V}}\text{-norm}.
\end{equation}
\item For any $A, B \in \mathfrak{U}_{\mathrm{loc}}^{U(1)}$, the time-averaged macroscopic dynamical correlation  satisfies a hydrodynamic projection principle
\begin{equation}
\lim_{T\to\infty} \frac{1}{T} \int_0^T \left(\sum_{x \in \mathbb{Z}} \langle \tau_x(A^*), \tau_t(B) \rangle_c\right) dt = \langle [A], \mathbb{P}_{\mathrm{inv}}[B] \rangle = \int_{-\pi}^{\pi} \frac{dk}{2\pi}\, f(k)\tilde{f}(k)\, \overline{\Phi_1([A])(k)}\, \Phi_1([B])(k).
\end{equation}
\item In particular, for any $A \in \mathfrak{U}_{\mathrm{loc}}^{U(1)}$, the Mazur bound is saturated by the $P=1$ local quadratic charges:
\begin{equation}
\lim_{T\to\infty} \frac{1}{T} \int_0^T \left(\sum_{x \in \mathbb{Z}} \langle \tau_x(A^*), \tau_t(A) \rangle_c\right) dt = \lVert \mathbb{P}_{\mathrm{inv}}[A] \rVert^2 = \sum_{n \in \mathbb{Z}} |\langle \xi_n, [A] \rangle|^2,
\end{equation}
where $\{\xi_n\}_{n\in\mathbb{Z}}$ is the orthonormal basis of $\mathcal{Q}$ from Proposition~\ref{prop:completeness_basis}.
\end{enumerate}
\end{theorem}

\begin{proof}
Claim (1) is von Neumann's mean ergodic theorem applied to the strongly continuous unitary group $U(t)$ on $\overline{\mathcal{V}}$, whose invariant subspace $\bigcap_{t \in \mathbb{R}} \ker(U(t) - \mathbb{I}) = \mathcal{Q}$ is identified with $\overline{\Phi}^{-1}(\mathcal{H}_1)$ by Theorem~\ref{thm:H_inv_is_H1}. Taking the inner product of (1) (with $\xi = [B]$) against $[A]$, using Proposition~\ref{prop:compat_dyn} ($\langle [A], U(t)[B] \rangle = \sum_{x\in\mathbb{Z}} \langle \tau_x(A^*), \tau_t(B) \rangle_c$), and applying the unitarity of $\overline{\Phi}$ together with $\overline{\Phi}(\mathbb{P}_{\mathrm{inv}}[B]) = \Phi_1([B]) \in \mathcal{H}_1$ gives (2). Setting $B = A$ in (2) and expanding $\mathbb{P}_{\mathrm{inv}}[A]$ in the orthonormal basis $\{\xi_n\}_{n\in\mathbb{Z}}$ yields (3).
\end{proof}

\subsection{Euler-scale hydrodynamic projection}\label{sec:hydro_proj}

We now extend the spatially integrated ($k = 0$) analysis of the previous subsection to the full ballistic (Euler) scaling limit, probing space-time correlations along rays $x \sim \zeta t$ via the rescaled Fourier transform at wavenumber $k/t$  \cite{doyon_hydrodynamic_2022, ampelogiannis_2023_almost, ampelogiannis_long-time_2023}. In general lattice models, the Euler-scale hydrodynamic projection principle expresses this limit as a projection onto the space of extensive conserved charges $\mathcal{Q}$. For the free-fermion chain, Theorem~\ref{thm:hydrodynamic_projection} establishes this explicitly: in the momentum-space realization $\mathcal{Q} \cong \mathcal{H}_1$, ballistic propagation acts by multiplication by $e^{ikv(p)}$ with the single-particle group velocity $v(p) = \epsilon'(p)$, while all multi-particle-hole channels ($P \ge 2$) disperse and vanish as $t \to \infty$. In fact, as the proof shows, the spatial sum converges directly as $t \to \infty$ even before taking the Ces\`aro time average.

For any $A \in \mathfrak{U}_{\mathrm{loc}}^{U(1)}$, $x \in \mathbb{Z}$, and $t \in \mathbb{R}$, set $A_x(t) := \tau_x(\tau_t(A)) \in \mathfrak{U}$; since $\tau_x$ and $\tau_t$ are commuting $*$-automorphisms, $A_x(t)^* = \tau_x(\tau_t(A)^*)$.

\begin{defn}[Euler-Scale Hydrodynamic Correlation]\label{def:S_k}
For $A, B \in \mathfrak{U}_{\mathrm{loc}}^{U(1)}$ and $k \in \mathbb{R}$, the Euler-scale  correlation functional is defined by
\begin{equation}
\mathcal{S}(k; A, B) := \lim_{T \to \infty} \frac{1}{T} \int_0^T dt \sum_{x \in \mathbb{Z}} e^{i k (x / t)} \langle A_x(t)^*, B \rangle_c,
\end{equation}
whenever the spatial series converges for each $t \in (0, T]$ and the time-averaged limit exists.
\end{defn}

Define the group velocity $v(p) := \epsilon'(p) = -2J\sin p$ ($p \in \mathbb{T}$), and let $\mathbb{V}$ be the bounded self-adjoint multiplication operator on $\mathcal{H}_1 = L^2(\mathbb{T}, f\tilde{f}\frac{dp}{2\pi})$ defined by $(\mathbb{V}\Psi_1)(p) := v(p)\Psi_1(p)$.

\begin{theorem}[Hydrodynamic Projection Principle]\label{thm:hydrodynamic_projection}
For all $A, B \in \mathfrak{U}_{\mathrm{loc}}^{U(1)}$ and every $k \in \mathbb{R}$, the limit $\mathcal{S}(k; A, B)$ exists and is given by
\begin{equation}
\mathcal{S}(k; A, B) = \int_{-\pi}^{\pi} \frac{dp}{2\pi}\, f(p)\tilde{f}(p)\, \overline{\Phi_1([A])(p)}\, \Phi_1([B])(p)\, e^{ik v(p)} = \big\langle \Phi_1([A]),\, e^{ik\mathbb{V}} \Phi_1([B]) \big\rangle_{\mathcal{H}_1}.
\end{equation}
Equivalently, $\mathcal{S}(k; A, B)$ factors through the orthogonal projection $\mathbb{P}_{\mathrm{inv}} : \overline{\mathcal{V}} \to \mathcal{Q}$ onto the space of extensive conserved charges:
\begin{equation}
\mathcal{S}(k; A, B) = \big\langle \mathbb{P}_{\mathrm{inv}}[A],\, \big(\overline{\Phi}^{-1} e^{ik\mathbb{V}} \overline{\Phi}\big)\, \mathbb{P}_{\mathrm{inv}}[B] \big\rangle.
\end{equation}
\end{theorem}

To prove Theorem~\ref{thm:hydrodynamic_projection}, we first decompose the finite-time Fourier-weighted sum in Definition~\ref{def:S_k} into its $P$-bridge momentum-space channels by extending $\Phi_P$ off $\Sigma_P$. For any bare canonically ordered monomial $B = a_{w_1}^* \dots a_{w_N}^* a_{z_1} \dots a_{z_N} \in \mathfrak{U}_{\mathrm{loc}}^{U(1)}$ with internal matrix $M^B_{c, d} = G(z_d - w_c)$, let $\widetilde{\Phi}_P(B) \in C^\infty(\mathbb{T}^{2P})$ ($1 \le P \le N$) denote the trigonometric polynomial extending $\Phi_P([B])$ off $\Sigma_P$:
\begin{equation}
\widetilde{\Phi}_P(B)(p, q) := (-1)^{\sigma(N,P)} \sum_{\substack{\mathcal{I}_B, \mathcal{J}_B \subset \{1,\dots,N\} \\ |\mathcal{I}_B| = |\mathcal{J}_B| = P}} (-1)^{\Sigma \mathcal{I}_B + \Sigma \mathcal{J}_B} \det\!\big(M^B_{\mathcal{I}_B^c, \mathcal{J}_B^c}\big) \det_{P\times P}\!\big(e^{-iq_m w_n}\big)_{n \in \mathcal{I}_B} \det_{P\times P}\!\big(e^{ip_m z_n}\big)_{n \in \mathcal{J}_B},
\end{equation}
and set $\widetilde{\Phi}_P(B) \equiv 0$ for $P > N$; extending by linearity defines $\widetilde{\Phi}_P(A) \in C^\infty(\mathbb{T}^{2P})$ for all $A \in \mathfrak{U}_{\mathrm{loc}}^{U(1)}$ such that $\widetilde{\Phi}_P(A)|_{\Sigma_P} = \Phi_P([A])$.

\begin{lemma}\label{lem:P_bridge_ray}
Let $A = a_{u_1}^* \dots a_{u_M}^* a_{v_1} \dots a_{v_M}$ and $B = a_{w_1}^* \dots a_{w_N}^* a_{z_1} \dots a_{z_N}$ be bare monomials in $\mathfrak{U}_{\mathrm{loc}}^{U(1)}$ ($M, N \ge 1$). For each $1 \le P \le \min(M, N)$, $t \in \mathbb{R}$, and $\eta \in \mathbb{T}$, define
\begin{equation}
\mathcal{G}_{P, t}^{(A, B)}(\eta) := \frac{1}{(P!)^2 (2\pi)^{2P-1}} \int_{\mathbb{T}^{2P-1}} e^{it\Delta_P(p, q', \eta)}\, W_P^{(A, B)}(p, q', \eta)\, d^P p\, d^{P-1} q',
\end{equation}
where $q' := (q_1, \dots, q_{P-1}) \in \mathbb{T}^{P-1}$, $q_P(\eta) := \sum_{m=1}^P p_m - \sum_{m=1}^{P-1} q_m - \eta \pmod{2\pi}$,
\begin{equation}
\Delta_P(p, q', \eta) := \sum_{m=1}^P \epsilon(p_m) - \sum_{m=1}^{P-1} \epsilon(q_m) - \epsilon\big(q_P(\eta)\big),
\end{equation}
and
\begin{equation}
W_P^{(A, B)}(p, q', \eta) := \overline{\widetilde{\Phi}_P(A)(p, q', q_P(\eta))}\, \widetilde{\Phi}_P(B)(p, q', q_P(\eta)) \left(\prod_{m=1}^P f(p_m)\right)\!\left(\prod_{m=1}^{P-1} \tilde{f}(q_m)\right) \tilde{f}\big(q_P(\eta)\big).
\end{equation}
Then for every $t \in \mathbb{R}$ and $\eta \in \mathbb{T}$, the spatial sum $\sum_{x \in \mathbb{Z}} e^{i\eta x} \langle A_x(t)^*, B \rangle_c$ is absolutely convergent and satisfies
\begin{equation}
\sum_{x \in \mathbb{Z}} e^{i\eta x} \langle A_x(t)^*, B \rangle_c = \sum_{P=1}^{\min(M, N)} \mathcal{G}_{P, t}^{(A, B)}(\eta),
\end{equation}
with $\sup_{t \in \mathbb{R},\, \eta \in \mathbb{T}} \left|\sum_{x \in \mathbb{Z}} e^{i\eta x} \langle A_x(t)^*, B \rangle_c\right| < \infty$. In particular, for every $t > 0$ and $k \in \mathbb{R}$,
\begin{equation}\label{eq:ray_sum_decomp}
\sum_{x \in \mathbb{Z}} e^{ikx/t} \langle A_x(t)^*, B \rangle_c = \sum_{P=1}^{\min(M, N)} \mathcal{G}_{P, t}^{(A, B)}\!\left(\frac{k}{t}\right),
\end{equation}
uniformly bounded in $t > 0$ and $k \in \mathbb{R}$.
\end{lemma}

\begin{proof}
Because $A$ has equal numbers of creation and annihilation operators, reversing both factors in $A^* = a_{v_M}^* \dots a_{v_1}^* a_{u_M} \dots a_{u_1}$ yields $A^* = a_{v_1}^* \dots a_{v_M}^* a_{u_1} \dots a_{u_M}$, as $(-1)^{M(M-1)/2}(-1)^{M(M-1)/2} = +1$. Since $\tau_x \circ \tau_t$ is a single-particle unitary Bogoliubov automorphism on $\mathfrak{U}$ and $\omega_\beta$ is quasi-free and $(\tau_x, \tau_t)$-invariant, Proposition~\ref{prop:wick}(2) gives $\omega_\beta(A_x(t)^* B) = (-1)^{\frac{M(M-1)}{2} + \frac{N(N-1)}{2}} \det \mathbf{C}_{x, t}$, where $\mathbf{C}_{x, t}$ is the $(M+N)\times(M+N)$ bipartite covariance matrix
\begin{equation}
\mathbf{C}_{x, t} = \begin{pmatrix} M^{A^*} & B^{AB}_{x, t} \\ -B^{BA}_{x, t} & M^B \end{pmatrix}.
\end{equation}
Here $M^{A^*}_{a, b} = \omega_\beta(a_{v_a}^* a_{u_b}) = \overline{\omega_\beta(a_{u_b}^* a_{v_a})} = \overline{M^A_{b,a}}$ and $M^B_{c, d} = \omega_\beta(a_{w_c}^* a_{z_d})$ are independent of $(x, t)$, while the bridge blocks have Fourier representations
\begin{align}
\big(B^{AB}_{x, t}\big)_{a, d} &= \omega_\beta\big(\tau_x(\tau_t(a_{v_a}^*)) a_{z_d}\big) = \int_{-\pi}^{\pi} \frac{dp}{2\pi}\, e^{ip(z_d - v_a - x) + i\epsilon(p)t} f(p), \\
\big(B^{BA}_{x, t}\big)_{c, b} &= \omega_\beta\big(\tau_x(\tau_t(a_{u_b})) a_{w_c}^*\big) = \int_{-\pi}^{\pi} \frac{dq}{2\pi}\, e^{iq(u_b + x - w_c) - i\epsilon(q)t} \tilde{f}(q).
\end{align}
Applying the three-step Generalized Laplace Expansion (as in the proof of Proposition~\ref{prop:decomposition}) to $(-1)^{\frac{M(M-1)}{2} + \frac{N(N-1)}{2}}\det \mathbf{C}_{x, t}$ removes the $P = 0$ term $(-1)^{\frac{M(M-1)}{2} + \frac{N(N-1)}{2}}\det(M^{A^*})\det(M^B) = \omega_\beta(A_x(t)^*)\omega_\beta(B)$ upon subtracting the disconnected part, and Andreief's Identity applied to each $P$-bridge minor ($1 \le P \le \min(M, N)$) produces
\begin{align}
\langle A_x(t)^*, B \rangle_c &= \sum_{P=1}^{\min(M, N)} \frac{1}{(P!)^2 (2\pi)^{2P}} \int_{\mathbb{T}^{2P}} e^{ix\sum_{m=1}^P (q_m - p_m)} e^{it\sum_{m=1}^P (\epsilon(p_m) - \epsilon(q_m))} \nonumber \\
&\hspace{4.5cm} \times \overline{\widetilde{\Phi}_P(A)(p, q)}\, \widetilde{\Phi}_P(B)(p, q) \prod_{m=1}^P f(p_m)\tilde{f}(q_m)\, d^P p\, d^P q.
\end{align}
Performing the unimodular change of variables $q_P \mapsto \eta := \sum_{m=1}^P (p_m - q_m) \pmod{2\pi}$ casts the $P$-th term into the form
\begin{equation}
\int_{-\pi}^{\pi} \frac{d\eta}{2\pi}\, e^{-ix\eta}\, \mathcal{G}_{P, t}^{(A, B)}(\eta).
\end{equation}
For every fixed $t \in \mathbb{R}$, the integrand defining $\mathcal{G}_{P, t}^{(A, B)}(\eta)$ is $C^\infty$ on $\mathbb{T}^{2P}$, so $\mathcal{G}_{P, t}^{(A, B)} \in C^\infty(\mathbb{T})$. Its Fourier coefficients therefore belong to $\ell^1(\mathbb{Z})$, guaranteeing absolute convergence of $\sum_{x\in\mathbb{Z}} e^{i\eta x} \langle A_x(t)^*, B \rangle_c$ for every $t \in \mathbb{R}$ and $\eta \in \mathbb{T}$, and Fourier inversion gives $\sum_{x\in\mathbb{Z}} e^{i\eta x}\langle A_x(t)^*, B \rangle_c = \sum_{P=1}^{\min(M,N)} \mathcal{G}_{P, t}^{(A, B)}(\eta)$. Specializing to $\eta \equiv k/t \pmod{2\pi}$ for $t > 0$ and $k \in \mathbb{R}$ gives \eqref{eq:ray_sum_decomp}. Finally, since $0 < f(p)\tilde{f}(q) \le 1$,
\begin{equation}
\big|\mathcal{G}_{P, t}^{(A, B)}(\eta)\big| \le \frac{1}{(P!)^2} \lVert \widetilde{\Phi}_P(A) \rVert_{L^\infty(\mathbb{T}^{2P})} \lVert \widetilde{\Phi}_P(B) \rVert_{L^\infty(\mathbb{T}^{2P})} < \infty
\end{equation}
uniformly in $t \in \mathbb{R}$ and $\eta \in \mathbb{T}$.
\end{proof}

\begin{proof}[Proof of Theorem~\ref{thm:hydrodynamic_projection}]
Since both sides are sesquilinear in $(A, B)$, it suffices to prove the theorem for bare monomials $A, B \in \mathfrak{U}_{\mathrm{loc}}^{U(1)}$ of degrees $M, N \ge 1$. By Lemma~\ref{lem:P_bridge_ray} and the fact that whenever the limit of a function exists it coincides with its Ces\`aro average, it suffices to compute $\lim_{t \to \infty} \mathcal{G}_{P, t}^{(A, B)}(k/t)$ for $P = 1$ and to show that $\lim_{t \to \infty} \mathcal{G}_{P, t}^{(A, B)}(k/t) = 0$ for every $P \ge 2$.

\medskip
\noindent\textbf{Case $P = 1$.} Writing $p = p_1$, we have $q_1(k/t) = p - k/t$ and
\begin{equation}
\mathcal{G}_{1, t}^{(A, B)}\!\left(\frac{k}{t}\right) = \int_{-\pi}^{\pi} \frac{dp}{2\pi}\, e^{it(\epsilon(p) - \epsilon(p - k/t))} f(p)\tilde{f}\!\left(p - \frac{k}{t}\right) \overline{\widetilde{\Phi}_1(A)\!\left(p, p - \frac{k}{t}\right)}\, \widetilde{\Phi}_1(B)\!\left(p, p - \frac{k}{t}\right).
\end{equation}
By Taylor's theorem for $\epsilon \in C^\infty(\mathbb{T})$,
\begin{equation}
\left|t\big(\epsilon(p) - \epsilon(p - k/t)\big) - k\epsilon'(p)\right| \le \frac{k^2}{2t}\lVert\epsilon''\rVert_\infty = \frac{|J|k^2}{t} \xrightarrow{t\to\infty} 0
\end{equation}
uniformly in $p \in \mathbb{T}$, so $e^{it(\epsilon(p) - \epsilon(p - k/t))} \to e^{ik v(p)}$ uniformly on $\mathbb{T}$. Likewise, by continuity of $\tilde{f}$, $\widetilde{\Phi}_1(A)$, and $\widetilde{\Phi}_1(B)$ on the compact torus,
\begin{equation}
\tilde{f}(p - k/t) \to \tilde{f}(p), \qquad \widetilde{\Phi}_1(A)(p, p - k/t) \to \Phi_1([A])(p), \qquad \widetilde{\Phi}_1(B)(p, p - k/t) \to \Phi_1([B])(p)
\end{equation}
uniformly in $p \in \mathbb{T}$ as $t \to \infty$. Therefore,
\begin{equation}
\lim_{t \to \infty} \mathcal{G}_{1, t}^{(A, B)}\!\left(\frac{k}{t}\right) = \int_{-\pi}^{\pi} \frac{dp}{2\pi}\, f(p)\tilde{f}(p)\, \overline{\Phi_1([A])(p)}\, \Phi_1([B])(p)\, e^{ik v(p)}.
\end{equation}

\medskip
\noindent\textbf{Case $P \ge 2$.} On $\Sigma_P$ (corresponding to $\eta = 0$), we have $q_P(0) = \sum_{m=1}^P p_m - \sum_{m=1}^{P-1} q_m \pmod{2\pi}$ and $\Delta_P(p, q', 0) = -\Delta\epsilon_P(p, q', q_P(0))$. Applying Taylor's theorem to $\epsilon(q_P(k/t)) = \epsilon(q_P(0) - k/t)$ yields
\begin{equation}
\epsilon\big(q_P(k/t)\big) = \epsilon\big(q_P(0)\big) - \frac{k}{t}\epsilon'\big(q_P(0)\big) + R(p, q', t), \qquad \sup_{(p, q') \in \mathbb{T}^{2P-1}} |R(p, q', t)| \le \frac{|J|k^2}{t^2}.
\end{equation}
Multiplying by $t$ and using $|e^{i\alpha} - e^{i\beta}| \le |\alpha - \beta|$ ($\alpha, \beta \in \mathbb{R}$) gives
\begin{equation}
\sup_{(p, q') \in \mathbb{T}^{2P-1}} \left|e^{it\Delta_P(p, q', k/t)} - e^{-it\Delta\epsilon_P(p, q', q_P(0))}\, e^{ik\epsilon'(q_P(0))}\right| \le \frac{|J|k^2}{t} \xrightarrow{t\to\infty} 0.
\end{equation}
Moreover, since $W_P^{(A, B)} \in C^\infty(\mathbb{T}^{2P})$ has bounded first derivative in $\eta$, we have
\begin{equation}
\sup_{(p, q') \in \mathbb{T}^{2P-1}} \big|W_P^{(A, B)}(p, q', k/t) - W_P^{(A, B)}(p, q', 0)\big| = O\!\left(\frac{|k|}{t}\right) \xrightarrow{t\to\infty} 0.
\end{equation}
Combining these two uniform estimates yields
\begin{equation}
\mathcal{G}_{P, t}^{(A, B)}\!\left(\frac{k}{t}\right) = \int_{\Sigma_P} e^{-it\Delta\epsilon_P(p, q)}\, H_P^{(A, B)}(p, q)\, d\mu_P(p, q) + O\!\left(\frac{1}{t}\right),
\end{equation}
where $H_P^{(A, B)}(p, q) := e^{ik\epsilon'(q_P)} \overline{\Phi_P([A])(p, q)}\, \Phi_P([B])(p, q)$ is continuous and bounded on $\Sigma_P$.

Define a finite complex Borel measure $\nu_P$ on $\mathbb{R}$ by pushing forward $H_P^{(A, B)}\, d\mu_P$ along $\Delta\epsilon_P : \Sigma_P \to \mathbb{R}$:
\begin{equation}
\nu_P(E) := \int_{\Delta\epsilon_P^{-1}(E)} H_P^{(A, B)}(p, q)\, d\mu_P(p, q) \qquad (E \subset \mathbb{R} \text{ Borel}).
\end{equation}
Since $P \ge 2$, Lemma~\ref{lem:level_sets} implies that $\mu_P(\Delta\epsilon_P^{-1}(E)) = 0$ for every Borel set $E \subset \mathbb{R}$ of one-dimensional Lebesgue measure $|E| = 0$. Thus $\nu_P(E) = 0$ whenever $|E| = 0$, i.e., $\nu_P \ll d\lambda$. By the Radon--Nikodym theorem, there exists $h_P \in L^1(\mathbb{R}, d\lambda)$ such that $d\nu_P(\lambda) = h_P(\lambda)\, d\lambda$. Applying the Riemann--Lebesgue lemma gives
\begin{equation}
\int_{\Sigma_P} e^{-it\Delta\epsilon_P(p, q)}\, H_P^{(A, B)}(p, q)\, d\mu_P(p, q) = \int_{\mathbb{R}} e^{-it\lambda}\, h_P(\lambda)\, d\lambda \xrightarrow{t\to\infty} 0,
\end{equation}
and hence $\lim_{t\to\infty} \mathcal{G}_{P, t}^{(A, B)}(k/t) = 0$ for all $P \ge 2$. Summing \eqref{eq:ray_sum_decomp} over $1 \le P \le \min(M, N)$ and taking the Ces\`aro average completes the proof of the first identity; the second follows immediately from the unitarity of $\overline{\Phi} : \overline{\mathcal{V}} \to \mathcal{H}_{\mathrm{macro}}$ and the identification $\overline{\Phi}\mathbb{P}_{\mathrm{inv}}\overline{\Phi}^{-1} = \Pi_{\mathcal{H}_1}$ (the orthogonal projection onto $\mathcal{H}_1$ inside $\mathcal{H}_{\mathrm{macro}}$).
\end{proof}

\subsection{Consequences: ray density, Mazur saturation, and Drude weights}

\begin{corollary}[Quotient Invariance and Continuous Extension]\label{cor:S_extension}
For every $k \in \mathbb{R}$, $\mathcal{S}(k; A, B)$ depends on $A, B \in \mathfrak{U}_{\mathrm{loc}}^{U(1)}$ only through their equivalence classes $[A], [B] \in \mathcal{V}$, satisfies $|\mathcal{S}(k; A, B)| \le \lVert [A] \rVert_{\mathcal{V}} \lVert [B] \rVert_{\mathcal{V}}$, and extends uniquely by continuity to the bounded sesquilinear form
\begin{equation}
\overline{\mathcal{S}}(k; \xi, \eta) := \big\langle \mathbb{P}_{\mathrm{inv}}\xi,\, \big(\overline{\Phi}^{-1} e^{ik\mathbb{V}} \overline{\Phi}\big)\, \mathbb{P}_{\mathrm{inv}}\eta \big\rangle \qquad (\xi, \eta \in \overline{\mathcal{V}}).
\end{equation}
\end{corollary}

\begin{proof}
By Theorem~\ref{thm:hydrodynamic_projection}, $\mathcal{S}(k; A, B) = \langle \Phi_1([A]), e^{ik\mathbb{V}}\Phi_1([B]) \rangle_{\mathcal{H}_1}$ depends solely on $[A]$ and $[B]$. Since $e^{ik\mathbb{V}}$ is unitary on $\mathcal{H}_1$ and $\overline{\Phi}$ is unitary, $|\mathcal{S}(k; A, B)| \le \lVert \Phi_1([A]) \rVert_{\mathcal{H}_1} \lVert \Phi_1([B]) \rVert_{\mathcal{H}_1} \le \lVert [A] \rVert_{\mathcal{V}} \lVert [B] \rVert_{\mathcal{V}}$, giving the unique continuous extension $\overline{\mathcal{S}}(k; \cdot, \cdot)$ on $\overline{\mathcal{V}}$.
\end{proof}

\begin{corollary}[Mazur Saturation, Ballistic Ray Density, and Drude Weight]\label{cor:mazur_drude}
Let $\{\xi_n\}_{n \in \mathbb{Z}}$ be the orthonormal basis of $\mathcal{Q}$ defined by $\xi_n = \overline{\Phi}^{-1}(\psi_n)$ with $\psi_n(p) = (f(p)\tilde{f}(p))^{-1/2} e^{-inp}$.
\begin{enumerate}
\item \emph{Zero-wavenumber limit and Mazur saturation:} Setting $k = 0$ recovers the time-averaged macroscopic inner product and, for $A = B$, the saturated Mazur equality:
\begin{equation}
\mathcal{S}(0; A, B) = \langle [A], \mathbb{P}_{\mathrm{inv}}[B] \rangle, \qquad \mathcal{S}(0; A, A) = \lVert \mathbb{P}_{\mathrm{inv}}[A] \rVert^2 = \sum_{n \in \mathbb{Z}} |\langle \xi_n, [A] \rangle|^2.
\end{equation}
\item \emph{Complete charge expansion:} For every $k \in \mathbb{R}$,
\begin{equation}
\mathcal{S}(k; A, B) = \sum_{m, n \in \mathbb{Z}} \langle [A], \xi_m \rangle\, \big\langle \psi_m, e^{ik\mathbb{V}} \psi_n \big\rangle_{\mathcal{H}_1}\, \langle \xi_n, [B] \rangle,
\end{equation}
where the series converges unconditionally.
\item \emph{Ballistic ray measure:} For any $\varphi \in L^1(\mathbb{R}, dk)$ whose Fourier transform $\widehat{\varphi}(\zeta) := \int_{\mathbb{R}} \frac{dk}{2\pi} e^{-ik\zeta}\varphi(k)$ is continuous,
\begin{equation}
\int_{\mathbb{R}} \frac{dk}{2\pi}\, \varphi(k)\, \mathcal{S}(k; A, B) = \int_{-\pi}^{\pi} \frac{dp}{2\pi}\, f(p)\tilde{f}(p)\, \overline{\Phi_1([A])(p)}\, \Phi_1([B])(p)\, \widehat{\varphi}\big(-v(p)\big).
\end{equation}
\item \emph{Drude weight of the particle current:} For the local particle current $j_0 := iJ(a_1^* a_0 - a_0^* a_1) \in \mathfrak{U}_{\mathrm{loc}}^{U(1)}$, one has $\Phi_1([j_0])(p) = 2J\sin p = -v(p)$, and its Drude weight $D_j := \frac{1}{2}\mathcal{S}(0; j_0, j_0)$ is given by
\begin{equation}
D_j = \frac{1}{2}\lVert \mathbb{P}_{\mathrm{inv}}[j_0] \rVert^2 = \frac{1}{2} \int_{-\pi}^{\pi} \frac{dp}{2\pi}\, f(p)\tilde{f}(p)\, v(p)^2 > 0.
\end{equation}
\end{enumerate}
\end{corollary}

\begin{proof}
Claim (1) follows from Theorem~\ref{thm:hydrodynamic_projection} at $k = 0$ ($e^{0\cdot \mathbb{V}} = \mathbb{I}_{\mathcal{H}_1}$) together with Parseval's identity in $\mathcal{Q}$. Claim (2) follows by expanding $\mathbb{P}_{\text{inv}}[A] = \sum_{m\in\mathbb{Z}} \langle \xi_m, [A] \rangle \xi_m$ and $\mathbb{P}_{\text{inv}}[B] = \sum_{n\in\mathbb{Z}} \langle \xi_n, [B] \rangle \xi_n$ in the orthonormal basis $\{\xi_n\}_{n\in\mathbb{Z}}$ and using the continuity of $\overline{\Phi}^{-1} e^{ik\mathbb{V}} \overline{\Phi}$; since $\langle \psi_m, e^{ik\mathbb{V}} \psi_n \rangle_{\mathcal{H}_1} = \int_{-\pi}^{\pi} \frac{dp}{2\pi}\, e^{i(m-n)p} e^{ikv(p)}$ is the $(n-m)$-th Fourier coefficient of the smooth function $p \mapsto e^{ikv(p)} \in C^\infty(\mathbb{T})$ and hence belongs to $\ell^1(\mathbb{Z})$, Young's convolution inequality implies that the double series converges absolutely and therefore unconditionally on $\mathbb{Z}^2$. Claim (3) follows directly by Fubini's theorem since $\varphi \in L^1(\mathbb{R}, dk)$ and $f\tilde{f}\overline{\Phi_1([A])}\Phi_1([B]) \in L^1(\mathbb{T}, \frac{dp}{2\pi})$. For (4), since $j_0 = iJ(:a_1^* a_0:_\omega - :a_0^* a_1:_\omega) + iJ(G(-1)-G(1))\mathbf{1}$ and $\mathbf{1} \in \mathcal{N}$, we obtain $\Phi_1([j_0])(p) = iJ(e^{-ip} - e^{ip}) = 2J\sin p = -v(p)$ and $\Phi_P([j_0]) = 0$ for $P \ge 2$, whence Theorem~\ref{thm:hydrodynamic_projection} at $k = 0$ gives the stated integral, which is strictly positive since $f(p)\tilde{f}(p) \ge c_\beta > 0$ and $v(p) = -2J\sin p \not\equiv 0$.
\end{proof}

\appendix

\section{The 1-pair correlation}\label{app:1pair}

We begin with the simplest bilinear operators. Let $A = a_{x_1}^* a_{y_1}$ (with $A_j = \tau_j(A) = a_{x_1+j}^* a_{y_1+j}$) and $B = a_{w_1}^* a_{z_1}$. Taking the adjoint gives $A_j^* = a_{y_1+j}^* a_{x_1+j}$.

In $\langle A_j^*, B \rangle_c = \omega_\beta(a_{y_1+j}^* a_{x_1+j} a_{w_1}^* a_{z_1}) - \omega_\beta(A^*)\omega_\beta(B)$, the internal pairing cancels the disconnected part and the connected correlation contains exactly one Wick pairing (two bridges), with even permutation sign $(1,2,3,4) \mapsto (1,4,2,3)$:
\begin{align}
    \langle A_j^*, B \rangle_c &= \omega_\beta(a_{y_1+j}^* a_{z_1})\omega_\beta(a_{x_1+j} a_{w_1}^*) \nonumber \\
    &= G(z_1 - y_1 - j)\bar{G}(w_1 - x_1 - j)
\end{align}

Using $\bar{G}(-r) = \bar{G}(r)$ and substituting the momentum-space integrals for $G$ and $\bar{G}$:
\begin{equation}
    \langle A_j^*, B \rangle_c = \int_{-\pi}^{\pi} \frac{dk}{2\pi} \int_{-\pi}^{\pi} \frac{dq}{2\pi} e^{ik(z_1 - y_1 - j)} e^{iq(x_1 + j - w_1)} f(k)\tilde{f}(q)
\end{equation}

We now perform the spatial sum over $j$. The only terms depending on $j$ are the spatial phases:
\begin{equation}
    \sum_{j\in\mathbb{Z}} e^{-ikj} e^{iqj} = \sum_{j\in\mathbb{Z}} e^{ij(q - k)} = 2\pi \delta_{2\pi}(q - k)
\end{equation}
Hence, forcing momentum conservation ($q = k$ on $[-\pi,\pi)$):
\begin{align}
    S_{2B} &= \int_{-\pi}^{\pi} \frac{dk}{2\pi} f(k)\tilde{f}(k)\, e^{ik(z_1 - y_1)} e^{ik(x_1 - w_1)} \nonumber \\
    &= \int_{-\pi}^{\pi} \frac{dk}{2\pi} f(k)\tilde{f}(k) \underbrace{\overline{e^{ik(y_1 - x_1)}}}_{\overline{Q_A(k)}} \underbrace{e^{ik(z_1 - w_1)}}_{Q_B(k)}
\end{align}

\section{The 2-pair correlation ($S_{2B}$ and $S_{4B}$)}\label{app:2pair}

Now consider canonically ordered 4-operator strings. Let $A = a_{x_1}^* a_{x_2}^* a_{y_1} a_{y_2}$ and $B = a_{w_1}^* a_{w_2}^* a_{z_1} a_{z_2}$. Taking the adjoint reverses the operators and requires two swaps ($y_2 \leftrightarrow y_1$ and $x_2 \leftrightarrow x_1$), so the signs cancel and $A_j^* = a_{y_1+j}^* a_{y_2+j}^* a_{x_1+j} a_{x_2+j}$.

By gauge invariance of $\omega_\beta$, each of the 4 creation operators in $A_j^* B$ must contract with one of the 4 annihilation operators, giving $4! = 24$ Wick pairings in total:
\begin{itemize}
    \item 0 bridges (4 terms): The operators in $A_j^*$ contract only among themselves ($2!$ ways) and the operators in $B$ contract only among themselves ($2!$ ways). These 4 terms equal $\omega_\beta(A^*)\omega_\beta(B)$ and cancel out in the connected correlation $\langle A_j^*, B \rangle_c$.
    \item 2 bridges (16 terms, the $S_{2B}$ channel): One creation and one annihilation in $A_j^*$ bridge to $B$, while the remaining pair in each cluster contracts internally.
    \item 4 bridges (4 terms, the $S_{4B}$ channel): Every operator in $A_j^*$ bridges to an operator in $B$, with no internal contractions.
\end{itemize}
Summing over $j \in \mathbb{Z}$, the macroscopic fluctuation form splits into the 2-bridge channel and the 4-bridge channel:
\begin{equation}
    \langle A, B \rangle = S_{2B} + S_{4B}
\end{equation}

To form 4 bridges in $A_j^* B = a_{y_1+j}^* a_{y_2+j}^* a_{x_1+j} a_{x_2+j} a_{w_1}^* a_{w_2}^* a_{z_1} a_{z_2}$, every creation $a_{y_a+j}^*$ in $A_j^*$ must contract with an annihilation $a_{z_{\pi(a)}}$ in $B$, and every annihilation $a_{x_a+j}$ in $A_j^*$ must contract with a creation $a_{w_{\sigma(a)}}^*$ in $B$. There are $2!$ ways to map the $y$'s to the $z$'s, and $2!$ ways to map the $x$'s to the $w$'s; let these permutations be $\pi \in \mathcal{S}_2$ and $\sigma \in \mathcal{S}_2$.

For the reference pairing $\pi = \sigma = \mathrm{id}$, moving the 8 operators $(1,2,3,4,5,6,7,8)$ into the Wick-ordered pairs $(1,7)(2,8)(3,5)(4,6)$ requires $5 + 4 + 1 = 10$ transpositions (even), while applying $\pi$ and $\sigma$ multiplies the parity by $\mathrm{sgn}(\pi)\mathrm{sgn}(\sigma)$. Thus:
\begin{equation}
    \langle A_j^*, B \rangle_{4B} = \sum_{\pi, \sigma \in \mathcal{S}_2} \mathrm{sgn}(\pi)\mathrm{sgn}(\sigma) \prod_{a=1}^2 G(z_{\pi(a)} - y_a - j)\bar{G}(w_{\sigma(a)} - x_a - j)
\end{equation}

\

To evaluate the 4-bridge expansion, we use $\bar{G}(w_{\sigma(a)} - x_a - j) = \bar{G}(x_a + j - w_{\sigma(a)})$ and insert the momentum-space integrals for the four propagators, with variables $k_1, k_2$ for the two particles ($G$ propagators) and $q_1, q_2$ for the two holes ($\bar{G}$ propagators).

Grouping the spatial phases, the 4-bridge term becomes an integral over $\frac{d^2k\, d^2q}{(2\pi)^4}$ of the following integrand:
\begin{equation}
    \sum_{\pi, \sigma \in \mathcal{S}_2} \mathrm{sgn}(\pi)\mathrm{sgn}(\sigma) \left( \prod_{a=1}^2 e^{ik_a(z_{\pi(a)} - y_a - j)} e^{iq_a(x_a + j - w_{\sigma(a)})} \right) f(k_1)f(k_2)\tilde{f}(q_1)\tilde{f}(q_2)
\end{equation}

First, we isolate the dependence on the translation index $j$. Factoring it out from the exponentials yields:
\begin{equation}
    e^{-i(k_1 + k_2)j} e^{i(q_1 + q_2)j} = e^{ij(q_1 + q_2 - k_1 - k_2)}
\end{equation}
When we perform the macroscopic spatial sum $\sum_{j\in\mathbb{Z}}$, this term evaluates to the periodic total-momentum-conserving Dirac delta function: $2\pi \delta_{2\pi}(q_1 + q_2 - k_1 - k_2)$.

After factoring out $j$, let us look at the remaining spatial phases. We can factor the terms that depend on the permutations $\pi$ and $\sigma$ from those that do not:
\begin{equation}
    \mathrm{Phase} = \underbrace{\left( e^{-ik_1 y_1 - ik_2 y_2} e^{iq_1 x_1 + iq_2 x_2} \right)}_{\text{No permutations}} \times \left( \sum_{\pi \in \mathcal{S}_2} \mathrm{sgn}(\pi) e^{ik_1 z_{\pi(1)} + ik_2 z_{\pi(2)}} \right) \times \left( \sum_{\sigma \in \mathcal{S}_2} \mathrm{sgn}(\sigma) e^{-iq_1 w_{\sigma(1)} - iq_2 w_{\sigma(2)}} \right)
\end{equation}

We notice the last two terms in the product are actually determinants:
\begin{equation}
    \sum_{\pi \in \mathcal{S}_2} \mathrm{sgn}(\pi) e^{ik_1 z_{\pi(1)}} e^{ik_2 z_{\pi(2)}} = \det\begin{pmatrix} e^{ik_1 z_1} & e^{ik_1 z_2} \\ e^{ik_2 z_1} & e^{ik_2 z_2} \end{pmatrix} \equiv \det_{2\times 2}\left(e^{ik_a z_b}\right)
\end{equation}
and similarly for the $\sigma$ sum. This absorbs the $\pi$ and $\sigma$ sums, leaving us with:
\begin{equation}
    \mathrm{Phase} = e^{-ik_1 y_1 - ik_2 y_2} e^{iq_1 x_1 + iq_2 x_2} \det_{2\times 2}\left(e^{ik_a z_b}\right) \det_{2\times 2}\left(e^{-iq_a w_b}\right)
\end{equation}

We are left with two bare exponential terms (the $y$ and $x$ phases) that are \emph{not} determinants. To turn them into determinants, we exploit the symmetries of the momentum integration before integrating out $q_2$.

Consider the integral over $k_1$ and $k_2$. The constrained integration weight $\delta_{2\pi}(q_1 + q_2 - k_1 - k_2) f(k_1)f(k_2)\, dk_1 dk_2$ is completely symmetric under swapping $k_1 \leftrightarrow k_2$. Furthermore, the determinant $\det(e^{ik_a z_b})$ is anti-symmetric under swapping $k_1 \leftrightarrow k_2$ (since swapping two rows flips the sign of a determinant).

If you integrate a function $F(k_1, k_2)$ against a symmetric measure and an anti-symmetric function, you can replace $F(k_1, k_2)$ with its anti-symmetrized version without changing the value of the integral:
\begin{equation}
    \int F(k_1, k_2) \times (\text{Anti-sym}) \times (\text{Sym})\, dk_1 dk_2 = \int \left[ \frac{F(k_1, k_2) - F(k_2, k_1)}{2!} \right] \times (\text{Anti-sym}) \times (\text{Sym})\, dk_1 dk_2
\end{equation}

We apply this  to anti-symmetrize the $y$ coordinates over $k_1, k_2$, and (by the exact same symmetry in $q_1 \leftrightarrow q_2$) the $x$ coordinates over $q_1, q_2$. This introduces a factor of $\frac{1}{2!}$ for the particles, and $\frac{1}{2!}$ for the holes, yielding the prefactor $\frac{1}{(2!)^2} = \frac{1}{4}$. The anti-symmetrized bare exponentials immediately become complex-conjugated determinants:
\begin{align}
    \frac{1}{2!}\left(e^{-ik_1 y_1 - ik_2 y_2} - e^{-ik_2 y_1 - ik_1 y_2}\right) &= \frac{1}{2!}\det_{2\times 2}\left(e^{-ik_a y_b}\right) = \frac{1}{2!}\overline{\det_{2\times 2}\left(e^{ik_a y_b}\right)} \\
    \frac{1}{2!}\left(e^{iq_1 x_1 + iq_2 x_2} - e^{iq_2 x_1 + iq_1 x_2}\right) &= \frac{1}{2!}\det_{2\times 2}\left(e^{iq_a x_b}\right) = \frac{1}{2!}\overline{\det_{2\times 2}\left(e^{-iq_a x_b}\right)}
\end{align}

By grouping the newly formed determinants, we define the completely anti-symmetrized phase functions for the left cluster ($A$) and right cluster ($B$):
\begin{equation}
    \Psi_A^{(4)}(k, q) = \det_{2\times 2}\left(e^{-iq_a x_b}\right) \det_{2\times 2}\left(e^{ik_a y_b}\right), \quad \Psi_B^{(4)}(k, q) = \det_{2\times 2}\left(e^{-iq_a w_b}\right) \det_{2\times 2}\left(e^{ik_a z_b}\right)
\end{equation}

Integrating out $q_2 \in [-\pi, \pi)$ against $\delta_{2\pi}(q_1 + q_2 - k_1 - k_2)$ (using the $2\pi$-periodicity of $\tilde{f}$ and $\Psi_{A,B}^{(4)}$) and combining the $\frac{1}{4}$ symmetry factor with $\frac{2\pi}{(2\pi)^4} = \frac{1}{(2\pi)^3}$, the final 3-dimensional integral for the 4-bridge channel is:
\begin{equation}
    S_{4B} = \frac{1}{4(2\pi)^3} \iiint_{[-\pi,\pi)^3} dk_1 dk_2 dq_1\, f(k_1)f(k_2)\tilde{f}(q_1)\tilde{f}(q_2)\, \overline{\Psi_A^{(4)}} \Psi_B^{(4)} \Bigg|_{q_2 = k_1 + k_2 - q_1}
\end{equation}

The remaining 16 connected terms form the 2-bridge channel $S_{2B}$.

To form a 2-bridge term in $A_j^* B = a_{y_1+j}^* a_{y_2+j}^* a_{x_1+j} a_{x_2+j} a_{w_1}^* a_{w_2}^* a_{z_1} a_{z_2}$, we must select one creation in $A_j^*$ (say $a_{y_b+j}^*$, $b \in \{1,2\}$) to bridge with one annihilation in $B$ (say $a_{z_d}$, $d \in \{1,2\}$), and one annihilation in $A_j^*$ (say $a_{x_a+j}$, $a \in \{1,2\}$) to bridge with one creation in $B$ (say $a_{w_c}^*$, $c \in \{1,2\}$). There are $2 \times 2 = 4$ ways to choose the bridges in $A_j^*$, and $2 \times 2 = 4$ ways in $B$, yielding the 16 terms.

When we select these bridging operators, the remaining operators in each cluster must contract internally. Let $\bar{a} \in \{1,2\}\setminus\{a\}$ and $\bar{b} \in \{1,2\}\setminus\{b\}$ denote the remaining unbridged indices in $A_j^*$ (and similarly $\bar{c}, \bar{d}$ in $B$). Using $G(-r) = G(r)$, the internal Wick contraction in $A_j^*$ evaluates to:
\begin{equation}
    \omega_\beta(a_{y_{\bar b}+j}^* a_{x_{\bar a}+j}) = G(x_{\bar a} + j - y_{\bar b} - j) = G(x_{\bar a} - y_{\bar b}) = G(y_{\bar b} - x_{\bar a})
\end{equation}
The spatial translation $+j$ cancels out completely: the internal contraction is a translation-invariant static constant that factors outside of the spatial sum $\sum_j$. The same applies to the internal contraction in $B$, yielding $\omega_\beta(a_{w_{\bar c}}^* a_{z_{\bar d}}) = G(z_{\bar d} - w_{\bar c})$.

To determine the exact Wick sign for each choice $(a,b,c,d)$, we permute the unbridged pairs together inside $A_j^*$ and $B$:
\begin{align}
    a_{y_1+j}^* a_{y_2+j}^* a_{x_1+j} a_{x_2+j} &= -(-1)^{a+b} a_{y_b+j}^* (a_{y_{\bar b}+j}^* a_{x_{\bar a}+j}) a_{x_a+j}, \\
    a_{w_1}^* a_{w_2}^* a_{z_1} a_{z_2} &= -(-1)^{c+d} a_{w_c}^* (a_{w_{\bar c}}^* a_{z_{\bar d}}) a_{z_d}.
\end{align}
Once grouped, the even internal pairs $(a_{y_{\bar b}+j}^* a_{x_{\bar a}+j})$ and $(a_{w_{\bar c}}^* a_{z_{\bar d}})$ factor out with no further signs, leaving the bridging string $a_{y_b+j}^* a_{x_a+j} a_{w_c}^* a_{z_d}$. Because the internal contractions factor out, the spatial sum $\sum_j$ acts only on the two bridging pairs, which is  identical to the 1-pair calculation in  Appendix~\ref{app:1pair}.

Inserting the momentum variables $k$ and $q$ for the two bridges, the spatial sum over $j$ yields $2\pi\delta_{2\pi}(q - k)$, forcing the particle bridge and hole bridge to carry the same momentum $k$ and collapsing the integrals into a single 1D integral weighted by the thermal variance $f(k)\tilde{f}(k)$. For a specific choice of bridges $(a, b)$ in $A_j^*$ and $(c, d)$ in $B$, the evaluated integral is:
\begin{equation}
    \mathrm{Term}(a, b, c, d) = \big[-(-1)^{a+b} G(y_{\bar b} - x_{\bar a})\big] \big[-(-1)^{c+d} G(z_{\bar d} - w_{\bar c})\big] \int_{-\pi}^{\pi} \frac{dk}{2\pi} f(k)\tilde{f}(k)\, e^{-ik(y_b - x_a)} e^{ik(z_d - w_c)}
\end{equation}

We organize the sum over all 16 terms using linear algebra. Let $M^A$ and $M^B$ be the $2\times 2$ matrices containing all possible internal single-particle propagators for the clusters:
\begin{equation}
    M_{m,n}^A = G(y_n - x_m), \quad M_{m,n}^B = G(z_n - w_m) \quad \text{for } m, n \in \{1, 2\}
\end{equation}
When we select $x_a$ and $y_b$ to be the bridges, we delete row $a$ and column $b$ from the internal matrix $M^A$; the remaining real element $G(y_{\bar b} - x_{\bar a})$ is precisely the minor determinant $\det(M^A_{\setminus(a,b)})$.

Thus, we define the ``dressed'' phase polynomials $Q_A^{(4)}(k)$ and $Q_B^{(4)}(k)$ by summing over all bridge choices, weighted by the matrix cofactors:
\begin{align}
    Q_A^{(4)}(k) &= -\sum_{a=1}^2 \sum_{b=1}^2 (-1)^{a+b} \det\left(M_{\setminus(a,b)}^A\right) e^{ik(y_b - x_a)} \\
    Q_B^{(4)}(k) &= -\sum_{c=1}^2 \sum_{d=1}^2 (-1)^{c+d} \det\left(M_{\setminus(c,d)}^B\right) e^{ik(z_d - w_c)}
\end{align}
\emph{(Note: For $2\times 2$ matrices, the minor $\det(M_{\setminus(a,b)})$ is simply a single scalar element. However, this cofactor notation---including the overall sign $(-1)^{\sigma(N,1)}$---generalizes directly to arbitrary $N \times N$ strings.)}

Since $G$ is real-valued, $\overline{\det(M^A_{\setminus(a,b)})} = \det(M^A_{\setminus(a,b)})$, so the total $S_{2B}$ contribution to the 4-operator correlation is the inner product of these polynomials integrated against the thermal variance:
\begin{equation}
    S_{2B} = \int_{-\pi}^{\pi} \frac{dk}{2\pi} f(k)\tilde{f}(k)\, \overline{Q_A^{(4)}(k)} Q_B^{(4)}(k)
\end{equation}

Hence, the spatial sum of the connected correlation between two two-particle operators is:
\begin{align}
    \langle A, B \rangle &= S_{2B} + S_{4B} \\
    &= \int_{-\pi}^{\pi} \frac{dk}{2\pi} f(k)\tilde{f}(k)\, \overline{Q_A^{(4)}(k)} Q_B^{(4)}(k) + \frac{1}{4(2\pi)^3} \iiint_{[-\pi,\pi)^3} dk_1 dk_2 dq_1\, f(k_1)f(k_2)\tilde{f}(q_1)\tilde{f}(q_2)\, \overline{\Psi_A^{(4)}} \Psi_B^{(4)} \Bigg|_{q_2 = k_1 + k_2 - q_1}
\end{align}

\section{Null space and basis of the quotient space}\label{app:null_space}

Throughout this appendix we fix an inverse temperature $0 < \beta < \infty$ and write $\omega = \omega_\beta$ for the unique $(\tau_t, \beta)$-KMS quasi-free state on $\mathfrak{U} = \mathrm{CAR}(\ell^2(\mathbb{Z}))$. We work on the particle-number-preserving local subalgebra $\mathfrak{U}_{\mathrm{loc}}^{U(1)}$.

\subsection{Anchored and thermally ordered bases of \texorpdfstring{$\mathfrak{U}_{\mathrm{loc}}^{U(1)}$}{U\_loc\^U(1)}}

Recall from Proposition~\ref{remark:monomials_span_algebra} that for finite ordered subsets $W = \{w_1 < \dots < w_P\} \subset \mathbb{Z}$ and $Z = \{z_1 < \dots < z_P\} \subset \mathbb{Z}$ ($P \ge 1$), the canonically ordered particle-preserving monomials are
\begin{equation}
    A_{W,Z} := \prod_{w \in W} a_w^* \prod_{z \in Z} a_z = a_{w_1}^* \cdots a_{w_P}^* a_{z_1} \cdots a_{z_P} \in \mathfrak{U}_{\mathrm{loc}}^{U(1)}.
\end{equation}
Following Definition~\ref{def:anchored}, we say that $A_{W,Z}$ ($|W|=|Z|=P \ge 1$) is \emph{anchored} if $\min W = w_1 = 0$, and we denote it by $A_{0,W,Z}$. For each $P \ge 1$, we denote by $\mathcal{M}_{0,P}$ the set of all anchored $P$-pair canonically ordered monomials:
\begin{equation}
    \mathcal{M}_{0,P} := \Big\{ A_{0,W,Z} \;\Big|\; W = \{0 = w_1 < w_2 < \dots < w_P\} \subset \mathbb{Z},\;\; Z = \{z_1 < z_2 < \dots < z_P\} \subset \mathbb{Z} \Big\},
\end{equation}
and we set $\mathcal{M}_0 := \bigsqcup_{P=1}^\infty \mathcal{M}_{0,P}$.

For any $A_{W,Z}$ with $|W| = |Z| = N \ge 1$, recall its internal contraction matrix $M^A_{a,b} = G(z_b - w_a)$ ($1 \le a,b \le N$). The thermally normal-ordered monomial $:A_{W,Z}:_\omega \in \mathfrak{U}_{\mathrm{loc}}^{U(1)}$ (Definition~\ref{def:thermal_ordering}) is defined recursively in the degree $N \ge 1$ by subtracting all partial internal Wick contractions:
\begin{equation}\label{eq:thermal_wick_def}
    :A_{W,Z}:_\omega \;:=\; A_{W,Z} - \omega(A_{W,Z})\mathbf{1} - \sum_{K=1}^{N-1} (-1)^{\sigma(N,K)} \sum_{\substack{I,J \subset \{1,\dots,N\} \\ |I|=|J|=K}} (-1)^{\Sigma I + \Sigma J} \det\!\big(M^A_{I^c, J^c}\big)\, :A_{W_I, Z_J}:_\omega,
\end{equation}
where $\sigma(N,K) = \frac{N(N-1)}{2} - \frac{K(K-1)}{2}$, $\Sigma I = \sum_{i\in I} i$, $W_I := \{w_i : i \in I\}$, and $Z_J := \{z_j : j \in J\}$. Because $\omega$ is translation-invariant and $\omega(:A_{W_I,Z_J}:_\omega) = 0$ inductively for $1 \le K \le N-1$, it follows immediately from \eqref{eq:thermal_wick_def} that for every $N \ge 1$ and $x \in \mathbb{Z}$,
\begin{equation}\label{eq:thermal_wick_props}
    \omega(:A_{W,Z}:_\omega) = 0 \qquad \text{and} \qquad \tau_x(:A_{W,Z}:_\omega) = \,:A_{W+x, Z+x}:_\omega.
\end{equation}

\begin{lemma}[Standard thermally ordered basis]\label{lem:B_std_basis}
The set
\begin{equation}
    \mathcal{B}_{\mathrm{std}} := \{\mathbf{1}\} \cup \big\{ \tau_x(:A_{0,W,Z}:_\omega) \;\big|\; A_{0,W,Z} \in \mathcal{M}_0,\; x \in \mathbb{Z} \big\}
\end{equation}
is a Hamel basis of $\mathfrak{U}_{\mathrm{loc}}^{U(1)}$.
\end{lemma}

\begin{proof}
First, for any finite subset $\Lambda \subset \mathbb{Z}$, the local CAR algebra $\mathfrak{U}_\Lambda \cong M_{2^{|\Lambda|}}(\mathbb{C})$ has dimension $4^{|\Lambda|}$ and is spanned by the $2^{|\Lambda|} \cdot 2^{|\Lambda|} = 4^{|\Lambda|}$ canonically ordered monomials $A_{I,J}$ ($I, J \subseteq \Lambda$, with $A_{\emptyset,\emptyset} := \mathbf{1}$); hence the family of all canonically ordered monomials is linearly independent in $\mathfrak{U}_{\mathrm{loc}}$. Averaging over the gauge group $\frac{1}{2\pi}\int_0^{2\pi} \gamma_\theta(\cdot)\,d\theta$ projects $\mathfrak{U}_{\mathrm{loc}}$ onto $\mathfrak{U}_{\mathrm{loc}}^{U(1)}$, killing all monomials with $|I| \neq |J|$ and fixing those with $|I| = |J|$. Thus $\{\mathbf{1}\} \cup \{A_{W,Z} : |W| = |Z| \ge 1\}$ is a Hamel basis of $\mathfrak{U}_{\mathrm{loc}}^{U(1)}$.

Next, every $A_{W,Z}$ with $|W| = |Z| = P \ge 1$ can be written uniquely as $\tau_x(A_{0,W_0,Z_0})$ by setting $x := \min W$, $W_0 := W - x \ni 0$, and $Z_0 := Z - x$. Therefore, the bare anchored translates $\{\mathbf{1}\} \cup \{\tau_x(A_{0,W,Z}) : A_{0,W,Z} \in \mathcal{M}_0,\, x \in \mathbb{Z}\}$ form a Hamel basis of $\mathfrak{U}_{\mathrm{loc}}^{U(1)}$.

Finally, filter $\mathfrak{U}_{\mathrm{loc}}^{U(1)}$ by the maximum pair-degree $\mathcal{F}_N := \mathrm{Span}_{\mathbb{C}}\big(\{\mathbf{1}\} \cup \{A_{W,Z} : 1 \le |W|=|Z| \le N\}\big)$ for $N \ge 0$. By \eqref{eq:thermal_wick_def} and \eqref{eq:thermal_wick_props}, for every $A_{0,W,Z} \in \mathcal{M}_{0,N}$ and $x \in \mathbb{Z}$,
\begin{equation}
    \tau_x(:A_{0,W,Z}:_\omega) - \tau_x(A_{0,W,Z}) \in \mathcal{F}_{N-1}.
\end{equation}
Because the transition map between $\{\mathbf{1}\} \cup \{\tau_x(A_{0,W,Z})\}$ and $\mathcal{B}_{\mathrm{std}}$ is unitriangular with respect to the filtration $\{\mathcal{F}_N\}_{N \ge 0}$, it is a linear bijection on each $\mathcal{F}_N$ and hence on $\mathfrak{U}_{\mathrm{loc}}^{U(1)} = \bigcup_{N \ge 0} \mathcal{F}_N$. Thus $\mathcal{B}_{\mathrm{std}}$ is a Hamel basis of $\mathfrak{U}_{\mathrm{loc}}^{U(1)}$.
\end{proof}

\subsection{Momentum-space map on \texorpdfstring{$\mathfrak{U}_{\mathrm{loc}}^{U(1)}$}{U\_loc\^U(1)} and linear independence on \texorpdfstring{$\Sigma_P$}{Sigma\_P}}

To avoid any circularity with the construction of the quotient space $\mathcal{V}$, we first define the momentum-space representation directly on $\mathfrak{U}_{\mathrm{loc}}^{U(1)}$ via Proposition~\ref{prop:decomposition}. For each $P \ge 1$, let
\begin{equation}
    \Sigma_P := \left\{ (k_1,\dots,k_P; q_1,\dots,q_P) \in \mathbb{T}^{2P} \;\middle|\; \sum_{m=1}^P q_m \equiv \sum_{m=1}^P k_m \pmod{2\pi} \right\} \cong \mathbb{T}^{2P-1},
\end{equation}
equipped with the positive finite measure $d\mu_P(k,q) := \frac{1}{(P!)^2 (2\pi)^{2P-1}} \big(\prod_{m=1}^P f(k_m)\big)\big(\prod_{m=1}^{P-1}\tilde f(q_m)\big)\tilde f(q_P(k,q'))\,d\sigma_P$, where $d\sigma_P := d^P k\,d^{P-1}q'$ is the $(2P-1)$-dimensional Lebesgue measure on $\Sigma_P \cong \mathbb{T}^{2P-1}$ and $q_P(k,q') \equiv \sum_{m=1}^P k_m - \sum_{m=1}^{P-1} q_m \pmod{2\pi}$.

Since $\{\mathbf{1}\} \cup \{A_{W,Z} : |W|=|Z| \ge 1\}$ is a Hamel basis of $\mathfrak{U}_{\mathrm{loc}}^{U(1)}$, we define for each $P \ge 1$ a linear map $\Psi^{(P)} : \mathfrak{U}_{\mathrm{loc}}^{U(1)} \to C^\infty(\Sigma_P)$ by setting $\Psi^{(P)}(\mathbf{1}) := 0$, setting $\Psi^{(P)}(A_{W,Z}) := 0$ if $|W| = |Z| < P$, and setting $\Psi^{(P)}(A_{W,Z}) := \Psi^{(P)}_{A_{WZ}}\big|_{\Sigma_P}$ as given in \eqref{eq:Psi_B} when $|W| = |Z| \ge P$, extended by linearity. By Proposition~\ref{prop:decomposition} and sesquilinearity of $\langle \cdot, \cdot \rangle$, every $B \in \mathfrak{U}_{\mathrm{loc}}^{U(1)}$ satisfies
\begin{equation}\label{eq:norm_via_Psi}
    \langle B, B \rangle = \sum_{P=1}^\infty \int_{\Sigma_P} \big|\Psi^{(P)}(B)(k,q)\big|^2 \, d\mu_P(k,q),
\end{equation}
where the sum over $P$ is finite because $B \in \mathfrak{U}_{\mathrm{loc}}^{U(1)}$ has bounded degree.

\begin{lemma}[Action of $\Psi^{(P)}$ on thermally ordered monomials]\label{lem:Psi_thermal}
For any canonically ordered monomial $A_{W,Z} \in \mathfrak{U}_{\mathrm{loc}}^{U(1)}$ with $|W| = |Z| = N \ge 1$ and any $P \ge 1$,
\begin{equation}\label{eq:Psi_on_thermal}
    \Psi^{(P)}(:A_{W,Z}:_\omega)(k,q) =
    \begin{cases}
        \det\limits_{1 \le m, n \le N}\!\big(e^{-iq_m w_n}\big) \det\limits_{1 \le m, n \le N}\!\big(e^{ik_m z_n}\big), & \text{if } P = N, \\[8pt]
        0, & \text{if } P \neq N,
    \end{cases}
    \qquad (k,q) \in \Sigma_P.
\end{equation}
Moreover, for every $A_{0,W,Z} \in \mathcal{M}_{0,P}$ and every $x \in \mathbb{Z}$,
\begin{equation}\label{eq:Psi_translation_inv}
    \Psi^{(P)}\!\big(\tau_x(:A_{0,W,Z}:_\omega)\big)(k,q) = \Psi^{(P)}\!\big(:A_{0,W,Z}:_\omega\big)(k,q) \qquad \forall (k,q) \in \Sigma_P.
\end{equation}
\end{lemma}

\begin{proof}
We prove \eqref{eq:Psi_on_thermal} by induction on $N \ge 1$. For $N=1$, $\wick{a_w^* a_z} = a_w^* a_z - G(z-w)\mathbf{1}$; since $\Psi^{(P)}(\mathbf{1}) = 0$, \eqref{eq:Psi_B} gives $\Psi^{(1)}(:a_w^* a_z:_\omega)(k,q) = e^{-iq_1 w} e^{ik_1 z}$ and $\Psi^{(P)}(:a_w^* a_z:_\omega) = 0$ for $P \ge 2$.

Suppose \eqref{eq:Psi_on_thermal} holds for all degrees $1 \le K \le N-1$. For $|W|=|Z|=N$, rearranging \eqref{eq:thermal_wick_def} reads
\begin{equation}\label{eq:wick_rearranged}
    A_{W,Z} = \omega(A_{W,Z})\mathbf{1} + \sum_{K=1}^{N-1} (-1)^{\sigma(N,K)} \sum_{\substack{I,J \subset \{1,\dots,N\} \\ |I|=|J|=K}} (-1)^{\Sigma I + \Sigma J} \det\!\big(M^A_{I^c,J^c}\big)\, :A_{W_I, Z_J}:_\omega + \,:A_{W,Z}:_\omega.
\end{equation}
Applying $\Psi^{(P)}$ to \eqref{eq:wick_rearranged}:
\begin{itemize}
    \item If $P > N$, then $\Psi^{(P)}(A_{W,Z}) = 0$ by definition and $\Psi^{(P)}(:A_{W_I,Z_J}:_\omega) = 0$ for all $K \le N-1$ by the induction hypothesis, forcing $\Psi^{(P)}(:A_{W,Z}:_\omega) = 0$.
    \item If $P = N$, all $K \le N-1$ terms vanish under $\Psi^{(N)}$ by the induction hypothesis, so $\Psi^{(N)}(:A_{W,Z}:_\omega) = \Psi^{(N)}(A_{W,Z}) = \det_{N\times N}(e^{-iq_m w_n})\det_{N\times N}(e^{ik_m z_n})$ by \eqref{eq:Psi_B} (since $\sigma(N,N)=0$ and $\det M^A_{\emptyset,\emptyset} = 1$).
    \item If $1 \le P \le N-1$, the induction hypothesis kills every $K \neq P$ summand in \eqref{eq:wick_rearranged}, while the $K = P$ summand evaluates under $\Psi^{(P)}$ to
    \begin{equation}
        (-1)^{\sigma(N,P)} \sum_{\substack{I,J \subset \{1,\dots,N\} \\ |I|=|J|=P}} (-1)^{\Sigma I + \Sigma J} \det\!\big(M^A_{I^c,J^c}\big) \det_{P\times P}\!\big(e^{-iq_m w_n}\big)_{n \in I} \det_{P\times P}\!\big(e^{ik_m z_n}\big)_{n \in J},
    \end{equation}
    which coincides identically with $\Psi^{(P)}(A_{W,Z})$ by \eqref{eq:Psi_B}. Subtracting $\Psi^{(P)}(A_{W,Z})$ from both sides yields $\Psi^{(P)}(:A_{W,Z}:_\omega) = 0$.
\end{itemize}
This completes the induction for \eqref{eq:Psi_on_thermal}.

Finally, for $A_{0,W,Z} \in \mathcal{M}_{0,P}$ and $x \in \mathbb{Z}$, \eqref{eq:thermal_wick_props} and \eqref{eq:Psi_on_thermal} give for $(k,q) \in \Sigma_P$:
\begin{align}
    \Psi^{(P)}\!\big(\tau_x(:A_{0,W,Z}:_\omega)\big)(k,q)
    &= \det_{1 \le m, n \le P}\!\big(e^{-iq_m(w_n + x)}\big) \det_{1 \le m, n \le P}\!\big(e^{ik_m(z_n + x)}\big) \nonumber\\
    &= \exp\!\left(i x \sum_{m=1}^P (k_m - q_m)\right) \Psi^{(P)}\!\big(:A_{0,W,Z}:_\omega\big)(k,q)
    = \Psi^{(P)}\!\big(:A_{0,W,Z}:_\omega\big)(k,q),
\end{align}
where we factored $e^{-iq_m x}$ and $e^{ik_m x}$ out of row $m$ of each determinant and used $\sum_{m=1}^P (k_m - q_m) \in 2\pi\mathbb{Z}$ on $\Sigma_P$ together with $x \in \mathbb{Z}$.
\end{proof}

\begin{lemma}[Linear independence of anchored Slater determinants on $\Sigma_P$]\label{lem:slater_lin_indep}
For every $P \ge 1$, the family of functions $\big\{ \Psi^{(P)}(:A_{0,W,Z}:_\omega) \big\}_{A_{0,W,Z} \in \mathcal{M}_{0,P}}$ is linearly independent on $\Sigma_P$.
\end{lemma}

\begin{proof}
For $P = 1$, $\Sigma_1 = \{(k_1, k_1) : k_1 \in \mathbb{T}\}$ and $\mathcal{M}_{0,1} = \{a_0^* a_{z_1} : z_1 \in \mathbb{Z}\}$. By Lemma~\ref{lem:Psi_thermal}, $\Psi^{(1)}(:a_0^* a_{z_1}:_\omega)(k_1, k_1) = e^{ik_1 z_1}$, and the Fourier modes $\{e^{ik_1 z_1}\}_{z_1 \in \mathbb{Z}}$ are linearly independent on $\mathbb{T}$.

Now fix $P \ge 2$ and parameterize $\Sigma_P \cong \mathbb{T}^{2P-1}$ by $(k_1,\dots,k_P, q_1,\dots,q_{P-1}) \in \mathbb{T}^{2P-1}$ with $q_P(k,q') \equiv \sum_{m=1}^P k_m - \sum_{m=1}^{P-1} q_m \pmod{2\pi}$. Suppose a finite linear combination vanishes identically on $\Sigma_P$:
\begin{equation}\label{eq:lin_comb_Sigma_P}
    \sum_{A_{0,W,Z} \in \mathcal{M}_{0,P}} c_{W,Z}\, \Psi^{(P)}\!\big(:A_{0,W,Z}:_\omega\big)\big(k, q', q_P(k,q')\big) = 0 \qquad \forall (k,q') \in \mathbb{T}^{2P-1}.
\end{equation}
For any anchored configuration $W = \{0 = w_1 < w_2 < \dots < w_P\}$ and $Z = \{z_1 < z_2 < \dots < z_P\}$, expand both determinants in \eqref{eq:Psi_on_thermal}:
\begin{equation}\label{eq:det_expansion_Sigma_P}
    \Psi^{(P)}\!\big(:A_{0,W,Z}:_\omega\big)\big(k, q', q_P(k,q')\big)
    = \sum_{\sigma, \tau \in \mathcal{S}_P} \mathrm{sgn}(\sigma)\mathrm{sgn}(\tau) \left(\prod_{m=1}^{P-1} e^{-iq_m w_{\sigma(m)}}\right) e^{-iq_P(k,q') w_{\sigma(P)}} \left(\prod_{m=1}^P e^{ik_m z_{\tau(m)}}\right).
\end{equation}
Each pair $(\sigma, \tau) \in \mathcal{S}_P \times \mathcal{S}_P$ contributes a single Fourier harmonic $e^{i\sum_{m=1}^P \alpha_m k_m + i\sum_{m=1}^{P-1} \beta_m q_m}$ on $\mathbb{T}^{2P-1}$, which falls into one of two cases according to the value of $\sigma(P)$:
\begin{enumerate}
    \item \emph{Case $\sigma(P) = r \in \{2,\dots,P\}$:} Here $w_{\sigma(P)} = w_r > 0$, and there is a unique index $m_* \in \{1,\dots,P-1\}$ such that $\sigma(m_*) = 1$ (so $w_{\sigma(m_*)} = w_1 = 0$). Substituting $q_P(k,q') \equiv \sum_{m=1}^P k_m - \sum_{m=1}^{P-1} q_m \pmod{2\pi}$ gives
    \begin{equation}
        \left(\prod_{m=1}^{P-1} e^{-iq_m w_{\sigma(m)}}\right) e^{-iq_P(k,q') w_r} = e^{-iw_r \sum_{m=1}^P k_m} \prod_{m=1}^{P-1} e^{i(w_r - w_{\sigma(m)}) q_m}.
    \end{equation}
    In particular, the $q_{m_*}$-frequency of this harmonic is $\beta_{m_*} = w_r - w_1 = w_r > 0$.
    \item \emph{Case $\sigma(P) = 1$:} Here $w_{\sigma(P)} = w_1 = 0$, so $e^{-iq_P(k,q') w_1} = 1$ and $q_P$ drops out completely. The frequencies of this harmonic are therefore
    \begin{equation}
        \alpha_m = z_{\tau(m)} \quad (1 \le m \le P), \qquad \beta_m = -w_{\sigma(m)} < 0 \quad (1 \le m \le P-1).
    \end{equation}
\end{enumerate}
Consider the frequency chamber
\begin{equation}
    \mathcal{F}_P := \big\{ (\alpha, \beta) \in \mathbb{Z}^P \times \mathbb{Z}^{P-1} \;\big|\; \alpha_1 < \alpha_2 < \dots < \alpha_P \;\;\text{and}\;\; 0 > \beta_1 > \beta_2 > \dots > \beta_{P-1} \big\}.
\end{equation}
Every term with $\sigma(P) > 1$ has $\beta_{m_*} > 0$ for some $m_*$ and thus lies outside $\mathcal{F}_P$. Among the terms with $\sigma(P) = 1$, the strict inequalities $0 > \beta_1 > \dots > \beta_{P-1}$ and $\alpha_1 < \dots < \alpha_P$ hold if and only if $0 < w_{\sigma(1)} < \dots < w_{\sigma(P-1)}$ and $z_{\tau(1)} < \dots < z_{\tau(P)}$, which uniquely selects the cyclic permutation $\sigma_0 = (2,3,\dots,P,1)$ (with $\mathrm{sgn}(\sigma_0) = (-1)^{P-1}$) and $\tau = \mathrm{id}$ (with $\mathrm{sgn}(\tau) = +1$).

Consequently, for any $(\alpha, \beta) \in \mathcal{F}_P$, computing the $(\alpha, \beta)$-th Fourier coefficient on $\mathbb{T}^{2P-1}$ of \eqref{eq:det_expansion_Sigma_P} yields
\begin{multline}
    \int_{\mathbb{T}^{2P-1}} e^{-i\sum_{m=1}^P \alpha_m k_m - i\sum_{m=1}^{P-1} \beta_m q_m}\, \Psi^{(P)}\!\big(:A_{0,W,Z}:_\omega\big)\big(k, q', q_P(k,q')\big)\, \frac{d^P k\, d^{P-1}q'}{(2\pi)^{2P-1}} \\
    = (-1)^{P-1}\, \delta_{W, \{0, -\beta_1, \dots, -\beta_{P-1}\}}\, \delta_{Z, \{\alpha_1, \dots, \alpha_P\}}.
\end{multline}
Taking the Fourier coefficient of \eqref{eq:lin_comb_Sigma_P} at $\alpha = (z_1,\dots,z_P)$ and $\beta = (-w_2,\dots,-w_P)$ (which belongs to $\mathcal{F}_P$) directly gives $(-1)^{P-1} c_{W,Z} = 0$ for every $A_{0,W,Z} \in \mathcal{M}_{0,P}$.
\end{proof}

\subsection{Characterization of the null space (Proof of Theorem~\ref{thm:null_space})}

\begin{lemma}[Discrete Poincar\'e Lemma]\label{lem:discrete_poincare}
Let $(a_x)_{x \in \mathbb{Z}}$ be a finitely supported complex sequence satisfying $\sum_{x \in \mathbb{Z}} a_x = 0$. Then the sequence $b_x := \sum_{y = -\infty}^x a_y$ ($x \in \mathbb{Z}$) is finitely supported and satisfies $a_x = b_x - b_{x-1}$ for all $x \in \mathbb{Z}$.
\end{lemma}

\begin{proof}
Choose $M \in \mathbb{N}$ such that $a_y = 0$ for all $|y| > M$. If $x < -M$, every $y \le x$ satisfies $y < -M$, so $b_x = 0$. If $x \ge M$, then $b_x = \sum_{y=-\infty}^x a_y = \sum_{y \in \mathbb{Z}} a_y = 0$. Hence $\mathrm{supp}(b) \subseteq [-M, M-1]$ is finite, and $b_x - b_{x-1} = \sum_{y=-\infty}^x a_y - \sum_{y=-\infty}^{x-1} a_y = a_x$ for all $x \in \mathbb{Z}$.
\end{proof}

\begin{proof}[Proof of Theorem~\ref{thm:null_space}]
\emph{Step 1: Sufficiency ($\supseteq$) and directness of the sum.}
Clearly $\langle \mathbf{1}, \mathbf{1} \rangle = \sum_{x \in \mathbb{Z}} (\omega(\mathbf{1}) - \omega(\mathbf{1})^2) = 0$, so $\mathbf{1} \in \mathcal{N}$. For any $O, B \in \mathfrak{U}_{\mathrm{loc}}^{U(1)}$, exponential clustering of $\omega$ (Proposition~\ref{prop:clustering}) implies that the series $\sum_{x \in \mathbb{Z}} \langle \tau_x(O^*), B \rangle_c$ converges absolutely; hence it telescopes under a unit shift:
\begin{equation}
    \langle O - \tau_1(O), B \rangle = \sum_{x \in \mathbb{Z}} \big( \langle \tau_x(O^*), B \rangle_c - \langle \tau_{x+1}(O^*), B \rangle_c \big) = 0.
\end{equation}
Setting $B = O - \tau_1(O)$ gives $O - \tau_1(O) \in \mathcal{N}$, so $\mathbb{C}\mathbf{1} + \mathrm{Span}_{\mathbb{C}}\{O - \tau_1(O) : O \in \mathfrak{U}_{\mathrm{loc}}^{U(1)}\} \subseteq \mathcal{N}$ (note also that $\{O - \tau_1(O) : O \in \mathfrak{U}_{\mathrm{loc}}^{U(1)}\}$ is already a linear subspace). Moreover, if $c\mathbf{1} = O - \tau_1(O)$ for some $c \in \mathbb{C}$ and $O \in \mathfrak{U}_{\mathrm{loc}}^{U(1)}$, applying the $\tau_1$-invariant state $\omega$ yields $c = \omega(O) - \omega(\tau_1(O)) = 0$, proving that the sum $\mathbb{C}\mathbf{1} \oplus \{O - \tau_1(O) : O \in \mathfrak{U}_{\mathrm{loc}}^{U(1)}\}$ is direct.

\medskip
\noindent\emph{Step 2: Necessity ($\subseteq$).}
Let $A \in \mathcal{N}$, and decompose $A = \omega(A)\mathbf{1} + \delta A$, where $\delta A \in \mathfrak{U}_{\mathrm{loc}}^{U(1)}$ satisfies $\omega(\delta A) = 0$. Since $\mathbf{1} \in \mathcal{N}$, we also have $\delta A \in \mathcal{N}$, i.e., $\langle \delta A, \delta A \rangle = 0$.

By Lemma~\ref{lem:B_std_basis}, we may expand $\delta A$ uniquely in the Hamel basis $\mathcal{B}_{\mathrm{std}}$. Because $\omega(\tau_x(:A_{0,W,Z}:_\omega)) = 0$ for every $A_{0,W,Z} \in \mathcal{M}_0$ and $\omega(\delta A) = 0$, the coefficient of $\mathbf{1}$ vanishes identically, leaving a finite sum
\begin{equation}\label{eq:deltaA_expansion}
    \delta A = \sum_{P=1}^{P_{\max}} \sum_{A_{0,W,Z} \in \mathcal{M}_{0,P}} \sum_{x \in \mathbb{Z}} a_{W,Z}(x)\, \tau_x(:A_{0,W,Z}:_\omega),
\end{equation}
where only finitely many coefficients $a_{W,Z}(x) \in \mathbb{C}$ are non-zero.

Since $\langle \delta A, \delta A \rangle = 0$, identity~\eqref{eq:norm_via_Psi} implies
\begin{equation}
    \int_{\Sigma_P} \big|\Psi^{(P)}(\delta A)(k,q)\big|^2 \, d\mu_P(k,q) = 0 \qquad \forall P \ge 1.
\end{equation}
By Theorem~\ref{thm:KMS_uniqueness}(1), at $0 < \beta < \infty$ we have $f(k), \tilde f(q) \ge c_\beta^- > 0$ on $\mathbb{T}$, so the density of $d\mu_P$ with respect to the Lebesgue measure $d\sigma_P$ on $\Sigma_P \cong \mathbb{T}^{2P-1}$ is bounded below by $\frac{(c_\beta^-)^{2P}}{(P!)^2 (2\pi)^{2P-1}} > 0$. Because $\Psi^{(P)}(\delta A)$ is continuous on $\Sigma_P$, it follows that $\Psi^{(P)}(\delta A) \equiv 0$ everywhere on $\Sigma_P$ for every $P \ge 1$.

Fix any $P \in \{1,\dots,P_{\max}\}$. Applying the linear map $\Psi^{(P)}$ to \eqref{eq:deltaA_expansion} and using Lemma~\ref{lem:Psi_thermal}---which kills all terms with degree $N \neq P$ and removes the $\tau_x$-shifts on $\Sigma_P$---we obtain
\begin{equation}
    0 \equiv \Psi^{(P)}(\delta A) = \sum_{A_{0,W,Z} \in \mathcal{M}_{0,P}} \left( \sum_{x \in \mathbb{Z}} a_{W,Z}(x) \right) \Psi^{(P)}\!\big(:A_{0,W,Z}:_\omega\big) \qquad \text{on } \Sigma_P.
\end{equation}
By Lemma~\ref{lem:slater_lin_indep}, the functions $\big\{\Psi^{(P)}(:A_{0,W,Z}:_\omega)\big\}_{A_{0,W,Z} \in \mathcal{M}_{0,P}}$ are linearly independent on $\Sigma_P$, so
\begin{equation}
    \sum_{x \in \mathbb{Z}} a_{W,Z}(x) = 0 \qquad \forall A_{0,W,Z} \in \mathcal{M}_0.
\end{equation}
For each $A_{0,W,Z} \in \mathcal{M}_0$ appearing in \eqref{eq:deltaA_expansion}, Lemma~\ref{lem:discrete_poincare} provides a finitely supported sequence $b_{W,Z}(x)$ such that $a_{W,Z}(x) = b_{W,Z}(x) - b_{W,Z}(x-1)$. Defining the local operator
\begin{equation}
    O_{W,Z} := \sum_{x \in \mathbb{Z}} b_{W,Z}(x)\, \tau_x(:A_{0,W,Z}:_\omega) \in \mathfrak{U}_{\mathrm{loc}}^{U(1)},
\end{equation}
and shifting the summation index $y = x - 1$ in the second sum gives
\begin{align}
    \sum_{x \in \mathbb{Z}} a_{W,Z}(x)\, \tau_x(:A_{0,W,Z}:_\omega)
    &= \sum_{x \in \mathbb{Z}} b_{W,Z}(x)\, \tau_x(:A_{0,W,Z}:_\omega) - \sum_{y \in \mathbb{Z}} b_{W,Z}(y)\, \tau_{y+1}(:A_{0,W,Z}:_\omega) \nonumber\\
    &= O_{W,Z} - \tau_1(O_{W,Z}).
\end{align}
Summing over the finitely many $A_{0,W,Z}$ with non-zero $a_{W,Z}$ and setting $O := \sum_{A_{0,W,Z}} O_{W,Z} \in \mathfrak{U}_{\mathrm{loc}}^{U(1)}$, we conclude that $\delta A = O - \tau_1(O)$ and hence $A = \omega(A)\mathbf{1} + (O - \tau_1(O))$.
\end{proof}
\section{Proof of Proposition~\ref{prop:wick}}\label{app:wick_proof}

\begin{proof}[Proof of Proposition~\ref{prop:wick}]
\textbf{(1)} By gauge invariance of $\omega_T$, $\omega_T(A_1 \cdots A_L) = e^{i(m-n)\theta} \omega_T(A_1 \cdots A_L)$ for all $\theta \in \mathbb{R}$, so the expectation vanishes whenever $m \neq n$. Suppose $m = n = K$. (For $K = 0$ the product is $\mathbf{1}$ and both sides equal $1$, while for $K = 1$ \eqref{eq:quasi-free} holds trivially with $\pi = \mathrm{id}$; assume $K \ge 1$.) In the quasi-free Wick expansion \eqref{eq:quasi-free} (Definition~\ref{defn:quasi-free}), every anomalous pairing $\omega_T(a^* a^*) = \omega_T(a a) = 0$ vanishes. Hence each non-zero ordered pairing $\pi$ of $\{1, \dots, 2K\}$ corresponds uniquely to a bijection $\tau \in \mathcal{S}_K$ pairing the creation at $\alpha_i$ with the annihilation at $\beta_{\tau(i)}$ ($1 \le i \le K$).

To compute $\mathrm{sgn}(\pi_\tau)$, pass from $(1, \dots, 2K)$ to the Wick-ordered tuple $(\pi_\tau(1), \dots, \pi_\tau(2K))$ by composing five slot-rearrangements on the right ($\pi_\tau = \sigma \circ \tau_{\mathrm{int}} \circ \hat\tau \circ \rho_{\mathrm{flip}} \circ \rho_{\mathrm{pair}}$, where right-composition by $\gamma$ rearranges a $2K$-tuple via $v_i \mapsto v_{\gamma(i)}$):
\begin{enumerate}
    \item $\sigma \in \mathcal{S}_{2K}$ sends $(1, \dots, 2K) \mapsto (\alpha_1, \dots, \alpha_K, \beta_K, \dots, \beta_1)$ with sign $\mathrm{sgn}(\sigma)$.
    \item $\tau_{\mathrm{int}}$ reverses $(\beta_K, \dots, \beta_1)$ to $(\beta_1, \dots, \beta_K)$ ($\frac{K(K-1)}{2}$ swaps) and interleaves them into $(\alpha_1, \beta_1, \dots, \alpha_K, \beta_K)$ (another $\frac{K(K-1)}{2}$ swaps); hence $\mathrm{sgn}(\tau_{\mathrm{int}}) = (-1)^{K(K-1)} = +1$.
    \item $\hat\tau(2i-1) := 2i-1$, $\hat\tau(2i) := 2\tau(i)$ produces $(\alpha_1, \beta_{\tau(1)}, \dots, \alpha_K, \beta_{\tau(K)})$ with sign $\mathrm{sgn}(\hat\tau) = \mathrm{sgn}(\tau)$.
    \item $\rho_{\mathrm{flip}}$ swaps the two entries of each reversed pair having $\beta_{\tau(i)} < \alpha_i$, contributing $(-1)^{\#\{i \,:\, \beta_{\tau(i)} < \alpha_i\}}$.
    \item $\rho_{\mathrm{pair}}$ sorts the $K$ pairs rigidly as two-element blocks by increasing left endpoints, which is an even permutation ($\mathrm{sgn}(\rho_{\mathrm{pair}}) = +1$).
\end{enumerate}
Thus $\mathrm{sgn}(\pi_\tau) = \mathrm{sgn}(\sigma)\,\mathrm{sgn}(\tau)\,(-1)^{\#\{i \,:\, \beta_{\tau(i)} < \alpha_i\}}$. Absorbing $(-1)$ into the $i$-th factor whenever $\beta_{\tau(i)} < \alpha_i$ turns $\omega_T(A_{\min(\alpha_i,\beta_{\tau(i)})} A_{\max(\alpha_i,\beta_{\tau(i)})})$ into $K_{i,\tau(i)}$, yielding
\begin{equation}
    \omega_T(A_1 \cdots A_{2K}) = \mathrm{sgn}(\sigma) \sum_{\tau \in \mathcal{S}_K} \mathrm{sgn}(\tau) \prod_{i=1}^K K_{i,\tau(i)} = \mathrm{sgn}(\sigma) \det_{1\le i,j\le K} K_{i,j}.
\end{equation}

\medskip
\noindent\textbf{(2)} For $XY$ ($K = M + N$), the creations sit at $\alpha = (1,\dots,M, 2M+1,\dots,2M+N)$ and the annihilations sit at $\beta = (M+1,\dots,2M, 2M+N+1,\dots,2M+2N)$, corresponding respectively to $(a_{u_1}^*,\dots,a_{u_M}^*, a_{w_1}^*,\dots,a_{w_N}^*)$ and $(a_{v_M},\dots,a_{v_1}, a_{z_N},\dots,a_{z_1})$. Reordering $(1,\dots,2K)$ to $(\alpha_1,\dots,\alpha_K, \beta_K,\dots,\beta_1)$ reverses the two annihilation blocks ($\frac{M(M-1)}{2} + \frac{N(N-1)}{2}$ swaps), moves $(2M+1,\dots,2M+N)$ past $(2M,\dots,M+1)$ ($MN$ swaps), and exchanges the two annihilation blocks ($MN$ swaps), so $\mathrm{sgn}(\sigma) = (-1)^{\frac{M(M-1)}{2} + \frac{N(N-1)}{2}}$.

In $\det K$, columns $1,\dots,M$ are indexed by $(v_M,\dots,v_1)$ and columns $M+1,\dots,M+N$ by $(z_N,\dots,z_1)$; reversing both column blocks to $(v_1,\dots,v_M)$ and $(z_1,\dots,z_N)$ multiplies the determinant by $(-1)^{\frac{M(M-1)}{2}+\frac{N(N-1)}{2}}$, canceling $\mathrm{sgn}(\sigma)$ identically. Because $\alpha_i < \beta_j$ in the $(X,X)$, $(X,Y)$, and $(Y,Y)$ blocks while $\beta_j \le 2M < 2M+1 \le \alpha_i$ in the $(Y,X)$ block, the resulting matrix is precisely $\mathbf{C}$. Setting $Y = \mathbf{1}$ ($N=0$) gives $\omega_T(X) = \det M^X$, and likewise $\omega_T(Y) = \det M^Y$. Finally, if $X$ or $Y$ is written with non-reversed annihilation indices, reversing the $M$ or $N$ anticommuting annihilation operators in $\mathfrak{U}$ produces the overall factors $(-1)^{M(M-1)/2}$ and $(-1)^{N(N-1)/2}$, respectively.
\end{proof}

\bibliographystyle{unsrt}
\bibliography{references}

\begin{thebibliography}{10}

\bibitem{Caux_2011_integrability}
Jean-Sébastien Caux and Jorn Mossel.
\newblock Remarks on the notion of quantum integrability.
\newblock {\em Journal of Statistical Mechanics: Theory and Experiment}, 2011(02):P02023, February 2011.

\bibitem{Moore_2017_integrability}
Joel~E. Moore.
\newblock A perspective on quantum integrability in many-body-localized and {Yang}–{Baxter} systems.
\newblock {\em Philosophical Transactions of the Royal Society A: Mathematical, Physical and Engineering Sciences}, 375(2108):20160429, October 2017.

\bibitem{Ilievski_2016_quasilocal}
Enej Ilievski, Marko Medenjak, Tomaz Prosen, and Lenart Zadnik.
\newblock Quasilocal charges in integrable lattice systems.
\newblock {\em Journal of Statistical Mechanics: Theory and Experiment}, 2016(6):064008, June 2016.

\bibitem{essler_short_2023}
Fabian~H.L. Essler.
\newblock A short introduction to {Generalized} {Hydrodynamics}.
\newblock {\em Lecture Notes of the 15th International Summer School of Fundamental Problems in Statistical Physics}, 631:127572, December 2023.

\bibitem{rigol_2007_relaxation}
Marcos Rigol, Vanja Dunjko, Vladimir Yurovsky, and Maxim Olshanii.
\newblock Relaxation in a {Completely} {Integrable} {Many}-{Body} {Quantum} {System}: {An} {Ab} {Initio} {Study} of the {Dynamics} of the {Highly} {Excited} {States} of {1D} {Lattice} {Hard}-{Core} {Bosons}.
\newblock {\em Physical Review Letters}, 98(5):050405, February 2007.

\bibitem{Fagotti_2013}
Maurizio Fagotti and Fabian H.~L. Essler.
\newblock Reduced density matrix after a quantum quench.
\newblock {\em Physical Review B}, 87(24), June 2013.

\bibitem{doyon_thermalization_2017}
Benjamin Doyon.
\newblock Thermalization and {Pseudolocality} in {Extended} {Quantum} {Systems}.
\newblock {\em Communications in Mathematical Physics}, 351(1):155--200, April 2017.

\bibitem{essler_quench_2016}
Fabian H~L Essler and Maurizio Fagotti.
\newblock Quench dynamics and relaxation in isolated integrable quantum spin chains.
\newblock {\em Journal of Statistical Mechanics: Theory and Experiment}, 2016(6):064002, June 2016.

\bibitem{bratteli_operator_1987}
O.~Bratteli and D.W. Robinson.
\newblock {\em Operator {Algebras} and {Quantum} {Statistical} {Mechanics} 1: {C}*- and {W}*-{Algebras}. {Symmetry} {Groups}. {Decomposition} of {States}}.
\newblock Operator {Algebras} and {Quantum} {Statistical} {Mechanics}. Springer Science \& Business Media, 1987.

\bibitem{bratteli_operator_1997}
O.~Bratteli and D.W. Robinson.
\newblock {\em Operator {Algebras} and {Quantum} {Statistical} {Mechanics} 2: {Equilibrium} {States} {Models} in {Quantum} {Statistical} {Mechanics}}.
\newblock Operator {Algebras} and {Quantum} {Statistical} {Mechanics}. Springer Science \& Business Media, 1997.

\bibitem{israel_convexity_1979}
R.B. Israel.
\newblock {\em Convexity in the {Theory} of {Lattice} {Gases}}.
\newblock Princeton {Series} in {Physics}. Princeton University Press, 1979.

\bibitem{goderis_theory_1989}
D.~Goderis, A.~Verbeure, and P.~Vets.
\newblock Theory of quantum fluctuations and the {Onsager} relations.
\newblock {\em Journal of Statistical Physics}, 56(5):721--746, September 1989.

\bibitem{doyon_hydrodynamic_2022}
Benjamin Doyon.
\newblock Hydrodynamic {Projections} and the {Emergence} of {Linearised} {Euler} {Equations} in {One}-{Dimensional} {Isolated} {Systems}.
\newblock {\em Communications in Mathematical Physics}, 391(1):293--356, April 2022.

\bibitem{ampelogiannis_long-time_2023}
Dimitrios Ampelogiannis and Benjamin Doyon.
\newblock Long-{Time} {Dynamics} in {Quantum} {Spin} {Lattices}: {Ergodicity} and {Hydrodynamic} {Projections} at {All} {Frequencies} and {Wavelengths}.
\newblock {\em Annales Henri Poincaré}, May 2023.

\bibitem{buca_2023_unified}
Berislav Buca.
\newblock Unified theory of local quantum many-body dynamics: {Eigenoperator} thermalization theorems.
\newblock {\em Physical Review X}, 13(3):031013, August 2023.
\newblock Number of pages: 30.

\bibitem{ampelogiannis_2023_almost}
Dimitrios Ampelogiannis and Benjamin Doyon.
\newblock Almost {Everywhere} {Ergodicity} in {Quantum} {Lattice} {Models}.
\newblock {\em Communications in Mathematical Physics}, 404(2):735--768, December 2023.

\bibitem{ampelogiannis_2025_thesis}
Dimitrios Ampelogiannis.
\newblock Application of the theory of {C}* algebras to the emergence of hydrodynamics in quantum many-body systems.
\newblock 2025.

\bibitem{doyon_nonlinear_2025}
Benjamin Doyon.
\newblock Nonlinear projection for ballistic correlation functions: a formula in terms of minimal connected covers, August 2025.
\newblock arXiv:2506.05266 [cond-mat.stat-mech].

\bibitem{shiraishi_2019_absence_local}
Naoto Shiraishi.
\newblock Proof of the absence of local conserved quantities in the {XYZ} chain with a magnetic field.
\newblock {\em Europhysics Letters}, 128(1):17002, November 2019.

\bibitem{araki_2003_fermion_lattice}
HUZIHIRO ARAKI and HAJIME MORIYA.
\newblock {EQUILIBRIUM} {STATISTICAL} {MECHANICS} {OF} {FERMION} {LATTICE} {SYSTEMS}.
\newblock {\em Reviews in Mathematical Physics}, 15(02):93--198, April 2003.

\bibitem{matsui_1996_fermions}
Taku Matsui.
\newblock Ground states of {Fermions} on lattices.
\newblock {\em Communications in Mathematical Physics}, 182(3):723--751, December 1996.

\bibitem{bru_2017_LR}
J.-B. Bru and W.~de~Siqueira Pedra.
\newblock Lieb-{Robinson} {Bounds} for {Multi}-{Commutators} and {Applications} to {Response} {Theory}, March 2017.
\newblock arXiv:1702.08869 [math-ph].

\bibitem{bru_2021_fermions}
J.-B. Bru and W.~De~Siqueira~Pedra.
\newblock Classical dynamics generated by long-range interactions for lattice fermions and quantum spins.
\newblock {\em Journal of Mathematical Analysis and Applications}, 493(1):124434, January 2021.

\bibitem{powers_stormer_1970}
Robert~T. Powers and Erling Størmer.
\newblock Free states of the canonical anticommutation relations.
\newblock {\em Communications in Mathematical Physics}, 16(1):1--33, 1970.

\bibitem{araki_1970_quasifree}
Huzihiro Araki.
\newblock On quasifree states of {CAR} and {Bogoliubov} automorphisms.
\newblock {\em Publications of the Research Institute for Mathematical Sciences}, 6(3):385--442, 1970.

\bibitem{gaudin_1960_wick}
Michel Gaudin.
\newblock Une démonstration simplifiée du théorème de {Wick} en mécanique statistique.
\newblock {\em Nuclear Physics}, 15:89--91, 1960.

\bibitem{ampelogiannis_clustering_2025}
Dimitrios Ampelogiannis and Benjamin Doyon.
\newblock Clustering of higher order connected correlations in {C}* dynamical systems.
\newblock {\em Journal of Mathematical Physics}, 66(5):053507, May 2025.

\bibitem{simon_statistical_2014}
B.~Simon.
\newblock {\em The {Statistical} {Mechanics} of {Lattice} {Gases}, {Volume} {I}}.
\newblock Princeton {Legacy} {Library}. Princeton University Press, 2014.

\bibitem{mazur_1969_nonergodicity}
P.~Mazur.
\newblock Non-ergodicity of phase functions in certain systems.
\newblock {\em Physica}, 43(4):533--545, 1969.

\bibitem{suzuki_1971_ergodicity}
Masuo Suzuki.
\newblock Ergodicity, constants of motion, and bounds for susceptibilities.
\newblock {\em Physica}, 51(2):277--291, 1971.

\bibitem{hepp_lieb_1973_fluctuations}
Klaus Hepp and Elliott~H. Lieb.
\newblock Phase transitions in reservoir-driven open systems with applications to lasers and superconductors.
\newblock {\em Helvetica Physica Acta}, 46:573--603, 1973.

\bibitem{goderis_vets_1989_clt}
D.~Goderis, A.~Verbeure, and P.~Vets.
\newblock Non-commutative central limits.
\newblock {\em Probability Theory and Related Fields}, 82(4):527--544, 1989.

\bibitem{goderis_dynamics_1990}
D.~Goderis, A.~Verbeure, and P.~Vets.
\newblock Dynamics of fluctuations for quantum lattice systems.
\newblock {\em Communications in Mathematical Physics}, 128(3):533--549, March 1990.

\bibitem{matsui_2002_clt_xy}
Taku Matsui.
\newblock Bosonic central limit theorem for the one-dimensional {XY} model.
\newblock {\em Reviews in Mathematical Physics}, 14(07n08):675--700, 2002.

\bibitem{verbeure_2011_boson}
André~F. Verbeure.
\newblock {\em Many-body boson systems: {Half} a century later}.
\newblock Theoretical and mathematical physics. Springer, London, 2011.

\bibitem{doyon_drude_2017}
Benjamin Doyon and Herbert Spohn.
\newblock Drude {Weight} for the {Lieb}-{Liniger} {Bose} {Gas}.
\newblock {\em SciPost Physics}, 3:039, 2017.

\bibitem{doyon_2019_diffusion}
Benjamin Doyon.
\newblock Diffusion and {Superdiffusion} from {Hydrodynamic} {Projections}.
\newblock {\em Journal of Statistical Physics}, 186(2):25, January 2022.

\bibitem{ampelogiannis_2026_diffusion}
Dimitrios Ampelogiannis and Benjamin Doyon.
\newblock Rigorous {Bound} on {Hydrodynamic} {Diffusion} for {Chaotic} {Open} {Spin} {Chains}.
\newblock {\em Journal of Statistical Physics}, 193(8):92, July 2026.

\bibitem{andreief_1886}
C.~Andréief.
\newblock Note sur une relation entre les intégrales définies des produits des fonctions.
\newblock {\em Mémoires de la Société des Sciences physiques et naturelles de Bordeaux}, 2:1--14, 1886.

\bibitem{forrester_2019_andreief}
Peter~J. Forrester.
\newblock Meet {Andréief}, {Bordeaux} 1886, and {Andreev}, {Kharkov} 1882–1883.
\newblock {\em Random Matrices: Theory and Applications}, 8(2):1930001, 2019.

\bibitem{doyon_lecture_2020}
Benjamin Doyon.
\newblock Lecture notes on generalised hydrodynamics.
\newblock {\em SciPost Phys. Lect. Notes}, 2020.

\bibitem{spohn_large_1991}
Herbert Spohn.
\newblock {\em Large scale dynamics of interacting particles}.
\newblock Springer-Verlag, 1991.

\bibitem{prosen_2013_families}
Tomaz Prosen and Enej Ilievski.
\newblock Families of quasi-local conservation laws and quantum spin transport.
\newblock {\em Physical Review Letters}, 111(5):057203, August 2013.
\newblock arXiv:1306.4498 [cond-mat].

\end{thebibliography}
\end{document}